\documentclass[11pt]{article}

\usepackage[preprint]{tmlr}
\usepackage[margin=1in]{geometry}
\usepackage{hyperref}
\usepackage{url}
\usepackage{amsmath,amssymb,amsfonts,mathtools,bm}
\usepackage{amsthm}
\usepackage[bibliography=common,appendix=inline]{apxproof}
\usepackage{enumitem}
\usepackage{tabularray}
\usepackage{xcolor}
\hypersetup{
  colorlinks=true,
  linkcolor=blue,            
  citecolor=teal,            
  urlcolor=magenta           
}
\usepackage{booktabs}
\usepackage[ruled,vlined,linesnumbered]{algorithm2e}
\usepackage[capitalise,noabbrev]{cleveref}
\crefname{algocf}{Algorithm}{Algorithms}
\newcommand{\zcref}[2][]{\cref{#2}}

\newtheoremrep{theorem}{Theorem}
\newtheoremrep{proposition}{Proposition}
\newtheoremrep{lemma}{Lemma}
\newtheoremrep{corollary}{Corollary}
\newtheorem{remark}{Remark}

\newcommand*{\defeq}{\vcentcolon=}
\DeclareMathOperator*{\argmax}{\arg\!\max}
\DeclareMathOperator*{\argmin}{\arg\!\min}
\newcommand{\vect}[1]{{\bm{\mathbf{#1}}}}
\newcommand{\mat}[1]{{\bm{\mathbf{#1}}}}
\newcommand{\set}[1]{{\mathcal{#1}}}
\newcommand{\norm}[2]{\left\| #1 \right\|_{#2}}
\newcommand{\transpose}[1]{{#1}^\top}
\newcommand{\Real}{{\mathbb R}}
\DeclareMathOperator{\quant}{quant}
\DeclareMathOperator{\quantcos}{quant_{\cos}}
\DeclareMathOperator{\St}{St}
\newcommand{\quantS}{\quant_{S}}
\newcommand{\quantcoshat}{\operatorname{\widehat{quant}_{\cos}}}
\newcommand{\Chat}{\widehat{\set{C}}}
\makeatletter
\renewcommand\paragraph{\@startsection{paragraph}{4}{\z@}%
  {1ex \@plus .5ex \@minus .2ex}{-1em}{\normalfont\normalsize\bfseries}}
\makeatother

\newcommand{\figureorbox}[2][]{%
  \IfFileExists{#2}{\includegraphics[#1]{#2}}%
  {\fbox{\parbox{0.6\linewidth}{\centering\small Missing figure: \texttt{\detokenize{#2}}}}}}

\title{Configuring Project-then-Quantize Embedding Compression: An Exact Distortion-Rate Law and Recall Prediction}

\author{\name Mariano Tepper \email mariano.tepper@elastic.co \\
      \addr Elastic
      \AND
      \name Tommaso Teofili \email tommaso.teofili@elastic.co \\
      \addr Elastic
      \AND
      \name Thomas Veasey \email tveasey@elastic.co\\
      \addr Elastic
}

\begin{document}

\maketitle

\begin{abstract}
Embeddings for vector search are often compressed by projecting them onto a principal subspace, rotating, and quantizing each coordinate with a few bits. In deployments, the number of dimensions, the bits per dimension, the subspace, and the number of candidates to rerank are set by rules of thumb; in published evaluations, by sweeping configurations and measuring recall on each, which requires encoding the database once per configuration. We show that, averaged over a random rotation, the reconstruction error of every such encoder is exactly $2(1 - \bar{\rho}) + \bar{\rho}\,c$ for any data, where $\bar{\rho}$ is the average norm of the projected data and $c$ depends only on the codebook through its dimension and bitrate. For a principal subspace, the spectrum gives $\bar{\rho}$ up to a small remainder, so one eigendecomposition predicts the distortion of every configuration, with a median error of $0.3\%$ on sixteen embedding datasets and no fitted parameter, and orders the configurations by recall. For every bitrate and codebook, PCA minimizes the distortion among all subspaces up to a gap that is computable before quantizing ($0.3\%$ of the distortion in the median configuration). Finally, we step from distortion to retrieval: from the exact distribution of each candidate's score error, we derive a training-free recall estimator. Its estimates are within $0.6$ percentage points of the measured recall on average, in configurations with a recall of at least $80\%$. This accuracy makes it possible to find the smallest configuration, in code bits, that reaches a target recall from a small sample of queries and without quantizing the database.
\end{abstract}

\section{Introduction}\label{sec:intro}

In vector search, high-dimensional embeddings are compressed to reduce storage and memory consumption and to accelerate the search. A large family of compressors normalizes each vector, rotates it, and quantizes every coordinate with $b$ bits, as RaBitQ \citep{Gao2024rabitq} does in the full ambient dimension $D$. Project-then-quantize schemes such as \textsc{Ash} \citep{Tepper2026ash} first project onto a $d$-dimensional principal subspace with $d \leq D$ (the case $d = D$ included). The compressed scores rarely return the final answer: a deployment retrieves the top $\eta k$ candidates by compressed score, for an oversampling factor $\eta \geq 1$, and reranks them with full-precision vectors to return $k$. The design space thus has four knobs: the subspace, its dimension $d$, the per-coordinate bitrate $b$, and the oversampling factor $\eta$. In recent vector-search work these knobs are tuned empirically, by sweeping them \citep{Tepper2024leanvec}, and bit allocations are fit to heuristic per-coordinate error models \citep{Li2025saq}. PCA itself is commonly used because it is the best \emph{linear} reconstruction, not because it is the best subspace in front of a quantizer.

Classical source coding describes these encoders for Gaussian data. Transform coding \citep{Huang1963bitalloc, Goyal2001transform} predicts the distortion of discarding low-variance components and scalar-quantizing the rest as the discarded energy plus the retained energy times the error of the scalar quantizer at its rate, with Gaussian quantizer errors tabulated by \citet{Max1960quant}. The prediction is exact when the coordinates are Gaussian and independent; for other sources, high-resolution theory \citep{Gray1998quant} recovers it only asymptotically in the rate. Embeddings meet neither condition: their principal coordinates are uncorrelated but neither Gaussian nor independent, and practical encoders run at one to four bits per coordinate, far from the high-rate regime.

We show that, for these gain-shape encoders, the classical picture becomes exact for any data and at every rate. The rotation, adopted to spread energy evenly across coordinates, does the work of the Gaussian assumption: averaged over a Haar-random rotation, the quantizer sees a uniformly random direction whatever the data. Hence, the distortion of any $d$-dimensional orthonormal projection depends on the data only through $\bar{\rho}$, the average norm of the projected vectors, and on the codebook only through a constant $c(d)$, the expected angular error of the quantizer on a uniformly random direction:
\begin{equation*}
    \mathbb{E}_{\mat{R}}\bigl[\varepsilon\bigr]
    \;=\;
    2\bigl(1 - \bar{\rho}\bigr) + \bar{\rho}\,c(d) .
\end{equation*}
Gaussian coordinates return only as a limit: as $d \to \infty$, the coordinates of a uniformly random direction become Gaussian. Two corrections separate the law from the classical picture. First, the mean retained \emph{norm} $\bar{\rho}$, not the retained energy, is the weight of the quantization term. Second is the constant. Choosing the grid point at the smallest angle to a vector turns out to be the same as rescaling the vector and rounding each coordinate (Section 4). As $d \rightarrow \infty$ the coordinates become Gaussian, so $c$ is determined by the classical mean-squared error $D$ of a $2^b$-level scalar quantizer on a unit Gaussian, tabulated by \citet{Max1960quant}. The limiting cosine is then \(\sqrt{1-D}\), giving the distortion constant \(c=2(1-\sqrt{1-D})\). There is no noise model and no high-resolution approximation. For the principal subspace, Jensen's inequality gives $\bar{\rho} \leq \sqrt{1 - \tau_d}$, where $\tau_d$ is the spectral tail beyond dimension $d$, with a gap set by the spread of the retained norms. Substituting the bound, the law becomes
\begin{equation*}
    \mathbb{E}_{\mat{R}}\bigl[\varepsilon\bigr]
    \;\approx\;
    2\bigl(1 - \sqrt{1 - \tau_d}\bigr) + \sqrt{1 - \tau_d}\; c(d) ,
\end{equation*}
so that one eigendecomposition and one tabulated constant per bitrate predict the distortion of every $(d, b)$. While distortion ranks configurations well by their recall, it has no recall scale and it does not depend on the oversampling factor. Hence, it cannot determine which configurations reach a target recall. We show that recall can be estimated directly: the score error of each candidate also has an exact law under the rotation. With it, we can predict recall with or without reranking and find the smallest configuration, in code bits, that reaches a target recall without searching the quantized database.

\paragraph{Contributions.}
\begin{enumerate}[label=(\arabic*), leftmargin=*]
    \item \emph{An exact distortion-rate law} (\zcref{sec:law}). The identity above and its spectral form predict measured distortion on sixteen embedding datasets to within $0.3\%$ (median) with no fitted parameter. From one eigendecomposition, they give the distortion at every dimension and bitrate and order the configurations by recall (rank correlation $0.99$ in the median dataset and at least $0.97$ on every dataset).
    \item \emph{The codebook constant is a classical quantizer error} (\zcref{sec:codebook}). An exact gain-shape representation shows that the cosine-optimal quantizer rounds a rescaled input at a self-consistent scale, so as $d \to \infty$, $c(d)$ tends to the Gaussian mean-squared error of the level set at its best scale. Lloyd--Max levels are optimal, and the simpler and faster uniform grid used in practice is within about $0.2$ bits per coordinate of them at up to $4$ bits. In the appendix, we give an explicit $1/d$ correction for the uniform grid, a non-asymptotic $4^{-b}$ bound, and an analysis of rotations at $b = 1$.
    \item \emph{PCA minimizes distortion up to a certified gap} (\zcref{sec:pcaOptimal}). Under a random rotation, the main term of the law is a lower bound on the distortion of \emph{every} subspace. Furthermore, PCA attains the bound up to a Jensen gap set by the variance of the retained norms. The gap is computable before quantizing and amounts to $0.3\%$ of the distortion in the median configuration and at most $3.6\%$, at the smallest $d$. The optimal subspace does not depend on $b$ or on the codebook.
    \item \emph{From distortion to recall} (\zcref{sec:recallEst}). The same rotation argument gives the exact distribution of each candidate's score error. As in the distortion law, the codebook enters only through one quantity, the cosine between a random direction and its code, whose mean is $c(d)$. For every configuration $(d, b, \eta)$, simulating which candidates cross rank $\eta k$ turns a small sample of queries into a prediction of recall after reranking (or before, with $\eta=1$), with no fitted parameters and without quantizing the database. On configurations with recall of at least $80\%$, it predicts measured recall to within $0.6$ percentage points on average. Choosing on predicted recall gives the smallest configuration that reaches a target recall, to within $1$ percentage point of the target, in all cases. This holds whether queries are in distribution or out of distribution.
\end{enumerate}

\section{Setting}\label{sec:setting}


\subsection{Notation}\label{sec:notation}

Lowercase bold letters ($\vect{x}$) denote vectors, uppercase bold letters ($\mat{W}$) matrices, and calligraphic letters ($\set{C}$) sets. $\langle\cdot, \cdot\rangle$ is the Euclidean inner product, $\norm{\cdot}{p}$ is the $\ell_p$ norm, and $\operatorname{tr}$ the trace. For non-zero $\vect{u}, \vect{v}$, $\angle(\vect{u}, \vect{v}) \in [0, \pi]$ is the angle between them, $\cos\angle(\vect{u}, \vect{v}) = \langle\vect{u}, \vect{v}\rangle/(\norm{\vect{u}}{2}\norm{\vect{v}}{2})$. $S^{d-1} \subset \Real^d$ is the unit sphere and $\mathrm{Unif}(S^{d-1})$ the uniform distribution on it; $\St(d, D) \defeq \{\mat{U} \in \Real^{d \times D} : \mat{U}\transpose{\mat{U}} = \mat{I}_d\}$ is the set of $d \times D$ matrices with orthonormal rows, which we identify with $d$-dimensional subspaces of $\Real^D$; $SO(d)$ is the rotation group, and a \emph{Haar} rotation $\mat{R}$ is drawn from its uniform (Haar) distribution, with $\mathbb{E}_{\mat{R}}$ the expectation over it. $\mathcal{N}(\vect{0}, \mat{C})$ is the Gaussian distribution, and $\phi$, $\Phi$ the standard normal density and distribution function. A tilde marks a normalized residual ($\widetilde{\vect{x}}_i$), a hat a unit-norm vector (a code $\widehat{\vect{v}}$ or a latent direction $\widehat{\vect{u}}$) or a set of them ($\Chat$).

\subsection{The encoder}\label{sec:ashRecap}

Let $\set{X} \defeq \{\vect{x}_i\}_{i=1}^N \subset \Real^D$ be the database. The encoder assigns each $\vect{x}_i$ to its nearest landmark $\vect{\mu}_i$ among $C \geq 1$ landmarks (typically $k$-means centroids; $C = 1$ is the global mean) and forms the normalized residual, or \emph{shape},
\begin{equation}
    \widetilde{\vect{x}}_i \defeq \frac{\vect{x}_i - \vect{\mu}_i}{\norm{\vect{x}_i - \vect{\mu}_i}{2}} \in S^{D-1} .
    \label{eq:ashCenter}
\end{equation}
The norm $g_i \defeq \norm{\vect{x}_i - \vect{\mu}_i}{2}$ and the landmark index are stored exactly, so all the loss is in the shape. This is a gain-shape code, the classical product code that quantizes the norm (gain) and the direction (shape) of a vector separately \citep{Sabin1984product, Gersho1992vq}; here the gain is kept at full precision and the quantizer acts only on the shape. Similar forms of residual quantization are common. \citet{Gao2024rabitq} and \citet{Tepper2026ash} adopt the setup exactly for vector search. In IVFADC \citep{Jegou2011pq},  the centroids determine the inverted list structure and product quantization encodes the unnormalized residuals. ColBERTv2 \citep{santhanam-etal-2022-colbertv2} compresses unnormalized residuals of token embeddings for dense text retrieval. Let $\widetilde{\mat{\Sigma}} \defeq \frac{1}{N}\sum_i \widetilde{\vect{x}}_i\transpose{\widetilde{\vect{x}}_i}$ be the second moment of the shapes, with eigenvalues $\widetilde{\lambda}_1 \geq \cdots \geq \widetilde{\lambda}_D \geq 0$ summing to one, and $\tau_d \defeq \sum_{j > d}\widetilde{\lambda}_j$ its spectral tail.

We project each vector $\widetilde{\vect{x}}_i$ with $\mat{W} \defeq \transpose{\mat{R}}\mat{U}$, where $\mat{U} \in \St(d, D)$ selects a subspace and $\mat{R} \in SO(d)$ rotates within it (the transpose follows the convention of \textsc{Ash}, where $\mat{R}$ is learned by orthogonal Procrustes; under a Haar rotation, $\mat{R}$ and $\transpose{\mat{R}}$ have the same distribution). The standard choice of subspace is PCA, $\mat{U} = \mat{P}$, with the rows of $\mat{P}$ a top-$d$ eigenbasis of $\widetilde{\mat{\Sigma}}$; we call it the principal subspace. The latent is $\vect{u}_i \defeq \mat{W}\widetilde{\vect{x}}_i$, and its norm
\begin{equation*}
    \rho_i \defeq \norm{\mat{W}\widetilde{\vect{x}}_i}{2} = \norm{\mat{U}\widetilde{\vect{x}}_i}{2} \in [0, 1]
\end{equation*}
is the \emph{retained norm} of vector $i$; $\rho_i$ does not depend on $\mat{R}$. A \emph{direction quantizer} $\quantS : S^{d-1} \to S^{d-1}$ (with finite range) encodes the direction of the latent, $\widehat{\vect{v}}_i \defeq \quantS(\vect{u}_i/\rho_i)$, and the decoder returns $\transpose{\mat{W}}\widehat{\vect{v}}_i$. The reconstruction of $\vect{x}_i$ is $\widehat{\vect{x}}_i \defeq \vect{\mu}_i + g_i\transpose{\mat{W}}\widehat{\vect{v}}_i$. As in \textsc{Ash}, a query $\vect{q}$ is scored by centering it on the candidate's landmark, $\vect{q}_i \defeq \vect{q} - \vect{\mu}_i$, and storing the landmark term exactly:
\begin{equation}
    \widehat{\sigma}_i \defeq g_i\langle\mat{W}\vect{q}_i, \widehat{\vect{v}}_i\rangle + \langle\vect{q}, \vect{\mu}_i\rangle + \langle\vect{x}_i - \vect{\mu}_i, \vect{\mu}_i\rangle .
    \label{eq:ashScore}
\end{equation}
Only the first term is approximate. The score $\langle\vect{q}, \widehat{\vect{x}}_i\rangle$ also approximates the last one, through the code. Since $\langle\mat{W}\vect{\mu}_i, \widehat{\vect{v}}_i\rangle$ does not depend on the query and is stored with the code, scoring costs one $D \to d$ projection and one inner product per landmark for each query, and one $d$-dimensional inner product for each candidate. In deployments, compressed scores usually only select candidates: the top $\eta k$ by compressed score, for an \emph{oversampling factor} $\eta \geq 1$ ($\eta = 1$ means no reranking), are reranked with full-precision vectors (\zcref{sec:setup} defines the resulting recall). A configuration is therefore a triple $(d, b, \eta)$.

\begin{remark} The stored norm is one choice of gain: rescaling the code by $1/\cos \angle(\vect{u}_i, \widehat{\vect{v}}_i)$, as in DRIVE, EDEN, and RaBitQ \citep{Vargaftik2021drive, Vargaftik2022eden, Gao2024rabitq}, makes the score estimate unbiased over the rotation, with the same codes. Neither gain leads to better retrieval on every dataset (\zcref{sec:recall}); we analyze the stored-norm reconstruction, and treat the unbiased gain's law in \zcref{rem:otherGains}.
\end{remark}

The main example of a direction quantizer is the cosine-optimal quantizer over a product codebook. Let $\set{L} \subset \Real \setminus \{0\}$ be a finite symmetric set of levels and $\set{C} \defeq \set{L}^d$. Then
\begin{equation}
    \quantcos(\vect{u}) \defeq \argmax_{\vect{v} \in \set{C}}\frac{\langle\vect{u}, \vect{v}\rangle}{\norm{\vect{v}}{2}} ,
    \qquad
    \quantcoshat(\vect{u}) \defeq \frac{\quantcos(\vect{u})}{\norm{\quantcos(\vect{u})}{2}}
    = \argmax_{\widehat{\vect{v}} \in \Chat}\, \langle\vect{u}, \widehat{\vect{v}}\rangle ,
    \label{eq:quantcos}
\end{equation}
with $\Chat \defeq \{\vect{v}/\norm{\vect{v}}{2} : \vect{v} \in \set{C}\}$ (ties have measure zero). The normalized map $\quantcoshat$ returns a unit vector and depends only on the direction of $\vect{u}$, so it is a direction quantizer: taking $\quantS \defeq \quantcoshat$ gives the cosine-quantized encoder. The default level set is the uniform mid-riser grid $\set{L}_b \defeq \{\pm\tfrac{1}{2}, \pm\tfrac{3}{2}, \ldots, \pm\tfrac{2^b - 1}{2}\}$, with $\set{C} \defeq \set{L}_b^d$; this is the codebook of \textsc{Ash} and extended RaBitQ, whose integer codes make scoring an integer dot product. Packed codes favor bit widths that divide a byte, $b \in \{1, 2, 4\}$; other widths straddle byte and word boundaries, slowing down scoring. The target dimension $d$ is a fine-grained knob. A configuration spends a budget of $B \defeq bd$ code bits per vector, or $\beta \defeq B/D$ bits per input dimension, the \emph{ambient bitrate} (a compression factor of $32/\beta$ over single precision). The other natural choice is the Gaussian Lloyd--Max level set (\zcref{sec:lloydMax}).

The reconstruction error of $\vect{x}_i$ is $\norm{\vect{x}_i - \vect{\mu}_i}{2}^2\,\varepsilon_i$, where $\varepsilon_i$ is the \emph{shape distortion} of the encoder,
\begin{equation}
    \varepsilon
    \;\defeq\;
    \frac{1}{N}\sum_{i=1}^N \varepsilon_i ,
    \qquad
    \varepsilon_i \defeq \bigl\|\widetilde{\vect{x}}_i - \transpose{\mat{W}}\widehat{\vect{v}}_i\bigr\|_2^2 .
    \label{eq:shapeDistortion}
\end{equation}
When the dependence matters we write $\varepsilon(d, b)$ or $\varepsilon(\mat{U})$.

The only property of the quantizer that enters the law is its expected angular error on a uniformly random direction. For $\vect{w} \sim \mathrm{Unif}(S^{d-1})$ we denote by $C \defeq \langle\vect{w}, \quantS(\vect{w})\rangle$ the cosine between a random direction and its code; then
\begin{equation}
    c(d)
    \;\defeq\;
    \mathbb{E}\bigl[2(1 - C)\bigr] ,
    \label{eq:isoConstant}
\end{equation}
a property of the codebook alone. When the codebook is named, a subscript says which: $c_b(d)$ for the cosine quantizer on the uniform $b$-bit grid $\set{L}_b^d$, and $c_{\set{L}}(d)$ for the cosine quantizer on a general level set $\set{L}$. Measured over $d \in [64, 768]$: $c_1 = 0.398$--$0.404$, $c_2 = 0.116$--$0.122$, $c_4 = 0.0088$--$0.0112$, $c_8 \leq 10^{-4}$; closed forms are in \zcref{sec:codebook}. Throughout, we assume $c(d) < 2$, i.e., $\mathbb{E}[C] > 0$, which means that the quantizer does better than a code drawn at random (for which $c(d) = 2$). The cosine quantizer trivially satisfies this. Note that for any fixed nonzero projected vector, a Haar-random rotation makes its direction uniform on \(S^{d-1}\) (\zcref{thm:exactLaw}). Thus the expectation defining \(c(d)\) requires no distributional assumption on the data.

\paragraph{Instances.}
\textsc{Ash} \citep{Tepper2026ash} uses $\mat{U} = \mat{P}$, a learned rotation $\mat{R}$, and $\set{L}_b^d$. RaBitQ \citep{Gao2024rabitq} and its extension \citep{Gao2025extrabitq} use $d = D$ (i.e., $\mat{U} = \mat{I}$), a random rotation and $\set{L}_b^D$, with an exact search over rescaling factors that implements $\quantcos$. TurboQuant \citep{Zandieh2025turboquant} and EDEN \citep{Vargaftik2022eden} use $d = D$ (i.e., $\mat{U} = \mat{I}$), a random rotation and Lloyd--Max levels at a fixed scale; with a renormalized decoder they are direction quantizers in the above sense. PCA-ITQ \citep{Gong2013itq} is the case $b = 1$ with a learned rotation. DRIVE, EDEN, RaBitQ, and its extension also rescale the decoded vector so that inner-product estimates are unbiased, i.e., they store the gain $h = 1/\cos \angle(\vect{u}_i, \widehat{\vect{v}}_i)$; the law for that gain is given in \zcref{rem:otherGains}.

\subsection{Experimental setup}\label{sec:setup}

We summarize the setup here; \zcref{sec:datasetsAppendix} gives the full details.

All experiments use the sixteen embedding datasets of the VIBE benchmark \citep{Jaasaari2025vibe} (\zcref{tab:datasets} in the appendix). Each dataset is encoded with the full pipeline: $C$ landmarks, $\mat{U} = \mat{P}$, a Haar rotation, and the cosine quantizer on $\set{L}_b^d$, at $d \in \{D, D/2, D/4, D/8\}$ and $b \in \{1, 2, 4\}$, twelve configurations per dataset. The main text uses $C \approx \sqrt{N}$, typical of in-memory IVF; \zcref{sec:otherRegimes} repeats the results with $C = 32$ and $C \approx N/256$, settings amenable to graph indexes and on-disk IVF, respectively.

Codes are scored exhaustively. Recall@$k$ is the fraction of the true $k$ nearest neighbors (by inner product) among the top $k$ retrieved. With reranking, the compressed scores select the top $\eta k$ candidates, and the \emph{recall after reranking}, written $k$-recall@$\eta k$, is the fraction of the true $k$ nearest neighbors among them; $\eta = 1$ gives recall@$k$. We measure both for $k \in \{10, 100\}$ against the exact neighbors of VIBE's test queries.

\section{The exact distortion-rate law}\label{sec:law}

We prove the law in two steps: an exact decomposition of each vector's reconstruction error (\zcref{lem:threeTerm}), and its average over the database and over a random rotation (\zcref{thm:exactLaw}).

\begin{lemmarep}\label{lem:threeTerm}
Let $\vect{z} \in S^{D-1}$, $\mat{W} \in \St(d, D)$. Write $\vect{u} \defeq \mat{W}\vect{z}$, $\rho \defeq \norm{\vect{u}}{2}$, let $\widehat{\vect{v}} \in S^{d-1}$ be any unit vector, and $\cos\theta \defeq \langle\vect{u}, \widehat{\vect{v}}\rangle/\rho$ (with the convention $\rho\cos\theta \defeq \langle\vect{u}, \widehat{\vect{v}}\rangle$, which covers $\rho = 0$). Then
\begin{equation}
    \bigl\|\vect{z} - \transpose{\mat{W}}\widehat{\vect{v}}\bigr\|_2^2
    \;=\;
    \underbrace{(1 - \rho^2)}_{\text{subspace}}
    \;+\;
    \underbrace{(1 - \rho)^2}_{\text{norm mismatch}}
    \;+\;
    \underbrace{2\rho(1 - \cos\theta)}_{\text{angular}} .
    \label{eq:threeTerm}
\end{equation}
Moreover, averaging over the database, $\frac{1}{N}\sum_i (1 - \rho_i^2) = 1 - \operatorname{tr}(\mat{W}\widetilde{\mat{\Sigma}}\transpose{\mat{W}}) \geq \tau_d$ for every $\mat{W} \in \St(d, D)$, with equality if and only if the rows of $\mat{W}$ span a top-$d$ invariant subspace (the top-$d$ eigenspace whenever $\widetilde{\lambda}_d > \widetilde{\lambda}_{d+1}$) of $\widetilde{\mat{\Sigma}}$ (Ky Fan), and the norm-mismatch term is second order: $(1 - \rho_i)^2 \leq (1 - \rho_i^2)^2$.
\end{lemmarep}

\begin{proof}
Since $\norm{\vect{z}}{2} = \norm{\transpose{\mat{W}}\widehat{\vect{v}}}{2} = 1$, the left-hand side equals $2 - 2\langle\mat{W}\vect{z}, \widehat{\vect{v}}\rangle = 2 - 2\rho\cos\theta$, and $2 - 2\rho\cos\theta = (1 - \rho^2) + (1 - \rho)^2 + 2\rho(1 - \cos\theta)$ by expanding the right-hand side. The trace identity is $\frac{1}{N}\sum_i \rho_i^2 = \operatorname{tr}(\mat{W}\widetilde{\mat{\Sigma}}\transpose{\mat{W}})$, and the Ky Fan inequality bounds this trace by $\sum_{j \leq d}\widetilde{\lambda}_j$ over the Stiefel manifold. The last claim follows from $1 - \rho \leq 1 - \rho^2$ on $[0, 1]$.
\end{proof}

\begin{remark}\label{rem:whichCode}
In the encoder of \zcref{sec:ashRecap}, $\vect{z} = \widetilde{\vect{x}}_i$ and $\widehat{\vect{v}} = \widehat{\vect{v}}_i = \quantS(\vect{u}_i/\rho_i)$, the code of the vector itself; the angular term, which measures the angle between the latent and its code, is then the quantization error.
\end{remark}

The decomposition in \zcref{eq:threeTerm} separates the effect of the subspace from that of the choice of coordinates within it. Rotating those coordinates leaves the retained norm $\rho$, and hence the first two terms, unchanged. We now compute the average of the angular term over a single Haar-random rotation shared by the whole dataset.

\begin{theoremrep}[Distortion-rate law]\label{thm:exactLaw}
Fix a dataset, matrix $\mat{U} \in \St(d,D)$ with $d \geq 2$, and a direction quantizer $\quantS$ with constant $c(d)$ as defined in \zcref{eq:isoConstant}. Draw a Haar-random $\mat{R}$ and use $\mat{W} = \transpose{\mat{R}}\mat{U}$ for every vector. Write $\rho_i \defeq \norm{\mat{U}\widetilde{\vect{x}}_i}{2}$ and $\bar{\rho}(\mat{U}) \defeq \frac{1}{N}\sum_i \rho_i$.
Then the expected dataset distortion is
\begin{equation}
    \mathbb{E}_{\mat{R}}\bigl[\varepsilon(\mat{U})\bigr]
    =
    2\bigl(1-\bar{\rho}(\mat{U})\bigr)
    + \bar{\rho}(\mat{U})\,c(d)
    =
    2-\bigl(2-c(d)\bigr)\bar{\rho}(\mat{U}).
    \label{eq:exactLaw}
\end{equation}
\end{theoremrep}

\begin{proof}
Apply \zcref{eq:threeTerm} to $\widetilde{\vect{x}}_i$ and its code $\widehat{\vect{v}}_i$. The first two terms depend only on $\rho_i$, which is fixed under rotation. For $\rho_i>0$, Haar invariance makes the rotated direction
\[
    \widehat{\vect{u}}_i
    = \transpose{\mat{R}}\mat{U}\widetilde{\vect{x}}_i/\rho_i
\]
uniform on $S^{d-1}$. Thus the expected angular term is
$\rho_i c(d)$ by \zcref{eq:isoConstant} and for $\rho_i=0$ the angular term vanishes, so the same expression holds. Taking expectations in
\zcref{eq:threeTerm} gives
\[
    \mathbb{E}_{\mat{R}}[\varepsilon_i]
    = (1-\rho_i^2) + (1-\rho_i)^2 + \rho_i c(d)
    = 2(1-\rho_i) + \rho_i c(d).
\]
Averaging over $i$ gives \zcref{eq:exactLaw}.
\end{proof}

\zcref{thm:exactLaw} requires no independence approximation, no high-resolution regime, no model of the data distribution, and no condition on $b$ or the subspace, and on $d$ only $d \geq 2$. The isotropy of the latent direction is not a hypothesis but a consequence of the Haar rotation, so the per-vector identity in \zcref{eq:threeTerm} averages with no approximation. The same rotation is applied to every vector, so their errors can be dependent. \zcref[S]{sec:spectralLaw} measures how closely the distortion from one shared rotation matches the expectation in \zcref{eq:exactLaw}. The dataset enters through the single scalar $\bar{\rho}$, the codebook through the single scalar $c(d)$. Two readings are useful. First, by \zcref{lem:threeTerm}, $2(1 - \bar{\rho})$ is the subspace and norm-mismatch terms combined, and $\bar{\rho}\,c(d)$ is the angular term: the rotation makes the angular term exactly proportional to the retained norm. Second, as a function of the subspace, \zcref{eq:exactLaw} is strictly decreasing and affine in $\bar{\rho}$ with a slope set by the codebook; \zcref{sec:pcaOptimal} exploits this.

\subsection{The spectral law}\label{sec:spectralLaw}

For the principal subspace, passing from $\bar{\rho}$ to the spectrum is the only approximation in the chain, and it is a Jensen gap.

\begin{corollaryrep}[Spectral law]\label{cor:spectralLaw}
Let $v \defeq \frac{1}{N}\sum_i \rho_i^2 - \bar{\rho}^2 \geq 0$ be the empirical variance of the retained norms of the principal subspace $\mat{U} = \mat{P}$, with $\bar{\rho} = \bar{\rho}(\mat{P})$ as in \zcref{thm:exactLaw}, and $\quantS$ any direction quantizer. Then
\begin{equation}
    \mathbb{E}_{\mat{R}}\bigl[\varepsilon(\mat{P})\bigr]
    \;=\;
    \underbrace{2\bigl(1 - \sqrt{1 - \tau_d}\bigr)}_{\textnormal{infinite-rate floor}}
    \;+\;
    \sqrt{1 - \tau_d}\; c(d)
    \;+\; r ,
    \qquad
    0 \;\leq\; r \;\leq\; \frac{\bigl(2 - c(d)\bigr)\, v}{2\sqrt{1 - \tau_d - v}} .
    \label{eq:spectralLaw}
\end{equation}
\end{corollaryrep}

\begin{proof}
Since $\frac{1}{N}\sum_i \rho_i^2 = 1 - \tau_d$ at the PCA optimum (\zcref{lem:threeTerm}), the definition of $v$ gives the identity $\bar{\rho}^2 = 1 - \tau_d - v$, i.e., $\bar{\rho} = \sqrt{1 - \tau_d - v}$. \zcref{eq:exactLaw} is linear in $\bar{\rho}$ with slope $-(2 - c(d))$, and $0 \leq \sqrt{1 - \tau_d} - \sqrt{1 - \tau_d - v} \leq v / (2\sqrt{1 - \tau_d - v})$ by concavity of the square root.
\end{proof}

\begin{figure}[t]
    \centering
    \figureorbox[width=0.98\linewidth]{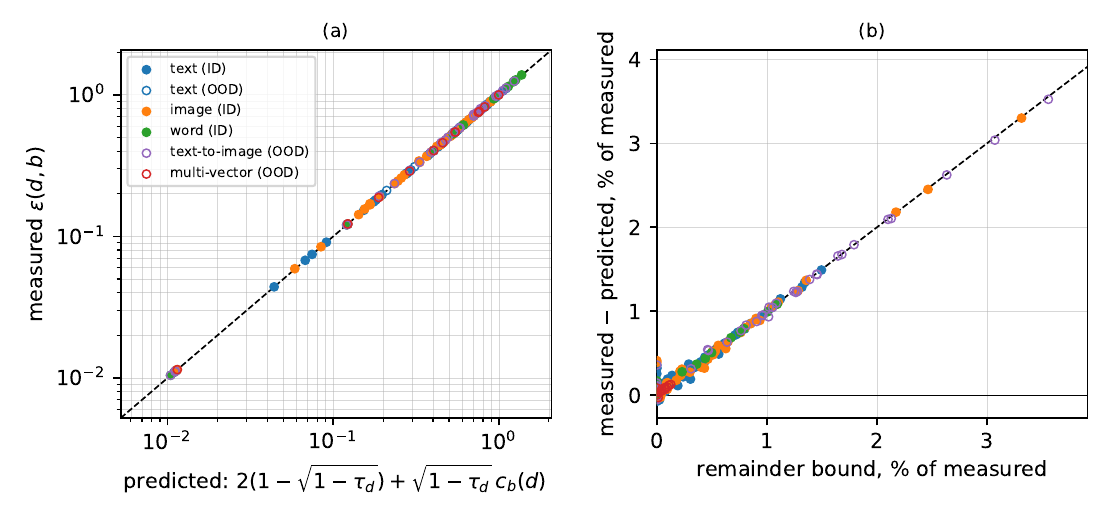}
    \caption{The spectral law in \zcref{eq:spectralLaw} against measured distortion; filled and hollow markers denote in-distribution and out-of-distribution datasets, respectively. There are no fitted parameters: the constants $c_b(d)$ are measured once on isotropic latents, and each dataset enters only through $\tau_d$. (a) Predicted distortion against measured distortion. (b) The gap between them against the bound on the Jensen remainder $r$ of \zcref{eq:spectralLaw}, both relative to the measured distortion: the gap is the remainder, and the bound is nearly tight.}
    \label{fig:universality}
\end{figure}

The spectra differ widely across different datasets (\zcref{tab:spectra} in the appendix): the tail $\tau_{D/8}$ ranges from $0.29$ to $0.85$. At every $d \geq D/8$, $v \leq 1.7 \times 10^{-2}$. For the cosine quantizer on the uniform $b$-bit grid, $c(d) = c_b(d)$, we tested both laws in the setup of \zcref{sec:setup} ($192$ configurations on $16$ datasets), with no fitted parameters. The exact law in \zcref{eq:exactLaw}, which uses the measured $\bar{\rho}$, predicts the measured distortion with median error $0.02\%$ and maximum $0.41\%$; the spectral law, which uses only $\tau_d$, with median $0.32\%$ and maximum $3.5\%$ (\zcref{fig:universality}). The difference between the two is the Jensen remainder: the measured distortion exceeds the spectral prediction by almost exactly the bound on $r$ (\zcref{fig:universality}b), i.e., the bound is nearly tight. The variance $v$, computed before quantizing, flags in advance the configurations where the spectral law is off by more than one percent (the smallest $d$ on imagenet-align, inaturalist, laion, and yandex, among others). At $d = D$, where $r = 0$, the error is at most $0.41\%$, the noise of a single Haar draw: every configuration uses one rotation, so on full corpora ($4.6 \times 10^5$ to $2.1 \times 10^7$ vectors) one rotation attains the expectation in \zcref{thm:exactLaw} to within these errors.\footnote{The theory does not cover structured rotations (e.g., randomized Hadamard transforms).}

\zcref{cor:spectralLaw} has a structural reading: the distortion-rate function of a corpus, the smallest predicted distortion over configurations with $bd \leq B$ code bits, depends on the data only through its spectrum, so one eigendecomposition gives the predicted distortion of every configuration and hence the distortion-optimal $(d, b)$ at every budget. We note that search speed is more complex than counting bits or computing the distortion: at query time, the choice of bits can affect the disk pages a scan must read, and a dimension $d$ that is not the SIMD width can require tail processing. We leave the trade-off between distortion and query latency to future work. The law also separates the two knobs. The subspace enters only through the floor $2(1 - \sqrt{1 - \tau_d})$, the $c \to 0$ limit of \zcref{eq:spectralLaw}, and the bitrate only through $c_b(d)$, which falls roughly as $4^{-b}$; at a fixed budget, raising $d$ lowers the floor and raises the quantization term, so the best split depends on the decay of the spectrum. Because \zcref{eq:isoConstant} is a property of the codebook alone, the same separation holds for codebooks: a richer codebook, such as a lattice \citep{Conway1982lattice, Conway1999sphere} or pyramid \citep{Fischer1986pyramid} codebook, enters through a smaller $c(d)$ with the spectral part untouched, so codebook improvements and subspace improvements decouple (\zcref{sec:codebook} derives the constants analytically, and \zcref{sec:pcaOptimal} shows that the main term is a lower bound for every subspace).

\subsection{Distortion and recall}\label{sec:recall}

The distortion law can serve as a proxy for recall@$k$ only if the configurations it prefers are also the ones that retrieve best. We compare the two empirically using the setup of \zcref{sec:setup}. The prediction is \zcref{eq:spectralLaw} without the remainder, evaluated as in \zcref{sec:spectralLaw}.

\begin{figure}[t]
    \centering
    \figureorbox[width=\linewidth]{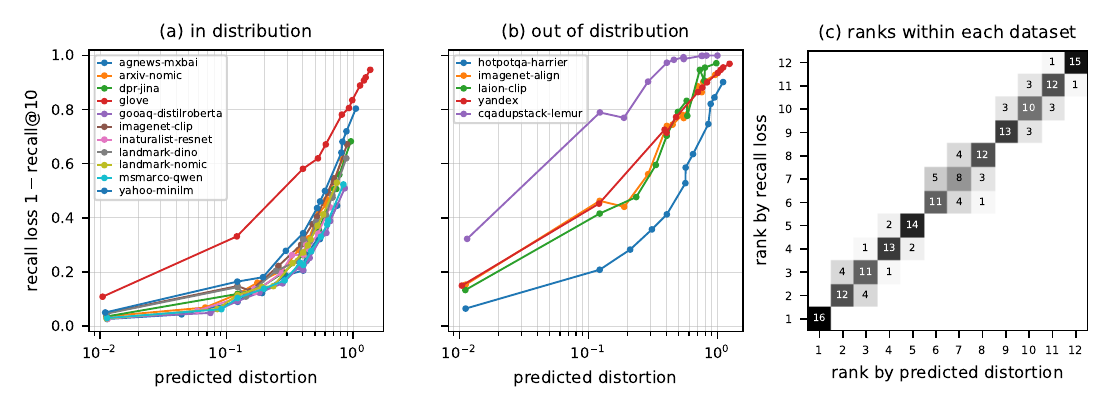}
    \caption{The law against recall. (a, b) Measured recall loss, $1 - \text{recall@10}$, against the distortion predicted by \zcref{eq:spectralLaw} for the twelve configurations of each dataset, joined in order of predicted distortion: a rising curve means the law orders the configurations as recall does. (c) Rank of each configuration by predicted distortion against its rank by measured recall loss, within its dataset, pooled over datasets (number of configurations per cell). Per-dataset rank correlations, law errors, and picks are given in \zcref{tab:lawRecall} of the appendix.}
    \label{fig:lawRecall}
\end{figure}

The law orders the configurations by recall (\zcref{fig:lawRecall} with per-dataset numbers in \zcref{tab:lawRecall} of the appendix): the Spearman correlation between predicted distortion and recall loss has median $0.99$ across datasets and is at least $0.97$ on every dataset. The correlation is computed per dataset, since a configuration is chosen for one dataset at a time. Pooled over datasets, $147$ of $192$ configurations have the same rank by predicted distortion as by recall loss within their dataset, and $191$ are within one rank (\zcref{fig:lawRecall}c).

Choosing a configuration, however, means comparing configurations with equal code bits, and there distortion is not always the right criterion. At the budgets used in practice, $\beta \geq 1/2$, the law's choice has the best recall@10, to within $1$ percentage point (\zcref{rem:nearTies}), in $41$ of $48$ budgets ($30$ of $33$ in distribution). Every miss is at a crossover between neighboring arms, where halving $d$ and doubling $b$ trade places, and costs $1.1$--$3.5$ percentage points of recall@10 in distribution and up to $5.6$ out of distribution. Distortion averages the reconstruction error over all database vectors, whereas recall depends only on the errors that reorder candidates near rank $k$ for the queries, and near a crossover the two criteria disagree.

As a guide to recall, the law therefore orders the configurations reliably and shortlists them per budget. Finding the smallest configuration that reaches a target recall, however, requires predicting recall itself, since distortion has no recall scale and does not depend on the oversampling factor. For this, in \zcref{sec:recallEst} we derive a recall estimator from the same rotation argument.

\paragraph{The unbiased gain.}
All comparisons above use the stored norm. Scoring the same codes with the unbiased gain of \zcref{rem:otherGains} changes recall@10 by up to $12$ percentage points per configuration, in either direction: at $b = 1$ the median difference ranges from $-2.2$ to $+7.8$ percentage points across datasets, positive on every in-distribution dataset except glove and negative on three of the five out-of-distribution sets, and at $b = 4$ it is below $0.4$ (\zcref{tab:gains} in the appendix). Which gain to store is therefore a per-dataset choice; the estimator of \zcref{sec:recallEst} evaluates any gain $h$ from the same pools, and a study of gains for retrieval is left to separate work.

\section{The codebook constant}\label{sec:codebook}

The law reduces everything about the codebook to $c(d)$. We compute it for the cosine quantizer: exactly as $d \to \infty$ for any level set and with a $1/d$ correction for the uniform grid; a non-asymptotic bound is in \zcref{sec:covering}. It also identifies the best scalar level set.

\subsection{Gain-shape form}\label{sec:gainShape}

The cosine quantizer maximizes a cosine over a product grid, an objective that does not separate across coordinates. We first show that it is nevertheless a scalar quantizer, applied at a gain that depends on the input.

\begin{lemmarep}\label{lem:gainShape}
Let $\set{L} \subset \Real \setminus \{0\}$ be a finite symmetric level set (e.g., $\set{L}_b$ from \zcref{sec:ashRecap}) and $\set{C} = \set{L}^d$, and for $s > 0$ let $\mathrm{rd}_s(\vect{u})$ round each coordinate of $s\vect{u}$ to a nearest level of $\set{L}$. For every $\vect{u} \neq \vect{0}$, every maximizer $\vect{v}^*$ in \zcref{eq:quantcos} satisfies
\begin{equation*}
    \vect{v}^* = \mathrm{rd}_{\hat{s}}(\vect{u})
\end{equation*}
(for some choice of nearest level at ties), with the scale
\begin{equation*}
    \hat{s} \defeq \frac{\norm{\vect{v}^*}{2}^2}{\langle\vect{u}, \vect{v}^*\rangle} > 0 .
\end{equation*}
Consequently,
\begin{equation}
    \cos\angle(\vect{u}, \quantcos(\vect{u})) = \sup_{s > 0} \frac{\langle \vect{u}, \mathrm{rd}_s(\vect{u})\rangle}{\norm{\vect{u}}{2}\,\norm{\mathrm{rd}_s(\vect{u})}{2}} .
    \label{eq:gainShapeSup}
\end{equation}
\end{lemmarep}

\begin{proof}
Let $c^* \defeq \langle\vect{u}, \vect{v}^*\rangle / \norm{\vect{v}^*}{2}$ be the optimal value scaled by $\norm{\vect{u}}{2}$; then $\langle\vect{u}, \vect{v}\rangle - c^* \norm{\vect{v}}{2} \leq 0$ for every $\vect{v} \in \set{L}^d$, with equality at $\vect{v}^*$ (and $c^* > 0$, since the sign pattern of $\vect{u}$ gives a positive value). By the AM--GM inequality, $\norm{\vect{v}}{2} \leq \tfrac{1}{2}\bigl(\norm{\vect{v}}{2}^2/\norm{\vect{v}^*}{2} + \norm{\vect{v}^*}{2}\bigr)$, with equality iff $\norm{\vect{v}}{2} = \norm{\vect{v}^*}{2}$. Hence the \emph{separable} concave surrogate
\begin{equation*}
    h(\vect{v})
    \defeq
    \langle\vect{u}, \vect{v}\rangle
    - \mu \norm{\vect{v}}{2}^2
    - \tfrac{c^*}{2}\norm{\vect{v}^*}{2} ,
    \qquad
    \mu \defeq \frac{c^*}{2\norm{\vect{v}^*}{2}}
    = \frac{\langle\vect{u}, \vect{v}^*\rangle}{2\norm{\vect{v}^*}{2}^2} ,
\end{equation*}
satisfies $h(\vect{v}) \leq \langle\vect{u}, \vect{v}\rangle - c^*\norm{\vect{v}}{2} \leq 0 = h(\vect{v}^*)$ on all of $\set{L}^d$, so $\vect{v}^*$ maximizes $h$. Since $h$ separates across coordinates, each $v^*_j$ maximizes $u_j \ell - \mu \ell^2$ over $\ell \in \set{L}$, i.e., is a nearest level to $u_j/(2\mu) = \hat{s} u_j$. \zcref{eq:gainShapeSup} follows: the left side is attained within the family $\{\mathrm{rd}_s(\vect{u})\}_{s>0}$ at $s = \hat{s}$, and every member of the family is a feasible codeword.
\end{proof}

Encoding by scaling the input and rounding it to the grid is classical; the encoder of the pyramid vector quantizer, for instance, projects the input onto the pyramid, scales it to the codebook radius, rounds each coordinate, and then restores the $\ell_1$ norm by unit corrections \citep[Sec.~II.B]{Fischer1986pyramid}. For the cosine objective on a product grid, \citet[Lemma~3.1]{Gao2025extrabitq} show that some scale-and-round codeword is optimal and find it by searching the finitely many critical scales. \zcref{lem:gainShape} sharpens this in two ways: it holds for any level set, not only the uniform grid, and it identifies the optimal scale as a fixed point, $\hat{s} = \norm{\vect{v}^*}{2}^2/\langle\vect{u}, \vect{v}^*\rangle$, determined by the codeword it produces. On its own this is a modest refinement, but its value resides in what it enables. Because the cosine quantizer is a scalar quantizer applied at a self-consistent gain, its expected cosine reduces, as $d \to \infty$, to a one-dimensional optimization over that gain, which identifies the limit constant with a classical Gaussian quantizer error (\zcref{prop:cbLimit}), makes Lloyd--Max levels optimal (\zcref{cor:lloydMax}), and, by linearizing the fixed point, gives the $1/d$ correction (\zcref{rem:cbExpansion} in the appendix).

\subsection{The limit constant}\label{sec:lloydMax}

We now show that, as $d \to \infty$, the codebook constant is determined by a single number: the mean-squared error with which the level set quantizes a standard Gaussian at its best scale. By \zcref{lem:gainShape}, the cosine quantizer rounds each coordinate of the input at a common gain, and the coordinates of a uniformly random direction, scaled by $\sqrt{d}$, become Gaussian in the limit.

\begin{propositionrep}\label{prop:cbLimit}
Let $\set{L} = \{\pm\ell_1, \ldots, \pm\ell_m\}$, $0 < \ell_1 < \cdots < \ell_m$, be a finite symmetric level set, $g \sim \mathcal{N}(0, 1)$, and for $t > 0$ let $Q_{t\set{L}}(g)$ be the level of $t\set{L}$ nearest to $g$. Let
\begin{equation*}
    D_{\set{L}} \;\defeq\; \inf_{t > 0}\, \mathbb{E}\bigl[(g - Q_{t\set{L}}(g))^2\bigr]
\end{equation*}
be the Gaussian mean-squared error of $\set{L}$ at its best scale. Then
\begin{equation}
    \lim_{d \to \infty} c_{\set{L}}(d)
    \;=\;
    c_{\set{L}}(\infty)
    \;\defeq\;
    2\Bigl(1 - \sqrt{1 - D_{\set{L}}}\Bigr) .
    \label{eq:cLimit}
\end{equation}
\end{propositionrep}

\begin{proof}
Write $\mathrm{rd}_s(g)$ for the level of $\set{L}$ nearest to $sg$, and $A(s) \defeq \mathbb{E}[g\,\mathrm{rd}_s(g)]$, $B(s) \defeq \mathbb{E}[\mathrm{rd}_s(g)^2]$.

\emph{Step 1: $c_{\set{L}}(\infty) = 2(1 - \sup_s A/\sqrt{B})$.} By rotation invariance, $c_{\set{L}}(d)$ can be computed with $\vect{u} = \vect{g}$ standard Gaussian (both sides of \zcref{eq:gainShapeSup} are scale-invariant). Write the achieved cosine as $\sup_{s} \widehat{A}(s) / \bigl(\widehat{B}(s)\,\widehat{G}\bigr)^{1/2}$ with $\widehat{A}(s) \defeq \frac{1}{d}\sum_j g_j\,\mathrm{rd}_s(g_j)$, $\widehat{B}(s) \defeq \frac{1}{d}\sum_j \mathrm{rd}_s(g_j)^2$, $\widehat{G} \defeq \frac{1}{d}\norm{\vect{g}}{2}^2$. As $s \to 0^+$ and $s \to \infty$ the family degenerates to the (scaled) sign pattern, whose ratio converges to $\sqrt{2/\pi}$; so either the supremum is this boundary value, or it localizes on a compact interval of $s$, where $\widehat{A}, \widehat{B}$ converge a.s.\ uniformly to $A, B$ (monotone step functions with continuous limits) and $\widehat{G} \to 1$. In both cases $\sup_s \widehat{A}/\sqrt{\widehat{B}\widehat{G}} \to \sup_s A/\sqrt{B}$ a.s.; the cosine is bounded, so expectations converge.

\emph{Step 2: $\sup_s A(s)^2/B(s) = 1 - D_{\set{L}}$.} Fix $s > 0$. For every $\alpha > 0$, the quantizer $g \mapsto \alpha\,\mathrm{rd}_s(g)$ takes values in $\alpha\set{L}$, and replacing its cells by the nearest-level cells of $\alpha\set{L}$ can only lower its mean-squared error (the nearest-neighbor condition), so $\mathbb{E}[(g - \alpha\,\mathrm{rd}_s(g))^2] \geq \mathbb{E}[(g - Q_{\alpha\set{L}}(g))^2] \geq D_{\set{L}}$. The left side is minimized at $\alpha = A(s)/B(s)$ with value $1 - A(s)^2/B(s)$; hence $1 - A(s)^2/B(s) \geq D_{\set{L}}$. Conversely, for every $t > 0$, taking $s = 1/t$ and $\alpha = t$ gives $\alpha\,\mathrm{rd}_s = Q_{t\set{L}}$, so $1 - A(1/t)^2/B(1/t) \leq \mathbb{E}[(g - Q_{t\set{L}}(g))^2]$. Taking the infimum over $s$ and $t$ gives $\inf_s (1 - A^2/B) = D_{\set{L}}$, and Step 1 gives \zcref{eq:cLimit}.
\end{proof}

The identity in \zcref{eq:cLimit} explains why classical quantizer errors appear: by \zcref{lem:gainShape} the cosine quantizer is a scalar quantizer applied at a self-consistent gain, and as $d \to \infty$ the best gain is the best scale of the level set for a Gaussian source. For the uniform grid, $D_{\set{L}_b} = D^{\mathrm{U}}_b$ is the error of Max's optimal uniform quantizer with $2^b$ levels \citep{Max1960quant}, since $Q_{t\set{L}_b}$ is the midpoint uniform quantizer with step $t$. With $\mathrm{rd}_s$ the rounding of \zcref{lem:gainShape}, applied here to a scalar, $m \defeq 2^{b-1}$, $\ell_k \defeq k - \tfrac12$, and $u_k \defeq k/s$ ($u_0 = 0$, $u_m = \infty$),
\begin{align}
    A(s) &\defeq \mathbb{E}\bigl[g\,\mathrm{rd}_s(g)\bigr]
    = 2\sum_{k=1}^{m} \ell_k \bigl[\phi(u_{k-1}) - \phi(u_k)\bigr] ,
    \\
    B(s) &\defeq \mathbb{E}\bigl[\mathrm{rd}_s(g)^2\bigr]
    = 2\sum_{k=1}^{m} \ell_k^2 \bigl[\Phi(u_k) - \Phi(u_{k-1})\bigr] ,
    \label{eq:loadingAB}
\end{align}
and
\begin{equation}
    c_b(\infty) \;=\; 2\Bigl(1 - \max_{s > 0} \frac{A(s)}{\sqrt{B(s)}}\Bigr) ,
    \label{eq:cbLimit}
\end{equation}
whose maximizer satisfies $s^* = B(s^*)/A(s^*)$ (by the boundary-mass identity $B'(s) = 2sA'(s)$), i.e., the orthogonality $\mathbb{E}\bigl[(g - \mathrm{rd}_{s^*}(g)/s^*)\,\mathrm{rd}_{s^*}(g)\bigr] = 0$ of a mean-squared-error-optimal scale, with optimal step $1/s^*$.

The self-consistency $s^* = B/A$, and the boundary-mass identity behind it, hold for any level set, because each threshold sits at the midpoint of two levels. At $b = 1$, $\mathrm{rd}_s \equiv \tfrac12\operatorname{sign}$ for every $s$; then, $\cos\theta = \norm{\vect{w}}{1}/(\sqrt{d}\norm{\vect{w}}{2})$ and the constant $c_1(d)$ is exact at every $d$, $c_1(d) = 2\bigl(1 - \sqrt{d}\,\Gamma(d/2)/(\sqrt{\pi}\,\Gamma(\tfrac{d+1}{2}))\bigr)$, since each coordinate of a uniform unit vector has $\mathbb{E}|w_j| = \Gamma(d/2)/(\sqrt{\pi}\,\Gamma(\tfrac{d+1}{2}))$, increasing to $c_1(\infty) = 2(1 - \sqrt{2/\pi}) = 0.40423$. The limit constants are $c_b(\infty)$ for $b \leq 4$ in \zcref{tab:lloydMax} and $c_8(\infty) = 8.77 \times 10^{-5}$; the measured ranges quoted after \zcref{eq:isoConstant} converge upward to these values. Which level set minimizes \zcref{eq:cLimit}?

\begin{corollaryrep}\label{cor:lloydMax}
Let $D^{\mathrm{LM}}_b$ be the mean-squared error of the Gaussian Lloyd--Max quantizer with $2^b$ levels $\set{L}^{\mathrm{LM}}$, the minimum over all scalar quantizers with at most $2^b$ levels. Then for every symmetric level set $\set{L}$ with $|\set{L}| \leq 2^b$,
\begin{equation}
    c_{\set{L}}(\infty)
    \;\geq\;
    c^{\mathrm{LM}}_b(\infty)
    \;\defeq\;
    2\Bigl(1 - \sqrt{1 - D^{\mathrm{LM}}_b}\Bigr) ,
    \label{eq:lloydMax}
\end{equation}
with equality for $\set{L} = \set{L}^{\mathrm{LM}}$, whose best scale is $t = 1$ (equivalently $s^* = 1$).
\end{corollaryrep}

\begin{proof}
Every $Q_{t\set{L}}$ has at most $2^b$ levels, so $D_{\set{L}} \geq D^{\mathrm{LM}}_b$; apply \zcref{eq:cLimit}, which is decreasing in $D_{\set{L}}$. For $\set{L}^{\mathrm{LM}}$ the quantizer $Q_{\set{L}^{\mathrm{LM}}}$ is the Lloyd--Max quantizer itself (its cells are nearest-level cells), so $t = 1$ attains $D_{\set{L}^{\mathrm{LM}}} = D^{\mathrm{LM}}_b$; that the Lloyd--Max fixed point is the global minimizer follows from the log-concavity of the Gaussian density \citep{Fleischer1964quant, Trushkin1982uniqueness}.
\end{proof}

In the limit, the best scalar level set for the cosine quantizer is the MSE-optimal one, and per-vector rescaling buys nothing (the cosine-optimal gain of the Lloyd--Max levels is exactly $s^* = 1$). At finite $d$, the cosine-optimal selection over $\set{L}^{\mathrm{LM}}$ is at least as good as rounding at a fixed scale (the rounded codeword is feasible), by an $O(1/d)$ margin of the kind computed in \zcref{rem:cbExpansion} in the appendix. The uniform grid costs little against Lloyd--Max levels (\zcref{tab:lloydMax}, where both columns are Max's Gaussian errors mapped through \zcref{eq:cLimit}). The last column of the table expresses the gap in bits: the extra rate the uniform grid would need to reach $c^{\mathrm{LM}}_b(\infty)$, extrapolating $\ln c_b(\infty)$ along its local slope in $b$, i.e., $\ln\bigl(c_b(\infty)/c^{\mathrm{LM}}_b(\infty)\bigr)\big/\ln\bigl(c_{b'}(\infty)/c_{b'+1}(\infty)\bigr)$ with $b' = 2$ at $b = 2$ and $b' = 3$ at $b = 3, 4$. For large $b$ the optimal uniform error behaves as $D^{\mathrm{U}}_b \sim \tfrac{4\ln 2}{3}\, b\, 4^{-b}$ \citep{Hui2001uniform}, so $4^b c_b(\infty)$ grows slowly with $b$ ($1.6$, $2.0$, $3.0$, $5.7$ at $b = 1, 2, 4, 8$), whereas Lloyd--Max levels reach the Panter--Dite constant $\tfrac{\sqrt{3}\pi}{2}\,4^{-b}$ \citep{Gray1998quant}.

\begin{table}[t]
    \centering
    \begin{talltblr}[
        caption={Limit constants from \zcref{eq:cLimit} of the uniform grid and of Gaussian Lloyd--Max levels at the same number of levels $2^b$, from the Gaussian errors of the optimal uniform and Lloyd--Max quantizers \citep{Max1960quant}. The penalty measures the relative excess of the uniform grid. And bits represents the equivalent extra rate per coordinate the uniform grid needs to match Lloyd--Max (see text).},
        label={tab:lloydMax},
    ]{
        colspec={lcccc},
        hline{1,Z}={1pt,solid},
        hline{2}={0.5pt,solid},
        row{1}={font=\itshape},
        cells={font=\small},
    }
        $b$ & uniform $c_b(\infty)$ & Lloyd--Max $c^{\mathrm{LM}}_b(\infty)$ & penalty & bits \\
        1 & 0.40423 & 0.40423 & 0 & 0 \\
        2 & 0.12260 & 0.12115 & 1.2\% & 0.012 \\
        3 & 0.03780 & 0.03485 & 8.46\% & 0.078 \\
        4 & 0.01158 & 0.00952 & 21.64\% & 0.178 \\
    \end{talltblr}
\end{table}

The uniform grid is therefore a choice made for the kernel, not for the distortion: its integer codes make the per-candidate score an integer or bit-sliced dot product, and they are what learned-rotation schemes such as \textsc{Ash} alternate against. Lloyd--Max levels need a lookup table or a dequantization step. In the law, the price is $\bar{\rho}\,(c_b - c^{\mathrm{LM}}_b)$. At $d = D/2$ and $b \in \{2, 4\}$ it is below $1.5\%$ of the floor $2(1 - \sqrt{1 - \tau_d})$ on ten of the sixteen datasets, and up to $6\%$ on those whose tails are the smallest ($\tau_{D/2} \leq 0.08$; \zcref{tab:spectra} in the appendix). Non-scalar codebooks (lattices, pyramid codes) enter the law the same way, through a smaller constant, with the spectral part untouched.

At finite $d$, the uniform grid approaches its limit as $c_b(d) = c_b(\infty) - \kappa_b/d + o(1/d)$, with $\kappa_b$ between $0.15$ and $0.41$ for $b \leq 8$; \zcref{sec:cbExpansion} in the appendix derives $\kappa_b$ and checks it by Monte Carlo, and the experiments use the tabulated $c_b(d)$ throughout. \zcref{sec:covering} bounds the angular error of the cosine quantizer non-asymptotically, with the $4^{-b}$ rate of high-resolution theory.

\section{Optimality of the principal subspace}\label{sec:pcaOptimal}

Every project-then-quantize scheme of \zcref{sec:ashRecap} with $d < D$ fits its subspace by PCA, and the usual justification is that PCA minimizes the subspace term $1 - \rho^2$ of \zcref{lem:threeTerm}. That justification is incomplete: the norm-mismatch and angular terms are weighted by $\rho_i$, so a subspace that retains less energy on average but spreads it more evenly across vectors could, in principle, lower the total distortion, and the optimal subspace could depend on the codebook and on $b$. We show that, under a random rotation, neither happens beyond a gap that is computable from the PCA-projected data and small on real embeddings: PCA is not a proxy for the distortion-optimal subspace but optimal up to a certified Jensen gap, for every bitrate and every codebook at once.

\begin{theoremrep}\label{thm:pcaOptimal}
Let $\mat{R} \in SO(d)$ be Haar-random and $\quantS$ any direction quantizer with $c(d) < 2$. For $\mat{U} \in \St(d, D)$, let $\rho_i(\mat{U}) \defeq \norm{\mat{U}\widetilde{\vect{x}}_i}{2}$, with mean $\bar{\rho}(\mat{U})$ as in \zcref{thm:exactLaw} and variance $v(\mat{U}) \defeq \frac{1}{N}\sum_i \rho_i(\mat{U})^2 - \bar{\rho}(\mat{U})^2$, and let $\mat{P}$ be a top-$d$ eigenbasis of $\widetilde{\mat{\Sigma}}$, whose spectral tail is $\tau_d$. Then:
\begin{enumerate}[label=(\roman*)]
    \item For every $\mat{U} \in \St(d, D)$,
    \begin{equation}
        \mathbb{E}_{\mat{R}}\bigl[\varepsilon(\mat{U})\bigr]
        \;\geq\;
        \varepsilon_\star(d)
        \;\defeq\;
        2\bigl(1 - \sqrt{1 - \tau_d}\bigr) + \sqrt{1 - \tau_d}\;c(d) ,
        \label{eq:subspaceLowerBound}
    \end{equation}
    with equality if and only if the rows of $\mat{U}$ span a top-$d$ invariant subspace of $\widetilde{\mat{\Sigma}}$ and $\rho_i(\mat{U})$ is the same for every $i$.
    \item The principal subspace attains \zcref{eq:subspaceLowerBound} up to an explicit gap:
    \begin{equation}
        0
        \;\leq\;
        \mathbb{E}_{\mat{R}}\bigl[\varepsilon(\mat{P})\bigr] - \varepsilon_\star(d)
        \;=\;
        \frac{\bigl(2 - c(d)\bigr)\, v(\mat{P})}
             {\sqrt{1 - \tau_d} + \sqrt{1 - \tau_d - v(\mat{P})}}
        \;\leq\;
        \frac{\bigl(2 - c(d)\bigr)\, v(\mat{P})}{2\sqrt{1 - \tau_d - v(\mat{P})}} .
        \label{eq:pcaGap}
    \end{equation}
\end{enumerate}
Consequently $\varepsilon_\star(d) \leq \min_{\mat{U}} \mathbb{E}_{\mat{R}}[\varepsilon(\mat{U})] \leq \mathbb{E}_{\mat{R}}[\varepsilon(\mat{P})]$, and the excess distortion of PCA over the best subspace is at most the right-hand side of \zcref{eq:pcaGap}.
\end{theoremrep}

\begin{proof}
(i) By \zcref{eq:exactLaw} and $2 - c(d) > 0$, it suffices to upper-bound $\bar{\rho}(\mat{U})$. By Jensen (or Cauchy--Schwarz), $\bar{\rho}(\mat{U}) \leq \bigl(\frac{1}{N}\sum_i \rho_i(\mat{U})^2\bigr)^{1/2}$, with equality iff the $\rho_i(\mat{U})$ are all equal, and $\frac{1}{N}\sum_i \rho_i(\mat{U})^2 = \operatorname{tr}(\mat{U}\widetilde{\mat{\Sigma}}\transpose{\mat{U}}) \leq 1 - \tau_d$ by Ky Fan, with equality iff the rows of $\mat{U}$ span a top-$d$ invariant subspace (\zcref{lem:threeTerm}). Hence $\bar{\rho}(\mat{U}) \leq \sqrt{1 - \tau_d}$, and substituting into \zcref{eq:exactLaw} gives \zcref{eq:subspaceLowerBound}. (ii) For $\mat{P}$, Ky Fan holds with equality, so $\bar{\rho}(\mat{P}) = \sqrt{1 - \tau_d - v(\mat{P})}$ by the definition of $v$, and $\sqrt{a} - \sqrt{a - v} = v/(\sqrt{a} + \sqrt{a - v})$ with $a \defeq 1 - \tau_d$ gives the equality in \zcref{eq:pcaGap}; the last bound uses $\sqrt{a} \geq \sqrt{a - v}$.
\end{proof}

The gap in \zcref{eq:pcaGap} is the remainder $r$ of \zcref{cor:spectralLaw}, now read differently: the main part of the spectral law, $\varepsilon_\star(d)$, is a lower bound on the distortion of \emph{every} $d$-dimensional subspace, not only an approximation of the distortion of PCA. As observed in \zcref{tab:spectra} in the appendix, the right-hand side of \zcref{eq:pcaGap} has median $0.3\%$ of the distortion over the twelve configurations of every dataset (\zcref{sec:setup}) and is at most $3.6\%$ (imagenet-align at $d = D/8$; $3.3\%$ in distribution, inaturalist at $d = D/8$), and no subspace improves on PCA by more than that. It exceeds $1\%$ only at the smallest $d$ on datasets with large $v$, and it is known before quantizing, from the retained norms of the principal subspace. The exact optimum maximizes $\bar{\rho}(\mat{U})$ rather than its mean square, and by \zcref{eq:pcaGap} it can improve on PCA by at most the gap, $0.3\%$ of the distortion in the median configuration.

\begin{corollaryrep}\label{cor:codebookFree}
Under a Haar rotation, the distortion-optimal subspace $\argmin_{\mat{U} \in \St(d, D)} \mathbb{E}_{\mat{R}}[\varepsilon(\mat{U})] = \argmax_{\mat{U} \in \St(d, D)} \bar{\rho}(\mat{U})$ does not depend on the bitrate $b$ or on the direction quantizer $\quantS$. In particular, quantization-aware subspace selection (choosing the span jointly with $b$ or with the codebook) cannot improve on PCA by more than \zcref{eq:pcaGap}, at any bitrate.
\end{corollaryrep}

\begin{proof}
By \zcref{eq:exactLaw}, $\mathbb{E}_{\mat{R}}[\varepsilon(\mat{U})]$ is a strictly decreasing affine function of $\bar{\rho}(\mat{U})$ whose slope $-(2 - c(d))$ depends only on $\quantS$ and $d$. The second claim is \zcref{thm:pcaOptimal}(ii).
\end{proof}

The codebook therefore enters only as a positive multiplier on a purely geometric quantity: a richer codebook (Lloyd--Max levels, a lattice) shrinks $c(d)$ and hence the slope, but leaves the optimal subspace where it was.

\begin{remark}[Unbiased gain]\label{rem:otherGains}
Once the code is fixed, any per-vector scalar can be stored in place of the norm at the same cost. Storing $\norm{\vect{x}_i - \vect{\mu}_i}{2}/\cos\theta_i$, the unbiased gain $h = 1/\cos$ of DRIVE, EDEN, and RaBitQ, gives vector $i$ the shape distortion $1 + 1/\cos^2\theta_i - 2\rho_i$, and the argument of \zcref{thm:exactLaw} gives, exactly,
\begin{equation}
    \mathbb{E}_{\mat{R}}\bigl[\varepsilon\bigr]
    = 2(1 - \bar{\rho}) + \mathbb{E}\bigl[(1 - C^2)/C^2\bigr] ,
    \label{eq:otherGains}
\end{equation}
with $C$ the cosine of \zcref{eq:isoConstant} (finite, since the cosine quantizer has $C \geq 1/\sqrt{d}$). This is again affine and decreasing in $\bar{\rho}$, so \zcref{thm:pcaOptimal} and \zcref{cor:codebookFree} hold for it with slope $2$ in place of $2 - c(d)$ and $\mathbb{E}[(1 - C^2)/C^2]$ in place of $\bar{\rho}\,c(d)$ in the main term.
\end{remark}

\paragraph{Scope.}
Three restrictions are worth stating. First, the comparison is over the Haar-rotated family; a trained rotation, if training starts from a Haar rotation and never increases the distortion, as in \textsc{Ash}, can only lower the distortion of its own subspace, but the theorem does not compare trained rotations across subspaces. Second, the encoder and decoder share the orthonormal $\mat{W}$; decoders that are not the transpose of the encoder (e.g., a least-squares decoder) fall outside the theorem. Third, the statement concerns the reconstruction distortion of the corpus; its relation to recall is measured in \zcref{sec:recall}. Recall also depends on the queries: out of distribution, queries put much of their energy outside the principal subspace of the corpus (\zcref{rem:ood}); a subspace fitted to the queries \citep[e.g.,][]{Tepper2024leanvec} can retrieve better but is outside the scope of this paper.

\section{From distortion to recall}
\label{sec:recallEst}

Normally, choosing $(d, b, \eta)$ means measuring recall: for every configuration, rotate and quantize all $N$ vectors, then scan the compressed codes for a sample of queries. The distortion law orders configurations by recall well (\zcref{sec:recall}) without this heavy-handed empirical approach. However, ordering is not sufficient to pick a configuration as it cannot predict which of them reach a target recall. Within a budget, the distortion ordering also misses at some crossovers between neighboring arms (e.g., when comparing $(\xi d, b)$ with $(d, \xi b)$), by up to $3.5$ percentage points of recall@10 in distribution and $5.6$ out of distribution. In this section, we propose a training-free estimator that sees the scores, as recall does, but quantizes nothing, as the law does. We derive it from the same argument as \zcref{thm:exactLaw}: the distribution of each candidate's score error over the rotation is exact. Only the dependence between candidates is modeled.

Fix a query $\vect{q}$ and a database vector $\vect{x}_i$ with retained norm $\rho_i > 0$, and let $\vect{q}_i = \vect{q} - \vect{\mu}_i$ be the centered query of \zcref{eq:ashScore}. The exact score is $\langle\vect{q}, \vect{x}_i\rangle = g_i\langle\vect{q}_i, \widetilde{\vect{x}}_i\rangle + \langle\vect{q}, \vect{\mu}_i\rangle + \langle\vect{x}_i - \vect{\mu}_i, \vect{\mu}_i\rangle$, where only its first term is quantized. Split $\langle\vect{q}_i, \widetilde{\vect{x}}_i\rangle$ into the part carried by the principal subspace, $s_i \defeq \langle\mat{P}\vect{q}_i, \mat{P}\widetilde{\vect{x}}_i\rangle$, and the part carried by the discarded directions, $t_i \defeq \langle\vect{q}_i, \widetilde{\vect{x}}_i\rangle - s_i$. Within the subspace, let $\vect{b}_i \defeq \mat{P}\widetilde{\vect{x}}_i/\rho_i$ be the unit vector along the candidate and decompose the projected centered query along it:
\begin{equation}
    \mat{P}\vect{q}_i = \alpha_i\vect{b}_i + \vect{p}_i ,
    \qquad
    \vect{p}_i \perp \vect{b}_i ,
    \qquad
    \alpha_i = \frac{s_i}{\rho_i} ,
    \qquad
    r_i \defeq \norm{\vect{p}_i}{2} = \bigl(\norm{\mat{P}\vect{q}_i}{2}^2 - \alpha_i^2\bigr)^{1/2} .
    \label{eq:queryDecomp}
\end{equation}
None of $s_i$, $t_i$, $\alpha_i$, $r_i$ depends on $\mat{R}$. The code $\widehat{\vect{v}}_i$ misses the latent direction by an angle $\theta_i$, and its error has a part along that direction, which moves the score in proportion to $\alpha_i$, and a part orthogonal to it, which moves the score in proportion to $r_i$. The rotation fixes the law of the first through $\cos\theta_i$, as in \zcref{thm:exactLaw}, and makes the direction of the second uniform relative to the query.

\begin{lemmarep}\label{lem:scoreLaw}
Let $d \geq 3$, $\mat{R} \in SO(d)$ Haar-random, $\mat{W} = \transpose{\mat{R}}\mat{P}$, and $\quantS$ any direction quantizer, with $\widehat{\vect{v}}_i \defeq \quantS(\mat{W}\widetilde{\vect{x}}_i/\rho_i)$ the code of $\vect{x}_i$ and $\theta_i$ its angle to the latent direction $\mat{W}\widetilde{\vect{x}}_i/\rho_i$. For a query $\vect{q}$, let $\vect{q}_i = \vect{q} - \vect{\mu}_i$, and let $\alpha_i$ and $r_i$ be as in \zcref{eq:queryDecomp}. Let $C$ be the cosine of \zcref{eq:isoConstant} and $\xi$, independent of $C$, be one coordinate of a point uniform on $S^{d-2}$ (density $\propto (1 - \xi^2)^{(d-4)/2}$ on $[-1, 1]$, mean $0$, variance $1/(d-1)$). Then, over $\mat{R}$, the pairs
\begin{equation*}
    \bigl(\cos\theta_i,\; \langle\mat{W}\vect{q}_i, \widehat{\vect{v}}_i\rangle\bigr)
    \quad\text{and}\quad
    \Bigl(C,\; \alpha_i C + r_i\sqrt{1 - C^2}\;\xi\Bigr)
\end{equation*}
are equal in distribution.
\end{lemmarep}

\begin{proof}
Applying $\transpose{\mat{R}}$, the latent direction is $\widehat{\vect{u}}_i = \transpose{\mat{R}}\vect{b}_i$ and the projected centered query is $\mat{W}\vect{q}_i = \alpha_i\widehat{\vect{u}}_i + \vect{y}$, with $\vect{y} \defeq \transpose{\mat{R}}\vect{p}_i \perp \widehat{\vect{u}}_i$ and $\norm{\vect{y}}{2} = r_i$. Write the code as $\widehat{\vect{v}}_i = \quantS(\widehat{\vect{u}}_i) = \cos\theta_i\,\widehat{\vect{u}}_i + \sin\theta_i\,\vect{z}$ with $\vect{z}$ a unit vector orthogonal to $\widehat{\vect{u}}_i$ (any such vector if $\sin\theta_i = 0$). Then
\begin{equation*}
    \langle\mat{W}\vect{q}_i, \widehat{\vect{v}}_i\rangle = \alpha_i\cos\theta_i + \sin\theta_i\,\langle\vect{y}, \vect{z}\rangle ,
\end{equation*}
and $\theta_i$ and $\vect{z}$ are functions of $\widehat{\vect{u}}_i$ alone. As in the proof of \zcref{thm:exactLaw}, $\widehat{\vect{u}}_i$ is uniform on $S^{d-1}$, so $\cos\theta_i$ has the law of $C$. It remains to show that, given $\widehat{\vect{u}}_i$, the vector $\vect{y}$ is uniform on the sphere of radius $r_i$ in $\widehat{\vect{u}}_i^\perp$. Once $\widehat{\vect{u}}_i$ is fixed, the rotation is still free to spin about it: replacing $\transpose{\mat{R}}$ by $\mat{G}\transpose{\mat{R}}$, with $\mat{G}$ a rotation that fixes $\widehat{\vect{u}}_i$, leaves the law of $\mat{R}$, the latent direction, and its code unchanged, and moves $\vect{y}$ to $\mat{G}\vect{y}$. For $d \geq 3$ these rotations act on $\widehat{\vect{u}}_i^\perp \cong \Real^{d-1}$ as all of $SO(d-1)$, which carries any point of the sphere of radius $r_i$ to any other, so the conditional law of $\vect{y}$ is the uniform one. (Formally: $SO(d)$ acts transitively on pairs $(\vect{u}, \vect{y})$ with $\vect{u}$ a unit vector, $\vect{y} \perp \vect{u}$, and $\norm{\vect{y}}{2} = r_i$, and the law of $(\widehat{\vect{u}}_i, \vect{y})$ is the unique invariant one.) Hence, given $\widehat{\vect{u}}_i$, $\langle\vect{y}, \vect{z}\rangle/r_i$ is one coordinate of a uniform point on the unit sphere of $\widehat{\vect{u}}_i^\perp$; its law does not depend on $\widehat{\vect{u}}_i$, so it is independent of $\theta_i$ and has the law of $\xi$. For $d = 2$ the only rotation fixing $\widehat{\vect{u}}_i$ is the identity, $\vect{y}$ is a function of $\widehat{\vect{u}}_i$, and the argument fails.
\end{proof}

Because the lemma gives the joint law of the score and $\cos\theta_i$, it covers any stored gain that is a function of that angle, $\gamma_i = h(\cos\theta_i)$, with $h = 1$ for the stored norm and $h = 1/\cos$ for the unbiased gain of \zcref{rem:otherGains}. With gain $\gamma_i$, the compressed score is $g_i\gamma_i\langle\mat{W}\vect{q}_i, \widehat{\vect{v}}_i\rangle + \langle\vect{q}, \vect{\mu}_i\rangle + \langle\vect{x}_i - \vect{\mu}_i, \vect{\mu}_i\rangle$. The landmark terms are exact, so they cancel in the score error, $e_i = g_i\bigl(\langle\vect{q}_i, \widetilde{\vect{x}}_i\rangle - \gamma_i\langle\mat{W}\vect{q}_i, \widehat{\vect{v}}_i\rangle\bigr)$, which therefore has the law of
\begin{equation}
    g_i\Bigl(t_i + s_i - h(C)\bigl(\alpha_i C + r_i\sqrt{1 - C^2}\;\xi\bigr)\Bigr) .
    \label{eq:recall-law}
\end{equation}
Taking moments gives a closed form for the two gains used in this paper. Write $\psi(d) \defeq \operatorname{Var}[C]$, a second constant of the codebook alongside $c(d) = 2(1 - \mathbb{E}[C])$.

\begin{corollaryrep}\label{cor:scoreMoments}
Under the assumptions of \zcref{lem:scoreLaw}, for the stored norm ($h = 1$),
\begin{align}
    \mathbb{E}_{\mat{R}}[e_i] &= g_i\Bigl(t_i + s_i\Bigl(1 - \frac{1 - c(d)/2}{\rho_i}\Bigr)\Bigr) ,
    \label{eq:recall-mean} \\
    \operatorname{Var}_{\mat{R}}[e_i] &= g_i^2\Bigl(\psi(d)\,\alpha_i^2 + \bigl(c(d) - c(d)^2/4 - \psi(d)\bigr)\frac{r_i^2}{d - 1}\Bigr) ,
    \label{eq:recall-var}
\end{align}
and for the unbiased gain ($h = 1/\cos$),
\begin{equation*}
    \mathbb{E}_{\mat{R}}[e_i] = g_i\bigl(t_i + s_i(1 - 1/\rho_i)\bigr) ,
    \qquad
    \operatorname{Var}_{\mat{R}}[e_i] = g_i^2\,\mathbb{E}\bigl[(1 - C^2)/C^2\bigr]\,\frac{r_i^2}{d - 1} .
\end{equation*}
\end{corollaryrep}

\begin{proof}
In \zcref{eq:recall-law}, $\xi$ is independent of $C$ with $\mathbb{E}[\xi] = 0$ and $\mathbb{E}[\xi^2] = 1/(d-1)$, so the $\xi$ term contributes nothing to the mean, adds $\mathbb{E}[h(C)^2(1 - C^2)]\,r_i^2/(d-1)$ to the variance, and is uncorrelated with the $C$ term, which contributes $\operatorname{Var}[h(C)C]\,\alpha_i^2$. For $h = 1$, $\mathbb{E}[C] = 1 - c(d)/2$ and $\mathbb{E}[1 - C^2] = 1 - \mathbb{E}[C]^2 - \psi(d) = c(d) - c(d)^2/4 - \psi(d)$. For $h = 1/\cos$, $h(C)C = 1$ is constant.
\end{proof}

In the mean, the first term is truncation and the second the norm mismatch and the average angular shrinkage of \zcref{lem:threeTerm}. The variance has a part along the candidate's latent direction, weighted by $\alpha_i^2$, and a part orthogonal to it, weighted by $r_i^2/(d-1)$. A variance built from $c(d)$ alone, $\bigl(c(d) - c(d)^2/4\bigr)r_i^2/(d-1)$, misses the first. Both parts are of order $1/d$, but $\psi(d)$ is small: for the cosine quantizer on $\set{L}_b^d$, $d\,\psi_b(d) \approx 0.045$, $0.009$, and $4 \times 10^{-4}$ for $b = 1, 2, 4$ over $d \in [64, 768]$, against $\mathbb{E}[1 - C^2] \approx 0.36$, $0.12$, and $0.01$. In the experiments below, omitting the first term does not change the predictions, i.e., we can simply set
\begin{equation}
    \operatorname{Var}_{\mat{R}}[e_i] \approx g_i^2 \bigl(c(d) - c(d)^2/4 - \psi(d)\bigr)\frac{r_i^2}{d - 1} .
\end{equation}
When the first term is used and like $c(d)$, $\psi(d)$ is measured once on isotropic latents. For the unbiased gain the part along the latent direction vanishes, since that gain cancels the angular shrinkage exactly.

Therefore, the error of every candidate has an exactly known law, with the codebook entering only through the law of $C$. The spectral law in \zcref{eq:spectralLaw} is the average of this per-candidate picture over the database; the estimator keeps the per-candidate terms because recall depends on the few candidates near rank $k$, not on the average.

\paragraph{Estimating recall.}
For each sample query, the exact scores of the database give the true top-$k$ and a pool of the $M$ candidates with the highest exact scores. Drawing the errors of the pool from \zcref{eq:recall-law}, with an independent pair $(C_i, \xi_i)$ per candidate ($C_i$ resampled from the isotropic sample of $C$ that gives $c(d)$), and re-ranking gives one realization of the compressed ranking; the share of the true top-$k$ among its top $\eta k$, averaged over a few draws (we use 32) and over queries, estimates the recall after reranking, $k$-recall@$\eta k$, and $\eta = 1$ gives recall@$k$. The pool then has to cover the candidates that can reach the top $\eta k$, so it scales with $\eta k$ rather than $k$; we use $M = 20\eta k$. The estimator rests on two assumptions that \zcref{lem:scoreLaw} does not cover, both tested below: \emph{independence}, since the candidates share one rotation but their errors are drawn independently, and \emph{truncation}, since candidates beyond the exact rank $M$ are invisible to the estimator but can still enter the compressed top-$\eta k$, so truncation can only overestimate recall. The computation uses the eigenbasis $\mat{P}$, the isotropic sample of $C$, and exact scores for the sample queries; no index is built and no vector is encoded. \zcref{alg:cosTable,alg:recallEst} in the appendix state the procedure.

\begin{figure}[t]
    \centering
    \figureorbox[width=\linewidth]{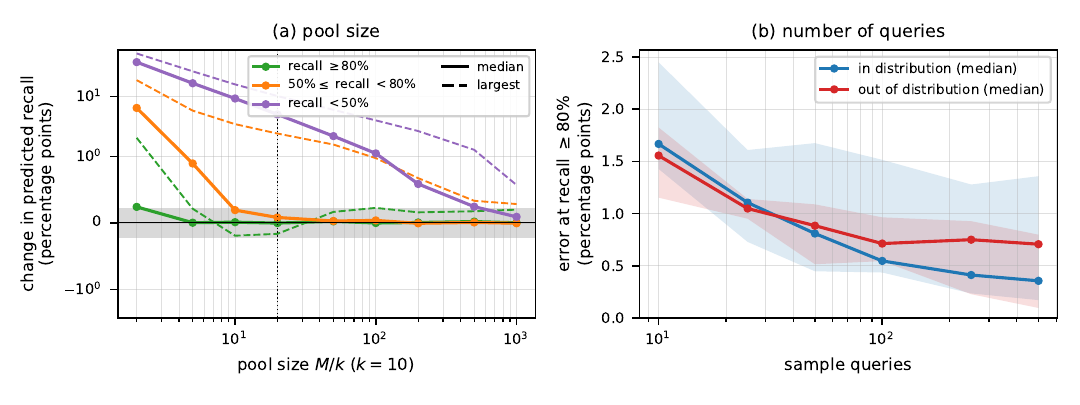}
    \caption{The estimator needs small pools and few queries. (a) Change of the predicted recall@10 with a pool of $M$ candidates against the prediction with the largest pool, for configurations grouped by measured recall (solid: median over configurations; dashed: the change largest in absolute value; dotted: $M = 20k$; gray: the estimator's Monte Carlo noise). (b) Error of the predicted recall@10 on configurations with recall of at least $80\%$ against the number of sample queries: median over datasets, and range (shaded). Results for $k = 100$ and the picks are in \zcref{fig:truncation,fig:queries} in the appendix.}
    \label{fig:efficiency}
\end{figure}

Current practice measures recall for each configuration, either by building and measuring an index, possibly searching the configurations by Bayesian optimization \citep{Yang2024vdtuner}, or by calibrating an error model on a quantized sample \citep{Veasey2026autotune}. We compare the estimator with two such measurements (\zcref{tab:estCost}): a \emph{full measurement}, which rotates, quantizes, and scans all $N$ vectors for every configuration, and a \emph{pooled measurement}, which encodes only the pools of the sample queries and reranks within them. Against a full measurement, the estimator forms no codes and scans nothing compressed: its only pass over the corpus is the exact top-$M$ pools of the sample queries, shared by all configurations and available from existing ground truth or an exact index. The top-$M$ pools are small, $10^{-5}$ to $4 \times 10^{-4}$ of the corpus at $k = 10$ (\zcref{fig:efficiency}). A pooled measurement shares this pass and the truncation, and its recall matches the estimator's to within $0.2$--$0.9$ percentage points on average (\zcref{tab:independence} in the appendix), but the estimator has three advantages over it. First, the estimator encodes nothing, whereas a pooled measurement rotates and quantizes every pool item for every configuration. Second, the estimator predicts the average over rotations directly, whereas a measurement reflects one rotation. Considering that recall varies by a median of $0.70$ percentage points from one rotation to the next (\zcref{rem:nearTies}), estimating the average takes $R$ encodings. Third, the codebook enters only through the isotropic sample of $C$ (\zcref{alg:cosTable} in the appendix), so a new codebook, such as Lloyd--Max levels, can be evaluated from a few thousand random directions, before it is implemented.

\begin{table}[t]
\centering
\caption{Measuring recall against estimating it, per configuration $(d, b)$, for $N$ corpus vectors, $Q$ queries, pools of $M = 20\eta k$ candidates per query, $T$ draws, and $R$ rotations. The exact top-$M$ of the sample queries ($O(QND)$, computed once) is shared by pooled measurement and the estimator, across all configurations.}
\label{tab:estCost}
\small
\begin{tabular}{@{}p{0.16\linewidth}p{0.26\linewidth}p{0.26\linewidth}p{0.24\linewidth}@{}}
\toprule
 & full measurement & pooled measurement & estimator \\
\midrule
vectors encoded & $N$ (the whole corpus) & $QM$ (only the pools) & none \\
arithmetic & $O(Nd^2)$ + quantizer on $N$, $O(QNd)$ scans & $O(QMd^2)$ + quantizer on $QM$ & $O(QMd)$ + $O(QMT)$ draws \\
memory & $N$ codes & $QM$ codes & $O(QM)$ scalars \\
rotations & one draw (median spread $0.70$ percentage points) & $R$ draws, $R$ times the cost & averaged by construction ($T$ draws) \\
truncation & none & pools of $M$ & pools of $M$ \\
new codebook & implement, re-encode & implement, re-encode pools & isotropic sample of $C$ \\
\bottomrule
\end{tabular}
\end{table}

\paragraph{Validation.}
We test the estimator in the setup of \zcref{sec:setup}. In distribution, the test queries are split into two halves: the estimator, which has no fitted parameters, predicts recall from one half, its choices are scored by the recall measured on the other, and the halves are then swapped. Out of distribution, it predicts from $500$ of VIBE's learn queries and is scored on the test queries. Pools have $M = 20\eta k$ candidates, and each query gets $T = 32$ draws. We ask four questions: how accurate the predicted recall is, with and without reranking; whether it finds the smallest configuration that reaches a target recall; whether it selects the right configuration within a budget; and what the two assumptions cost.

\paragraph{Accuracy.}
On configurations with measured recall of at least $80\%$, predicted recall@10 is within $0.61$ percentage points of the measured value on average in distribution ($0.58$ out of distribution; largest single error $2.5$), and recall@100 within $0.26$ ($0.21$) percentage points (\zcref{tab:recall-pred}). Over all configurations the errors are larger, $1.4$ percentage points in distribution and $5.0$ out of distribution at recall@10, and they come from configurations of low recall: there the compressed top-$k$ lies deep in the exact ranking, beyond the pool (see the truncation results below). Sampling from the exact law in \zcref{eq:recall-law}, a Gaussian with the exact moments in \zcref{eq:recall-mean,eq:recall-var}, and a Gaussian whose variance omits the $\psi(d)$ term give the same accuracy to within about $0.1$ percentage points. Over the oversampling factors $\eta \in \{1, 1.5, 2, 3, 5, 10\}$, the error on configurations with recall of at least $80\%$ stays within $0.10$--$0.61$ percentage points in distribution and $0.21$--$0.66$ out of distribution.

\begin{remark}[Near-ties]\label{rem:nearTies}
The recall of an encoder depends on the rotation that was drawn. Over $8$ Haar rotations, recall@10 varies with a median standard deviation of $0.70$ percentage points ($1.6$ at most; \zcref{tab:independence} in the appendix). Each configuration is encoded with its own rotation, so the difference between the measured recalls of two configurations has a standard deviation of about $\sqrt{2} \times 0.70 \approx 1$ percentage point. When their expected recalls differ by less than that, which of them retrieves better depends on the rotations rather than on $(d, b)$. We therefore count a selection as correct when the chosen configuration's measured recall is within $\delta = 1$ percentage point of the best, one standard deviation of the difference; the recall lost is reported without tolerance. Two of the estimator's four misses at $\delta = 0$ are such near-ties, of at most $0.7$ percentage points. The other two are one budget of imagenet-align at $\beta = 1/2$, at recall@10 and recall@100, where recall is about $25\%$ and truncation over-predicts one of the two configurations more than the other; with full pools and averaged over rotations, the two are within $0.7$ percentage points of each other (\zcref{tab:independence} in the appendix). Halving the tolerance to $\delta = 0.5$ percentage points lowers the estimator's counts by at most one and the law's by at most five.
\end{remark}

\paragraph{Targets.}
The smallest configuration $(d, b, \eta)$, by code bits $bd$ and then by $\eta$, that reaches a target recall of $90\%$, $95\%$, or $99\%$ is the same whether chosen on predicted or on measured recall in $96$ of $96$ cases, to within $\delta$ of the target: where the two choices differ, the recall of one of them is within $0.84$ percentage points of the target (\zcref{fig:rerank}; values in \zcref{tab:rerank} in the appendix). The law cannot make this choice, since distortion has no recall scale.

\paragraph{Selection.}
At budgets $\beta \geq 1/2$, the estimator picks the recall-best configuration, to within $\delta = 1$ percentage point (\zcref{rem:nearTies}), in all $66$ budgets in distribution and $14$ of $15$ out of distribution, counted once per query half; the miss is the imagenet-align budget of \zcref{rem:nearTies}. The law picks $61$ of $66$ and $11$ of $15$, and its misses cost $14.6$ and $11.6$ percentage points (\zcref{tab:recall-pred}). With reranking, the estimator's mean loss per budget stays at or below $0.4$ percentage points at every $\eta$. In distribution, oversampling hides the law's misses: its mean loss per budget at recall@10 falls from $0.66$ percentage points at $\eta = 1$ to $0.02$ at $\eta = 10$. Out of distribution it does not: the law's mean loss stays between $2.3$ and $3.4$ percentage points for every $\eta$, and reaches $10.6$ on a single budget, because its misses there are not reorderings near rank $k$ that a longer candidate list absorbs, but a subspace too small for the queries (\zcref{rem:ood}).

\begin{table}[t]
\centering
\caption{Choosing $(d, b)$ at a fixed budget. Picks counts the budgets with $\beta \geq 1/2$ where the selected configuration has the best measured recall, to within $1$ percentage point (\zcref{rem:nearTies}), counted once per query half. Recall lost indicates the total recall given up over those budgets, in percentage points. The error is the mean absolute difference between predicted and measured recall, in percentage points, over configurations with measured recall of at least $80\%$ (in parentheses, over all configurations).}
\label{tab:recall-pred}
\small
\begin{tabular}{lcccccc}
\toprule
 & \multicolumn{3}{c}{recall@10} & \multicolumn{3}{c}{recall@100} \\
\cmidrule(lr){2-4}\cmidrule(lr){5-7}
selector & picks & recall lost & error & picks & recall lost & error \\
\midrule
\multicolumn{7}{l}{\emph{in distribution}} \\
\zcref{eq:spectralLaw}, no queries & 61/66 & 14.6 & -- & 62/66 & 12.5 & -- \\
estimator & 66/66 & 1.2 & 0.61 (1.41) & 66/66 & 0.0 & 0.26 (0.82) \\
\midrule
\multicolumn{7}{l}{\emph{out of distribution}} \\
\zcref{eq:spectralLaw}, no queries & 11/15 & 11.6 & -- & 10/15 & 14.6 & -- \\
estimator & 14/15 & 1.2 & 0.58 (4.99) & 14/15 & 2.0 & 0.21 (3.76) \\
\bottomrule
\end{tabular}
\end{table}

\begin{figure}[t]
    \centering
    \figureorbox[width=0.98\linewidth]{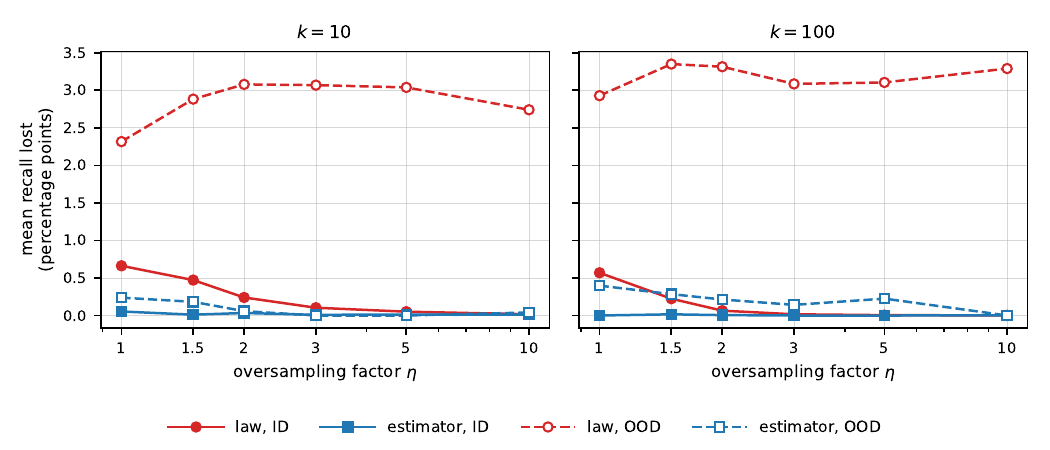}
    \caption{Recall after reranking: mean recall lost per budget by the configuration that the law (red) and the estimator (blue) select, against the oversampling factor $\eta$, in distribution (solid) and out of distribution (dashed), over all budgets.}
    \label{fig:rerank}
\end{figure}

\paragraph{Truncation.} We computed the predicted recall@$k$ as a function of the pool size, up to $M = 20{,}000$, and compare it with the prediction from the largest pool (\zcref{fig:efficiency}a; \zcref{fig:truncation} in the appendix). A pool of $M = 20k$ candidates, $10^{-5}$ to $4 \times 10^{-4}$ of the corpus, gives the same prediction as the largest pool to within the estimator's Monte Carlo noise: the two predictions differ by at most $0.2$ percentage points of recall@10 ($0.06$ of recall@100) on every configuration with recall of at least $80\%$, on every dataset. The difference is large only for configurations of low recall, up to $10$ percentage points for those with recall below $50\%$, which need larger pools. With reranking, $M = 20\eta k$ suffices for typical configurations, with a median change of zero at $\eta \in \{3, 10\}$ and a largest change below $0.8$ percentage points (\zcref{fig:truncationEta} in the appendix).

\paragraph{Independence.} Sharing one rotation among all candidates, as a real encoder does, shifts the measured recall of a configuration by up to $4.1$ percentage points in either direction and by at most $1.2$ percentage points on average per dataset, while the estimator matches an encoder with an independent rotation per candidate to within $0.3$ percentage points on average, as \zcref{lem:scoreLaw} predicts (\zcref{tab:independence} in the appendix).

\paragraph{Queries.}
The estimator's error falls quickly with the number of sample queries up to about $100$ queries, and slowly after that (\zcref{fig:efficiency}b; \zcref{fig:queries} in the appendix). In distribution, corpus documents can stand in for queries; out of distribution they cannot, since they follow the corpus distribution rather than the queries' (\zcref{tab:docs} in the appendix, \zcref{rem:ood}).

\begin{remark}[Out-of-distribution queries]\label{rem:ood}
When queries come from a different distribution than the corpus (text queries against image embeddings, for example), the principal subspace of the corpus is a poor subspace for them (PCA minimizes the distortion of the corpus, not the error of query scores; \zcref{sec:pcaOptimal}). The share of a vector's energy in the top-$D/2$ principal subspace of the corpus is the same for queries and corpus documents in distribution, to within $0.01$, but out of distribution it is $0.06$--$0.50$ for queries against $0.57$--$0.88$ for documents ($0.06$ against $0.83$ on cqadupstack-lemur). Truncation then costs more recall: halving $d$ at $b = 4$ loses $22$--$58$ percentage points of recall@10 out of distribution, against $2$--$13$ in distribution except on glove, whose spectrum is nearly flat, and on every out-of-distribution set the configurations with recall of at least $80\%$, if any, keep $d = D$. The laws of \zcref{sec:law} hold for these sets as they do in distribution, since they concern the corpus. But the law cannot see the queries: its choice misses in $4$ of $15$ budgets, and reranking does not hide these misses, with a mean loss of $2$--$3$ percentage points at every $\eta$ (\zcref{fig:rerank}; \zcref{tab:rerank} in the appendix). The estimator, given a sample of real queries, sees the mismatch and picks the recall-best configuration in every budget; corpus documents used as stand-in queries do not, since they follow the corpus (\zcref{tab:docs} in the appendix).
\end{remark}

Finally, in this work, we only consider the recall of exhaustive search over the compressed codes, without an index. Hence, the recall loss that we predict and measure is that of the encoder alone. An index only restricts which candidates are scored. When the visited set does not depend on the codes, as in IVF, the index adds misses only through neighbors it never visits, which no choice of $(d, b, \eta)$ recovers. How the best configuration shifts within an index and indexes whose traversal uses the codes (e.g., graphs navigated on compressed distances) are outside the scope of this paper.

\section{Related work}\label{sec:related}

\paragraph{Transform coding and high-resolution theory.}
Rotating a source to its Karhunen--Lo\`eve basis, discarding low-variance components, and scalar-quantizing the rest is classical transform coding, with bit allocation by \citet{Huang1963bitalloc} and reverse water-filling as the rate-distortion optimum for Gaussian sources \citep{Goyal2001transform, Gray1998quant}; parametric OPQ \citep{Ge2014opq} implements the same allocation for product quantization. Its distortion is the discarded energy plus the retained energy weighted by the quantizer's error, which is exact for Gaussian sources with independent coordinates and otherwise holds asymptotically in the rate. In the gain-shape setting \citep{Sabin1984product, Gersho1992vq}, \zcref{eq:exactLaw} differs in three ways: it is exact for any data at every rate after averaging over a Haar rotation; the quantization term is weighted by the mean retained norm $\bar{\rho}$, not the retained energy; and, as a consequence, PCA, which maximizes retained energy, is optimal only up to a Jensen gap, for every codebook at once (\zcref{sec:pcaOptimal}). Lloyd--Max quantization \citep{Lloyd1982quant, Max1960quant} and its uniqueness for log-concave densities \citep{Fleischer1964quant, Trushkin1982uniqueness} give \zcref{cor:lloydMax}, and Max's tables give the codebook constants of \zcref{tab:lloydMax} through \zcref{eq:cLimit}.

\paragraph{Rotation-based quantizers.}
DRIVE \citep{Vargaftik2021drive}, EDEN \citep{Vargaftik2022eden}, RaBitQ \citep{Gao2024rabitq}, its multi-bit extension \citep{Gao2025extrabitq}, and TurboQuant \citep{Zandieh2025turboquant} randomly rotate the full vector and quantize its coordinates; \citet{Ann2026blocksphere} compare their guarantees and \citet{Erez2026scaling} relates the EDEN scales to classical estimation theory. None has a subspace, so all operate at $\bar{\rho} = 1$. \citet{Gao2025extrabitq} prove that searching over rescaling factors finds the cosine-optimal codeword, the first half of \zcref{lem:gainShape} for the uniform grid; we add general level sets, the self-consistent gain, and the limit constant with its $1/d$ correction. EDEN's limit for Lloyd--Max levels at a fixed scale is $c^{\mathrm{LM}}_b(\infty)$, and \zcref{cor:lloydMax} shows that this scale is cosine-optimal. TurboQuant's exact finite-$d$ MSE identity under a Haar rotation is the $\bar{\rho} = 1$ case of the structure of \zcref{eq:exactLaw}, for a different decoder. Random or learned rotations play the same role in quantizing language models \citep{Tseng2024quipsharp, Ashkboos2024quarot, Liu2025spinquant}.

\paragraph{Dimensionality reduction plus quantization for retrieval.}
PCA-ITQ \citep{Gong2013itq}, \textsc{Ash} \citep{Tepper2026ash}, and LeanVec \citep{Tepper2024leanvec} project onto a subspace and then quantize, and LOPQ \citep{Kalantidis2014lopq} pairs landmarks with per-cell rotations for product quantization \citep{Jegou2011pq}. SAQ \citep{Li2025saq} and \citet{Sreeramji2026bitalloc} allocate bits across segments or coordinates under heuristic per-coordinate error models, which the law could replace; empirical sweeps over these choices are also common \citep{Kisako2026compression}.

\paragraph{Inner-product search and recall.}
ScaNN \citep{Guo2020scann} weights the quantization error by its component parallel to the data point, and norm-explicit quantization \citep{Dai2020neq} quantizes norm and direction separately, as the gain-shape code here does; under a Haar rotation, \zcref{lem:scoreLaw} makes ScaNN's point quantitative, with the parallel error moving the score in proportion to $\alpha_i$ and the orthogonal error in proportion to $r_i/\sqrt{d - 1}$. Methods that predict or control the recall of an index traversal per query \citep{Li2020laet, Chatzakis2025darth, Zhang2026adaef, Horchidan2025conann} take the distance estimates as given, and VDTuner \citep{Yang2024vdtuner} builds and measures an index per trial; we instead predict the recall lost to the estimates themselves (\zcref{sec:recallEst}). The closest work is the calibration model deployed in Elasticsearch \citep{Veasey2026autotune, Teofili2026autocalib}, which predicts recall after reranking from a small quantized sample, modeling every candidate's error as a zero-mean Gaussian with one shared variance; \zcref{lem:scoreLaw} instead gives each candidate its own exact distribution, from the constants of the law, without quantizing any data. The analysis of RaBitQ by \citet{Gao2024rabitq} is based on the same symmetry and uses it as a tail bound to choose which candidates to rerank.

\section{Conclusion}\label{sec:conclusion}

We have shown that, under a random rotation, the distortion of project-then-quantize encoders obeys an exact law, for any data and at every rate: the data enter through the mean retained norm and the codebook through one constant, and the classical transform-coding approximation becomes an identity. As a result, configuration, usually made by brute-force sweeping or by habit, becomes computable. From one eigendecomposition, we can extract the distortion of every dimension and bitrate and order the configurations by recall. PCA, usually chosen as the best linear reconstruction, also minimizes the distortion in front of any quantizer, up to a gap computable before quantizing. Our analysis also shows that the uniform grid, usually chosen because it enables fast integer scoring kernels, only costs a small accuracy fraction at practical bitrates. Finally, we derive an accurate and training-free estimator of recall from the exact law of each candidate's score error, with which one can find the smallest configuration that reaches a target recall. The estimator requires only a few dozen sample queries and avoids searching the quantized database.

\paragraph{Future work.}
(i) \emph{Query quantization.} Quantizing the query's projection adds an error independent of the database encoding, an additive term in each candidate's score-error variance; we will develop its exact decomposition and the floor it puts on the returns to subspace and bitrate refinement. (ii) \emph{Recall without assumptions.} A joint law for candidates that share a rotation, or a query-free estimator out of distribution, would make recall prediction as assumption-free as the distortion law. (iii) \emph{Structured rotations.} Rotations cheaper than a dense rotation, such as randomized Hadamard transforms \citep{Ailon2009fjlt, Tseng2024quipsharp}, are not Haar-distributed, and an analogue of \zcref{eq:exactLaw} for them is open. (iv) \emph{Indexes.} Restricting the estimator's pool to the candidates an index visits would predict recall within the index, shifting the best configuration. (v) \emph{Query latency.} Recall versus query latency is the natural tradeoff in vector search and understanding how to optimize for query latency at fixed recall is an important future step.

\bibliographystyle{tmlr}
\bibliography{dr_paper}

@inproceedings{Zandieh2025turboquant,
  title     = {{TurboQuant}: Online Vector Quantization with Near-optimal Distortion Rate},
  author    = {Zandieh, Amir and Daliri, Majid and Hadian, Majid and Mirrokni, Vahab},
  booktitle = {International Conference on Learning Representations (ICLR)},
  year      = {2026}
}

@article{Gao2025extrabitq,
  title   = {Practical and Asymptotically Optimal Quantization of High-Dimensional Vectors in {Euclidean} Space for Approximate Nearest Neighbor Search},
  author  = {Gao, Jianyang and Gou, Yutong and Xu, Yuexuan and Yang, Yongyi and Long, Cheng and Wong, Raymond Chi-Wing},
  journal = {Proceedings of the ACM on Management of Data},
  volume  = {3},
  number  = {3},
  pages   = {202:1--202:26},
  year    = {2025}
}

@inproceedings{Vargaftik2022eden,
  title     = {{EDEN}: Communication-Efficient and Robust Distributed Mean Estimation for Federated Learning},
  author    = {Vargaftik, Shay and Ben Basat, Ran and Portnoy, Amit and Mendelson, Gal and Ben-Itzhak, Yaniv and Mitzenmacher, Michael},
  booktitle = {International Conference on Machine Learning (ICML)},
  year      = {2022}
}

@article{Li2025saq,
  title   = {{SAQ}: Pushing the Limits of Vector Quantization through Code Adjustment and Dimension Segmentation},
  author  = {Li, Hui and Deng, Shiyuan and Yan, Xiao and Zhi, Xiangyu and Cheng, James},
  journal = {Proceedings of the ACM on Management of Data},
  volume  = {3},
  number  = {6},
  pages   = {359:1--359:25},
  year    = {2025}
}

@article{Kisako2026compression,
  title   = {When Is 0.1\% Enough? {Analyzing} the Combined Effects of Dimensionality Reduction and Quantization on Text Embedding Compression},
  author  = {Kisako, Riku and Tsukagoshi, Hayato and Sasano, Ryohei},
  year    = {2026},
  journal = {arXiv preprint arXiv:2606.01074}
}

@inproceedings{Sreeramji2026bitalloc,
  title     = {Quantization Beyond Uniform Bit Allocation},
  author    = {Sreeramji, K. S. and Basu, Sabyasachi and Krishnaswamy, Ravishankar and Shiragur, Kirankumar and Wang, Yujia},
  booktitle = {Workshop on Vector Databases (VecDB) at VLDB},
  year      = {2026}
}

@article{Ann2026blocksphere,
  title   = {Block-Sphere Vector Quantization},
  author  = {Ann, Heesang and Lee, Joongkyu and Oh, Min-hwan},
  year    = {2026},
  journal = {arXiv preprint arXiv:2605.19972}
}

@article{Erez2026scaling,
  title   = {A Note on Scaling in Randomly Rotated Quantization and Its Connection to the {CDEF} +1 {Pythagorean} Relation},
  author  = {Erez, Uri},
  year    = {2026},
  journal = {arXiv preprint arXiv:2609.08759}
}

@article{Huang1963bitalloc,
  title   = {Block Quantization of Correlated {Gaussian} Random Variables},
  author  = {Huang, J. J. Y. and Schultheiss, P. M.},
  journal = {IEEE Transactions on Communications Systems},
  volume  = {11},
  number  = {3},
  pages   = {289--296},
  year    = {1963}
}

@article{Goyal2001transform,
  title   = {Theoretical Foundations of Transform Coding},
  author  = {Goyal, Vivek K.},
  journal = {IEEE Signal Processing Magazine},
  volume  = {18},
  number  = {5},
  pages   = {9--21},
  year    = {2001}
}

@article{Lloyd1982quant,
  title   = {Least Squares Quantization in {PCM}},
  author  = {Lloyd, Stuart P.},
  journal = {IEEE Transactions on Information Theory},
  volume  = {28},
  number  = {2},
  pages   = {129--137},
  year    = {1982}
}

@article{Max1960quant,
  title   = {Quantizing for Minimum Distortion},
  author  = {Max, Joel},
  journal = {IRE Transactions on Information Theory},
  volume  = {6},
  number  = {1},
  pages   = {7--12},
  year    = {1960}
}

@inproceedings{Fleischer1964quant,
  title     = {Sufficient Conditions for Achieving Minimum Distortion in a Quantizer},
  author    = {Fleischer, P. E.},
  booktitle = {IEEE International Convention Record},
  year      = {1964}
}

@article{Trushkin1982uniqueness,
  title   = {Sufficient Conditions for Uniqueness of a Locally Optimal Quantizer for a Class of Convex Error Weighting Functions},
  author  = {Trushkin, Alexander V.},
  journal = {IEEE Transactions on Information Theory},
  volume  = {28},
  number  = {2},
  pages   = {187--198},
  year    = {1982}
}

@inproceedings{Tepper2026ash,
  title     = {{ASH}: Asymmetric Scalar Hashing With Learned Dimensionality Reduction for High-Fidelity Vector Quantization},
  author    = {Tepper, Mariano and Willke, Theodore},
  booktitle = {ACM International Conference on Information and Knowledge Management (CIKM)},
  year      = {2026}
}

@article{Gong2013itq,
  title   = {Iterative Quantization: A {Procrustean} Approach to Learning Binary Codes for Large-Scale Image Retrieval},
  author  = {Gong, Yunchao and Lazebnik, Svetlana and Gordo, Albert and Perronnin, Florent},
  journal = {IEEE Transactions on Pattern Analysis and Machine Intelligence},
  volume  = {35},
  number  = {12},
  pages   = {2916--2929},
  year    = {2013}
}

@article{Gao2024rabitq,
  title   = {{RaBitQ}: Quantizing High-Dimensional Vectors with a Theoretical Error Bound for Approximate Nearest Neighbor Search},
  author  = {Gao, Jianyang and Long, Cheng},
  journal = {Proceedings of the ACM on Management of Data},
  volume  = {2},
  number  = {3},
  pages   = {167:1--167:27},
  year    = {2024}
}

@article{Gray1998quant,
  title   = {Quantization},
  author  = {Gray, Robert M. and Neuhoff, David L.},
  journal = {IEEE Transactions on Information Theory},
  volume  = {44},
  number  = {6},
  pages   = {2325--2383},
  year    = {1998}
}

@incollection{Ball1997convex,
  title     = {An Elementary Introduction to Modern Convex Geometry},
  author    = {Ball, Keith},
  booktitle = {Flavors of Geometry},
  series    = {MSRI Publications},
  volume    = {31},
  publisher = {Cambridge University Press},
  pages     = {1--58},
  year      = {1997}
}

@article{Ge2014opq,
  title   = {Optimized Product Quantization},
  author  = {Ge, Tiezheng and He, Kaiming and Ke, Qifa and Sun, Jian},
  journal = {IEEE Transactions on Pattern Analysis and Machine Intelligence},
  volume  = {36},
  number  = {4},
  pages   = {744--755},
  year    = {2014}
}

@article{Sabin1984product,
  title   = {Product Code Vector Quantizers for Waveform and Voice Coding},
  author  = {Sabin, Michael J. and Gray, Robert M.},
  journal = {IEEE Transactions on Acoustics, Speech, and Signal Processing},
  volume  = {32},
  number  = {3},
  pages   = {474--488},
  year    = {1984}
}

@book{Gersho1992vq,
  title     = {Vector Quantization and Signal Compression},
  author    = {Gersho, Allen and Gray, Robert M.},
  publisher = {Kluwer Academic Publishers},
  year      = {1992}
}

@article{Conway1982lattice,
  title   = {Fast Quantizing and Decoding Algorithms for Lattice Quantizers and Codes},
  author  = {Conway, John H. and Sloane, Neil J. A.},
  journal = {IEEE Transactions on Information Theory},
  volume  = {28},
  number  = {2},
  pages   = {227--232},
  year    = {1982}
}

@book{Conway1999sphere,
  title     = {Sphere Packings, Lattices and Groups},
  author    = {Conway, John H. and Sloane, Neil J. A.},
  edition   = {3},
  publisher = {Springer},
  year      = {1999}
}

@article{Fischer1986pyramid,
  title   = {A Pyramid Vector Quantizer},
  author  = {Fischer, Thomas R.},
  journal = {IEEE Transactions on Information Theory},
  volume  = {32},
  number  = {4},
  pages   = {568--583},
  year    = {1986}
}

@article{Hui2001uniform,
  title   = {Asymptotic Analysis of Optimal Fixed-Rate Uniform Scalar Quantization},
  author  = {Hui, Dennis and Neuhoff, David L.},
  journal = {IEEE Transactions on Information Theory},
  volume  = {47},
  number  = {3},
  pages   = {957--977},
  year    = {2001}
}

@article{Tepper2024leanvec,
  title   = {{LeanVec}: Searching Vectors Faster by Making Them Fit},
  author  = {Tepper, Mariano and Bhati, Ishwar Singh and Aguerrebere, Cecilia and Hildebrand, Mark and Willke, Theodore L.},
  journal = {Transactions on Machine Learning Research},
  year    = {2024}
}

@inproceedings{Vargaftik2021drive,
  title     = {{DRIVE}: One-bit Distributed Mean Estimation},
  author    = {Vargaftik, Shay and Ben Basat, Ran and Portnoy, Amit and Mendelson, Gal and Ben-Itzhak, Yaniv and Mitzenmacher, Michael},
  booktitle = {Advances in Neural Information Processing Systems (NeurIPS)},
  year      = {2021}
}

@inproceedings{Tseng2024quipsharp,
  title     = {{QuIP\#}: Even Better {LLM} Quantization with {Hadamard} Incoherence and Lattice Codebooks},
  author    = {Tseng, Albert and Chee, Jerry and Sun, Qingyao and Kuleshov, Volodymyr and De Sa, Christopher},
  booktitle = {International Conference on Machine Learning (ICML)},
  year      = {2024}
}

@inproceedings{Ashkboos2024quarot,
  title     = {{QuaRot}: Outlier-Free 4-Bit Inference in Rotated {LLMs}},
  author    = {Ashkboos, Saleh and Mohtashami, Amirkeivan and Croci, Maximilian L. and Li, Bo and Cameron, Pashmina and Jaggi, Martin and Alistarh, Dan and Hoefler, Torsten and Hensman, James},
  booktitle = {Advances in Neural Information Processing Systems (NeurIPS)},
  year      = {2024}
}

@inproceedings{Liu2025spinquant,
  title     = {{SpinQuant}: {LLM} Quantization with Learned Rotations},
  author    = {Liu, Zechun and Zhao, Changsheng and Fedorov, Igor and Soran, Bilge and Choudhary, Dhruv and Krishnamoorthi, Raghuraman and Chandra, Vikas and Tian, Yuandong and Blankevoort, Tijmen},
  booktitle = {International Conference on Learning Representations (ICLR)},
  year      = {2025}
}

@inproceedings{Kalantidis2014lopq,
  title     = {Locally Optimized Product Quantization for Approximate Nearest Neighbor Search},
  author    = {Kalantidis, Yannis and Avrithis, Yannis},
  booktitle = {IEEE Conference on Computer Vision and Pattern Recognition (CVPR)},
  year      = {2014}
}

@article{Jegou2011pq,
  title   = {Product Quantization for Nearest Neighbor Search},
  author  = {J{\'e}gou, Herv{\'e} and Douze, Matthijs and Schmid, Cordelia},
  journal = {IEEE Transactions on Pattern Analysis and Machine Intelligence},
  volume  = {33},
  number  = {1},
  pages   = {117--128},
  year    = {2011}
}

@inproceedings{Guo2020scann,
  title     = {Accelerating Large-Scale Inference with Anisotropic Vector Quantization},
  author    = {Guo, Ruiqi and Sun, Philip and Lindgren, Erik and Geng, Quan and Simcha, David and Chern, Felix and Kumar, Sanjiv},
  booktitle = {International Conference on Machine Learning (ICML)},
  year      = {2020}
}

@inproceedings{Dai2020neq,
  title     = {Norm-Explicit Quantization: Improving Vector Quantization for Maximum Inner Product Search},
  author    = {Dai, Xinyan and Yan, Xiao and Ng, Kelvin K. W. and Liu, Jie and Cheng, James},
  booktitle = {AAAI Conference on Artificial Intelligence (AAAI)},
  year      = {2020}
}

@inproceedings{Li2020laet,
  title     = {Improving Approximate Nearest Neighbor Search through Learned Adaptive Early Termination},
  author    = {Li, Conglong and Zhang, Minjia and Andersen, David G. and He, Yuxiong},
  booktitle = {ACM SIGMOD International Conference on Management of Data (SIGMOD)},
  year      = {2020}
}

@article{Chatzakis2025darth,
  title   = {{DARTH}: Declarative Recall Through Early Termination for Approximate Nearest Neighbor Search},
  author  = {Chatzakis, Manos and Papakonstantinou, Yannis and Palpanas, Themis},
  journal = {Proceedings of the ACM on Management of Data},
  volume  = {3},
  number  = {4},
  pages   = {242:1--242:26},
  year    = {2025}
}

@article{Zhang2026adaef,
  title   = {Distribution-Aware Exploration for Adaptive {HNSW} Search},
  author  = {Zhang, Chao and Miller, Ren{\'e}e J.},
  journal = {Proceedings of the ACM on Management of Data},
  volume  = {4},
  number  = {1},
  pages   = {25:1--25:27},
  year    = {2026}
}

@article{Horchidan2025conann,
  title   = {{ConANN}: Conformal Approximate Nearest Neighbor Search},
  author  = {Horchidan, Sonia and Zeiher, Fabian and Bostr{\"o}m, Henrik and Carbone, Paris},
  journal = {Proceedings of the VLDB Endowment},
  volume  = {19},
  number  = {1},
  pages   = {29--42},
  year    = {2025}
}

@inproceedings{Yang2024vdtuner,
  title     = {{VDTuner}: Automated Performance Tuning for Vector Data Management Systems},
  author    = {Yang, Tiannuo and Hu, Wen and Peng, Wangqi and Li, Yusen and Li, Jianguo and Wang, Gang and Liu, Xiaoguang},
  booktitle = {IEEE International Conference on Data Engineering (ICDE)},
  year      = {2024}
}

@misc{Veasey2026autotune,
  title        = {How {Elasticsearch} Auto-Tunes Vector Quantization to Hit Your Recall Target},
  author       = {Veasey, Thomas and Teofili, Tommaso},
  year         = {2026},
  howpublished = {\url{https://www.elastic.co/search-labs/blog/vector-quantization-auto-calibration-elasticsearch}},
  note         = {Elasticsearch Labs blog}
}

@misc{Teofili2026autocalib,
  title        = {17\% Faster Search, Zero Config: Auto-Calibrating Vector Quantization in {Elasticsearch}},
  author       = {Teofili, Tommaso and Veasey, Thomas},
  year         = {2026},
  howpublished = {\url{https://www.elastic.co/search-labs/blog/vector-quantization-auto-calibration-diskbbq}},
  note         = {Elasticsearch Labs blog}
}

@article{Jaasaari2025vibe,
  title   = {{VIBE}: Vector Index Benchmark for Embeddings},
  author  = {J{\"a}{\"a}saari, Elias and Hyv{\"o}nen, Ville and Ceccarello, Matteo and Roos, Teemu and Aum{\"u}ller, Martin},
  year    = {2025},
  journal = {arXiv preprint arXiv:2505.17810}
}

@article{Ailon2009fjlt,
  author    = {Ailon, Nir and Chazelle, Bernard},
  title     = {The Fast {J}ohnson--{L}indenstrauss Transform and Approximate Nearest Neighbors},
  journal   = {SIAM Journal on Computing},
  volume    = {39},
  number    = {1},
  pages     = {302--322},
  year      = {2009}
}

@inproceedings{santhanam-etal-2022-colbertv2,
  title     = {{ColBERTv2}: Effective and Efficient Retrieval via Lightweight Late Interaction},
  author    = {Santhanam, Keshav and Khattab, Omar and Saad-Falcon, Jon and Potts, Christopher and Zaharia, Matei},
  booktitle = {Conference of the North American Chapter of the Association for Computational Linguistics (NAACL)},
  year      = {2022}
}

\appendix

\section{Datasets}\label{sec:datasetsAppendix}

All experiments on real data use the embedding datasets of the VIBE benchmark \citep{Jaasaari2025vibe}, listed in \zcref{tab:datasets}: the eleven in-distribution sets, whose queries are held-out vectors from the same source as the corpus, and five out-of-distribution sets, whose queries come from a different source (text queries against image or document embeddings). VIBE's two attention datasets (keys and queries of a language model's attention heads) are not embeddings and are outside the scope of this paper.

\paragraph{Corpora, queries, and ground truth.} Every corpus is used in full. Recall is measured on the $1{,}000$ test queries of each dataset against the exact top-$100$ by the dataset's metric; our exact computation reproduces VIBE's ground truth (overlap of the top-$100$ at least $0.999$, the remainder being ties). Datasets with the cosine metric are normalized; the normalized and inner-product datasets are used as given. For agnews (Euclidean), candidates are ranked by $2\langle\vect{q}, \vect{x}\rangle - \norm{\vect{x}}{2}^2$ with the exact norm stored, so its score error is twice the inner-product error. The estimator of \zcref{sec:recallEst} predicts from $500$ queries that are disjoint from the ones it is scored on: for in-distribution sets, the test queries are split into two halves, each predicting the recall measured on the other; for out-of-distribution sets, $500$ queries are drawn from VIBE's held-out query set, and the recall is measured on the test queries. Corpus documents used as stand-in queries ($500$ random corpus vectors) are excluded from their own ranking.

\paragraph{Landmarks.} Landmarks are the leaves of a hierarchical $k$-means tree with fan-out $32$. The corpus is first split into $\min(32, C)$ clusters; the $C$ leaves are divided among them in proportion to their sizes, and each cluster is split recursively in the same way until it is allotted a single leaf. Each split runs Lloyd's algorithm for $20$ iterations on a sample of at most $256$ vectors per centroid. In all our runs the tree has exactly $C$ leaves; for $C = 32$ it is flat $k$-means. We use three regimes, representative of graph indexes, in-memory IVF, and on-disk IVF: $C = 32$, $C \approx \sqrt{N}$, and $C \approx N/256$. Out-of-distribution sets use $C \approx \sqrt{N}$ only. The law holds for any choice of landmarks; the choice only determines which spectrum is measured. Vectors that coincide with their landmark (at most $106$, on cqadupstack-lemur, and at most $32$ elsewhere) have no shape and are excluded from shape averages.

\paragraph{Configurations and scoring.} The second-moment matrix of the shapes and its eigenbasis are computed on the full corpus. Each configuration $(d, b)$, with $d \in \{D, D/2, D/4, D/8\}$ and $b \in \{1, 2, 4\}$, uses its own Haar rotation and the cosine quantizer on $\set{L}_b^d$, with the stored norm (and, for the comparison in \zcref{sec:recall}, the unbiased gain). Compressed codes are scored exhaustively with the score of \zcref{eq:ashScore}, without index probing and without reranking candidates with full-precision vectors, so the measured recall loss comes only from the encoder. Our recall is therefore that of the compressed codes alone, and it is comparable to the end-to-end recalls reported by VIBE, whose methods typically rerank their candidates with full-precision vectors, only through $\eta$. Recall@$k$ is the overlap of the exact and compressed top-$k$, for $k \in \{10, 100\}$. Recall after reranking is computed from the same compressed rankings: reranking the compressed top-$\eta k$ with full-precision vectors returns exactly the true neighbors among them, so $k$-recall@$\eta k$ is the overlap of the exact top-$k$ with the compressed top-$\eta k$, for $\eta \in \{1, 1.5, 2, 3, 5, 10\}$.

\paragraph{Estimator settings.} The estimator uses pools of the $M = 20\eta k$ candidates with the highest exact scores, $T = 32$ draws per query, and, per configuration, an isotropic sample of $8{,}000$ cosines $C$ (\zcref{alg:cosTable}). All random draws use fixed seeds. A selection compares the configurations with equal code bits $B = bd$, at the ambient bitrate $\beta = B/D$; a pick is correct when the selected configuration has the best measured recall, and each budget is counted once per query half. For the cheapest configuration that reaches a target recall, configurations $(d, b, \eta)$ are ordered by code bits $bd$ and then by $\eta$.

\paragraph{Truncation and independence.} Truncation: for each configuration, we compute the predicted recall@$k$ at $\eta = 1$ with pools of $M = fk$ candidates, $f \in \{2, 5, 10, 20, 50, 100, 200, 500, 1000\}$ with $fk \leq 20{,}000$, and report the bias as the difference from the prediction with $M = 20{,}000$. With reranking, the sweep uses $\eta \in \{3, 10\}$ at $k = 10$, $M = f\eta k$ for $f \in \{2, 5, 10, 20, 50, 100, 200\}$ up to $20{,}000$, and one query half. Independence: for the first $100$ test queries and their top-$1000$ exact candidates, we re-encode the candidates of each configuration three ways: with one Haar rotation shared by all candidates, as the encoder does (averaged over $8$ rotations); with an independent rotation per candidate, drawn from $256$ Haar rotations; and with the estimator. Recall@10 is computed within the pool, so the three are comparable. This experiment runs on yahoo, glove, laion, and imagenet-align at $C \approx \sqrt{N}$, and on landmark-nomic at $C = 32$.

\begin{table}[h]
    \centering
    \begin{talltblr}[
        caption={Datasets, from VIBE \citep{Jaasaari2025vibe}. Type as given by VIBE; ID: in-distribution queries, OOD: out-of-distribution queries. $N$: corpus size; $D$: dimension; $C$: number of landmarks in the $\sqrt{N}$ and $N/256$ regimes ($C = 32$ is the third regime; OOD sets use the $\sqrt{N}$ regime only).},
        label={tab:datasets},
    ]{
        width=\linewidth,
        colspec={lllrrlrr},
        hline{1,Z}={1pt,solid},
        hline{2}={0.5pt,solid},
        hline{13}={0.4pt,dashed},
        row{1}={font=\itshape},
        cells={font=\small},
    }
        dataset & type & split & $N$ & $D$ & metric & $C \approx \sqrt{N}$ & $C \approx N/256$ \\
        agnews-mxbai & text & ID & 769{,}382 & 1024 & euclidean & 877 & 3{,}005 \\
        arxiv-nomic & text & ID & 1{,}344{,}643 & 768 & normalized & 1{,}160 & 5{,}253 \\
        dpr-jina & text & ID & 20{,}969{,}760 & 768 & normalized & 4{,}579 & 81{,}913 \\
        glove & word & ID & 1{,}192{,}514 & 200 & cosine & 1{,}092 & 4{,}658 \\
        gooaq-distilroberta & text & ID & 1{,}475{,}024 & 768 & normalized & 1{,}215 & 5{,}762 \\
        imagenet-clip & image & ID & 1{,}281{,}167 & 512 & normalized & 1{,}132 & 5{,}005 \\
        inaturalist-resnet & image & ID & 499{,}000 & 2048 & cosine & 706 & 1{,}949 \\
        landmark-dino & image & ID & 760{,}757 & 768 & cosine & 872 & 2{,}972 \\
        landmark-nomic & image & ID & 760{,}757 & 768 & normalized & 872 & 2{,}972 \\
        msmarco-qwen & text & ID & 8{,}840{,}823 & 1024 & normalized & 2{,}973 & 34{,}534 \\
        yahoo-minilm & text & ID & 677{,}305 & 384 & normalized & 823 & 2{,}646 \\
        hotpotqa-harrier & text & OOD & 5{,}233{,}329 & 640 & normalized & 2{,}288 & -- \\
        imagenet-align & text-to-image & OOD & 1{,}281{,}167 & 640 & normalized & 1{,}132 & -- \\
        laion-clip & text-to-image & OOD & 1{,}000{,}448 & 512 & normalized & 1{,}000 & -- \\
        yandex & text-to-image & OOD & 1{,}000{,}000 & 200 & cosine & 1{,}000 & -- \\
        cqadupstack-lemur & multi-vector & OOD & 457{,}149 & 2048 & ip & 676 & -- \\
    \end{talltblr}
\end{table}

\begin{table}[t]
    \centering
    \begin{talltblr}[
        caption={Spectral decay of the datasets of \zcref{tab:datasets}, measured on the normalized landmark
        residuals of the full corpus ($C \approx \sqrt{N}$). $d_{\mathrm{eff}}$ is the effective rank
        (participation ratio) of the second-moment spectrum; $\tau_d$ is the spectral tail beyond dimension $d$
        (the subspace term of \zcref{lem:threeTerm} for the principal subspace); $\alpha$ is a descriptive
        power-law fit over ranks $[10, D/2]$; $v_d$ is the variance $v(\mat{P})$ of the retained norms of the
        principal subspace (\zcref{cor:spectralLaw}). The tails and $v_d$, not $\alpha$, are what
        \zcref{eq:spectralLaw} consumes. $s_{D/2}$: median share of a vector's energy in the top-$D/2$ principal
        subspace, for test queries / corpus documents (\zcref{rem:ood}). Above the dashed line: in-distribution queries; below: out of
        distribution.},
        label={tab:spectra},
    ]{
        colspec={lcccccccccc},
        colsep=4pt,
        hline{1,Z}={1pt,solid},
        hline{2}={0.5pt,solid},
        hline{13}={0.4pt,dashed},
        row{1}={font=\itshape},
        cells={font=\small},
    }
        dataset & $D$ & $d_{\mathrm{eff}}$ & $\tau_{D/2}$ & $\tau_{D/4}$ & $\tau_{D/8}$ & $\alpha$ & $v_{D/2}$ & $v_{D/4}$ & $v_{D/8}$ & $s_{D/2}$ \\
        agnews-mxbai & 1024 & 243 & 0.033 & 0.173 & 0.388 & 1.10 & 3.5e-05 & 7.0e-04 & 2.5e-03 & 0.90/0.90 \\
        arxiv-nomic & 768 & 229 & 0.056 & 0.248 & 0.458 & 0.87 & 3.6e-05 & 6.5e-04 & 2.1e-03 & 0.90/0.90 \\
        dpr-jina & 768 & 360 & 0.162 & 0.378 & 0.579 & 0.68 & 4.7e-04 & 1.9e-03 & 3.4e-03 & 0.85/0.86 \\
        glove & 200 & 197 & 0.454 & 0.712 & 0.848 & 0.08 & 1.7e-03 & 3.8e-03 & 5.2e-03 & 0.58/0.57 \\
        gooaq-distilroberta & 768 & 265 & 0.063 & 0.250 & 0.493 & 0.91 & 1.3e-04 & 1.9e-03 & 5.6e-03 & 0.95/0.95 \\
        imagenet-clip & 512 & 174 & 0.140 & 0.345 & 0.527 & 0.73 & 1.3e-03 & 3.3e-03 & 4.8e-03 & 0.84/0.84 \\
        inaturalist-resnet & 2048 & 258 & 0.047 & 0.150 & 0.295 & 1.14 & 5.2e-04 & 3.4e-03 & 9.5e-03 & 0.99/0.99 \\
        landmark-dino & 768 & 276 & 0.128 & 0.326 & 0.515 & 0.78 & 2.4e-04 & 1.6e-03 & 3.9e-03 & 0.89/0.89 \\
        landmark-nomic & 768 & 162 & 0.072 & 0.212 & 0.385 & 1.04 & 1.7e-04 & 1.4e-03 & 3.7e-03 & 0.95/0.95 \\
        msmarco-qwen & 1024 & 339 & 0.079 & 0.259 & 0.474 & 0.87 & 6.0e-05 & 6.3e-04 & 1.8e-03 & 0.94/0.94 \\
        yahoo-minilm & 384 & 217 & 0.176 & 0.447 & 0.653 & 0.50 & 8.7e-04 & 4.1e-03 & 7.3e-03 & 0.86/0.86 \\
        hotpotqa-harrier & 640 & 390 & 0.190 & 0.480 & 0.685 & 0.39 & 9.0e-04 & 2.2e-03 & 3.1e-03 & 0.50/0.59 \\
        imagenet-align & 640 & 261 & 0.171 & 0.391 & 0.575 & 0.64 & 2.9e-03 & 9.4e-03 & 1.7e-02 & 0.25/0.88 \\
        laion-clip & 512 & 216 & 0.212 & 0.426 & 0.592 & 0.62 & 2.0e-03 & 6.8e-03 & 7.9e-03 & 0.37/0.82 \\
        yandex & 200 & 169 & 0.344 & 0.613 & 0.776 & 0.26 & 3.3e-03 & 5.9e-03 & 7.0e-03 & 0.39/0.57 \\
        cqadupstack-lemur & 2048 & 1041 & 0.170 & 0.399 & 0.606 & 0.57 & 8.1e-05 & 3.4e-04 & 6.0e-04 & 0.06/0.83 \\
    \end{talltblr}
\end{table}

\begin{table}[t]
    \centering
    \begin{talltblr}[
        caption={The law against recall, $C \approx \sqrt{N}$. Spearman: rank correlation between predicted distortion from \zcref{eq:spectralLaw} and measured recall loss $1 - \text{recall@10}$ over the twelve configurations of each dataset. Law error: maximum relative error of the predicted against the measured distortion. Picks: budgets (configurations with equal code bits $bd$) where the configuration with the smallest predicted distortion has the best recall@10, to within $1$ percentage point (\zcref{rem:nearTies}), at $\beta \geq 1/2$ and over all budgets with at least two configurations; in parentheses, the recall@10 lost, in percentage points, when it does not. Recall with the stored norm.},
        label={tab:lawRecall},
    ]{
        width=\linewidth,
        colspec={lX[c]X[c]X[c]X[c]},
        hline{1,Z}={1pt,solid},
        hline{2}={0.5pt,solid},
        cells={font=\small},
    }
        dataset & Spearman & law error & picks, $\beta \geq \frac12$ & picks, all \\
        agnews-mxbai & 0.986 & 0.72\% & 3/3 & 4/4 \\
        arxiv-nomic & 0.993 & 0.53\% & 3/3 & 4/4 \\
        dpr-jina & 0.993 & 0.72\% & 3/3 & 4/4 \\
        glove & 1.000 & 1.08\% & 3/3 & 4/4 \\
        gooaq-distilroberta & 0.993 & 1.34\% & 3/3 & 4/4 \\
        imagenet-clip & 0.986 & 1.11\% & 2/3 ($1.8$) & 2/4 ($3.2$) \\
        inaturalist-resnet & 0.986 & 3.30\% & 2/3 ($1.1$) & 3/4 ($1.1$) \\
        landmark-dino & 0.979 & 0.90\% & 2/3 ($3.5$) & 3/4 ($4.4$) \\
        landmark-nomic & 1.000 & 1.08\% & 3/3 & 4/4 \\
        msmarco-qwen & 0.993 & 0.45\% & 3/3 & 4/4 \\
        yahoo-minilm & 1.000 & 1.49\% & 3/3 & 4/4 \\
        hotpotqa-harrier & 1.000 & 0.62\% & 3/3 & 4/4 \\
        imagenet-align & 0.979 & 3.53\% & 1/3 ($3.4$) & 2/4 ($3.4$) \\
        laion-clip & 0.972 & 1.79\% & 2/3 ($5.6$) & 3/4 ($5.6$) \\
        yandex & 0.993 & 1.38\% & 3/3 & 4/4 \\
        cqadupstack-lemur & 0.979 & 0.13\% & 2/3 ($2.6$) & 3/4 ($2.6$) \\
    \end{talltblr}
\end{table}

\begin{table}[h]
\centering
\caption{The unbiased gain against the stored norm, $C \approx \sqrt{N}$: recall@10 with the unbiased gain minus recall@10 with the stored norm, on the same codes, in percentage points. Median over the four dimensions $d$ at each bitrate $b$, and the largest difference in absolute value over all twelve configurations.}
\label{tab:gains}
\small
\begin{tabular}{llcccc}
\toprule
 & & \multicolumn{3}{c}{median difference} & \\
\cmidrule(lr){3-5}
dataset & split & $b = 1$ & $b = 2$ & $b = 4$ & largest difference \\
\midrule
agnews-mxbai & ID & $+2.80$ & $+0.73$ & $+0.10$ & 5.0 \\
arxiv-nomic & ID & $+3.17$ & $+0.72$ & $+0.07$ & 5.7 \\
dpr-jina & ID & $+4.10$ & $+1.13$ & $+0.13$ & 4.5 \\
glove & ID & $-1.06$ & $-0.25$ & $-0.02$ & 1.8 \\
gooaq-distilroberta & ID & $+4.05$ & $+1.19$ & $+0.06$ & 6.0 \\
imagenet-clip & ID & $+4.34$ & $+1.30$ & $+0.07$ & 6.6 \\
inaturalist-resnet & ID & $+7.21$ & $+1.04$ & $-0.04$ & 12.3 \\
landmark-dino & ID & $+2.23$ & $+0.45$ & $+0.02$ & 6.2 \\
landmark-nomic & ID & $+7.84$ & $+2.11$ & $+0.12$ & 9.8 \\
msmarco-qwen & ID & $+4.17$ & $+1.18$ & $+0.04$ & 5.4 \\
yahoo-minilm & ID & $+1.51$ & $+0.69$ & $+0.02$ & 3.8 \\
\midrule
hotpotqa-harrier & OOD & $+1.00$ & $+0.32$ & $-0.00$ & 2.6 \\
imagenet-align & OOD & $-1.66$ & $-1.86$ & $-0.36$ & 3.9 \\
laion-clip & OOD & $-2.20$ & $-0.98$ & $-0.11$ & 4.0 \\
yandex & OOD & $-0.43$ & $+0.14$ & $-0.00$ & 1.5 \\
cqadupstack-lemur & OOD & $+0.35$ & $+0.72$ & $+0.02$ & 1.4 \\
\bottomrule
\end{tabular}
\end{table}

\section{\texorpdfstring{Results with $C = 32$ and $C \approx N/256$}{Results with C = 32 and C = N/256}}\label{sec:otherRegimes}

We repeat \zcref{tab:lawRecall,tab:recall-pred} for the in-distribution datasets with $C = 32$ and $C \approx N/256$ in \zcref{tab:lawRecall-32,tab:recall-pred-32,tab:lawRecall-n256,tab:recall-pred-n256}. The results match those of the main text. The law's rank correlation is at least $0.96$ with $C = 32$ and $0.98$ with $C \approx N/256$, and its choice is the recall-best, to within $1$ percentage point, in $31$ and $32$ of $33$ budgets. On configurations with recall of at least $80\%$, the estimator's error is $0.54$ and $0.53$ percentage points at recall@10 ($0.28$ and $0.24$ at recall@100), and it picks the recall-best configuration, to within $1$ percentage point, in all $66$ budget halves in both regimes, at recall@10 and recall@100. After reranking, the estimator's mean loss per budget stays below $0.2$ percentage points over $\eta \in \{1, \ldots, 10\}$, while the law's mean loss at recall@10 falls from $0.72$ and $0.43$ percentage points at $\eta = 1$ to $0.06$ and $0.05$ at $\eta = 10$, as in the main text (\zcref{tab:rerank} in \zcref{sec:estimatorAppendix}).

\begin{table}[t]
    \centering
    \begin{talltblr}[
        caption={The law against recall, $C = 32$. Spearman: rank correlation between predicted distortion from \zcref{eq:spectralLaw} and measured recall loss $1 - \text{recall@10}$ over the twelve configurations of each dataset. Law error: maximum relative error of the predicted against the measured distortion. Picks: budgets (configurations with equal code bits $bd$) where the configuration with the smallest predicted distortion has the best recall@10, to within $1$ percentage point (\zcref{rem:nearTies}), at $\beta \geq 1/2$ and over all budgets with at least two configurations; in parentheses, the recall@10 lost, in percentage points, when it does not. Recall with the stored norm. In-distribution datasets.},
        label={tab:lawRecall-32},
    ]{
        width=\linewidth,
        colspec={lX[c]X[c]X[c]X[c]},
        hline{1,Z}={1pt,solid},
        hline{2}={0.5pt,solid},
        cells={font=\small},
    }
        dataset & Spearman & law error & picks, $\beta \geq \frac12$ & picks, all \\
        agnews-mxbai & 0.972 & 0.59\% & 3/3 & 4/4 \\
        arxiv-nomic & 0.986 & 0.58\% & 3/3 & 3/4 ($2.0$) \\
        dpr-jina & 0.986 & 0.78\% & 3/3 & 4/4 \\
        glove & 1.000 & 1.44\% & 3/3 & 4/4 \\
        gooaq-distilroberta & 0.993 & 1.25\% & 3/3 & 4/4 \\
        imagenet-clip & 0.993 & 1.11\% & 2/3 ($3.5$) & 3/4 ($3.5$) \\
        inaturalist-resnet & 0.958 & 2.70\% & 3/3 & 4/4 \\
        landmark-dino & 0.986 & 0.89\% & 3/3 & 4/4 \\
        landmark-nomic & 0.986 & 1.23\% & 2/3 ($2.3$) & 3/4 ($2.3$) \\
        msmarco-qwen & 0.986 & 0.45\% & 3/3 & 4/4 \\
        yahoo-minilm & 0.993 & 1.46\% & 3/3 & 4/4 \\
    \end{talltblr}
\end{table}

\begin{table}[t]
\centering
\caption{Choosing $(d, b)$ at a fixed budget, $C = 32$. Picks counts the budgets with $\beta \geq 1/2$ where the selected configuration has the best measured recall, to within $1$ percentage point (\zcref{rem:nearTies}), counted once per query half. Recall lost indicates the total recall given up over those budgets, in percentage points. The error is the mean absolute difference between predicted and measured recall, in percentage points, over configurations with measured recall of at least $80\%$ (in parentheses, over all configurations).}
\label{tab:recall-pred-32}
\small
\begin{tabular}{lcccccc}
\toprule
 & \multicolumn{3}{c}{recall@10} & \multicolumn{3}{c}{recall@100} \\
\cmidrule(lr){2-4}\cmidrule(lr){5-7}
selector & picks & recall lost & error & picks & recall lost & error \\
\midrule
\multicolumn{7}{l}{\emph{in distribution}} \\
\zcref{eq:spectralLaw}, no queries & 61/66 & 15.9 & -- & 60/66 & 11.1 & -- \\
estimator & 66/66 & 0.6 & 0.54 (1.47) & 66/66 & 0.3 & 0.28 (0.98) \\
\bottomrule
\end{tabular}
\end{table}

\begin{table}[t]
    \centering
    \begin{talltblr}[
        caption={The law against recall, $C \approx N/256$. Spearman: rank correlation between predicted distortion from \zcref{eq:spectralLaw} and measured recall loss $1 - \text{recall@10}$ over the twelve configurations of each dataset. Law error: maximum relative error of the predicted against the measured distortion. Picks: budgets (configurations with equal code bits $bd$) where the configuration with the smallest predicted distortion has the best recall@10, to within $1$ percentage point (\zcref{rem:nearTies}), at $\beta \geq 1/2$ and over all budgets with at least two configurations; in parentheses, the recall@10 lost, in percentage points, when it does not. Recall with the stored norm. In-distribution datasets.},
        label={tab:lawRecall-n256},
    ]{
        width=\linewidth,
        colspec={lX[c]X[c]X[c]X[c]},
        hline{1,Z}={1pt,solid},
        hline{2}={0.5pt,solid},
        cells={font=\small},
    }
        dataset & Spearman & law error & picks, $\beta \geq \frac12$ & picks, all \\
        agnews-mxbai & 0.993 & 0.74\% & 3/3 & 4/4 \\
        arxiv-nomic & 0.993 & 0.51\% & 3/3 & 4/4 \\
        dpr-jina & 0.986 & 0.63\% & 3/3 & 4/4 \\
        glove & 1.000 & 0.93\% & 3/3 & 4/4 \\
        gooaq-distilroberta & 0.993 & 1.35\% & 3/3 & 4/4 \\
        imagenet-clip & 0.986 & 1.13\% & 3/3 & 4/4 \\
        inaturalist-resnet & 0.993 & 3.33\% & 3/3 & 4/4 \\
        landmark-dino & 0.979 & 0.89\% & 2/3 ($3.6$) & 3/4 ($4.2$) \\
        landmark-nomic & 1.000 & 1.05\% & 3/3 & 4/4 \\
        msmarco-qwen & 0.993 & 0.45\% & 3/3 & 4/4 \\
        yahoo-minilm & 1.000 & 1.49\% & 3/3 & 4/4 \\
    \end{talltblr}
\end{table}

\begin{table}[t]
\centering
\caption{Choosing $(d, b)$ at a fixed budget, $C \approx N/256$. Picks counts the budgets with $\beta \geq 1/2$ where the selected configuration has the best measured recall, to within $1$ percentage point (\zcref{rem:nearTies}), counted once per query half. Recall lost indicates the total recall given up over those budgets, in percentage points. The error is the mean absolute difference between predicted and measured recall, in percentage points, over configurations with measured recall of at least $80\%$ (in parentheses, over all configurations).}
\label{tab:recall-pred-n256}
\small
\begin{tabular}{lcccccc}
\toprule
 & \multicolumn{3}{c}{recall@10} & \multicolumn{3}{c}{recall@100} \\
\cmidrule(lr){2-4}\cmidrule(lr){5-7}
selector & picks & recall lost & error & picks & recall lost & error \\
\midrule
\multicolumn{7}{l}{\emph{in distribution}} \\
\zcref{eq:spectralLaw}, no queries & 63/66 & 9.5 & -- & 63/66 & 9.4 & -- \\
estimator & 66/66 & 0.3 & 0.53 (1.36) & 66/66 & 0.1 & 0.24 (0.80) \\
\bottomrule
\end{tabular}
\end{table}

\section{Additional estimator experiments}\label{sec:estimatorAppendix}

The experiments behind the truncation, independence, and query paragraphs of \zcref{sec:recallEst}, with $C \approx \sqrt{N}$.

\begin{figure}[h]
    \centering
    \figureorbox[width=\linewidth]{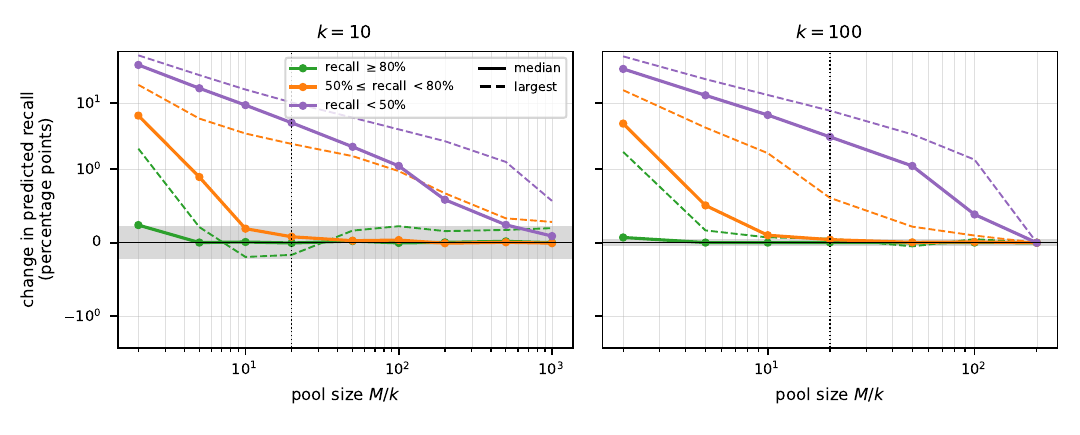}
    \caption{Truncation: change of the predicted recall with a pool of $M$ candidates against the prediction with the largest pool ($20{,}000$ candidates), $C \approx \sqrt{N}$, for configurations grouped by measured recall; solid: median over configurations, dashed: the change largest in absolute value. Dotted: $M = 20k$. Gray band: the estimator's Monte Carlo noise ($T = 32$ draws), the largest change on configurations with recall of at least $80\%$ for $M \geq 50k$.}
    \label{fig:truncation}
\end{figure}

\begin{figure}[h]
    \centering
    \figureorbox[width=0.6\linewidth]{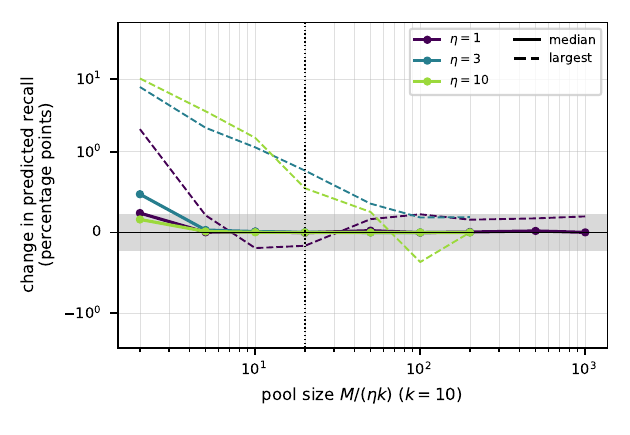}
    \caption{Truncation with reranking: change of the predicted $k$-recall@$\eta k$ ($k = 10$) with a pool of $M$ candidates against the prediction with the largest pool ($20{,}000$ candidates), $C \approx \sqrt{N}$, against $M/(\eta k)$, for configurations with measured recall after reranking of at least $80\%$; one color per $\eta$ ($\eta = 1$ from \zcref{fig:truncation}); solid: median over configurations, dashed: the change largest in absolute value; dotted: $M = 20\eta k$; gray: the estimator's Monte Carlo noise.}
    \label{fig:truncationEta}
\end{figure}

\emph{Truncation with reranking.} We repeat the sweep for the recall after reranking, $k$-recall@$\eta k$ at $k = 10$, with pools of $M = f\eta k$ candidates, on configurations whose measured recall after reranking is at least $80\%$ (\zcref{fig:truncationEta}). At $M = 20\eta k$ the median change against the largest pool is zero for $\eta \in \{3, 10\}$, and the largest is $0.77$ and $0.55$ percentage points. The largest changes come from configurations that reach $80\%$ recall only through heavy reranking, whose true neighbors start deep in the compressed ranking. With $M = 50\eta k$, the largest change is $0.36$ and $0.25$ percentage points.

\emph{Independence.} On five datasets, we compare the recall measured with one rotation shared by all candidates, as in the encoder, with the recall of an encoder that draws an independent rotation per candidate, within the pools of the first $100$ test queries (\zcref{tab:independence}). The estimator matches the independent encoder to within $0.3$ percentage points on average on every dataset. On average over configurations, sharing the rotation shifts the measured recall by at most $0.3$ percentage points on four datasets and upward by $1.2$ on landmark-nomic with $C = 32$, where the estimator is therefore slightly conservative.

\begin{table}[h]
\centering
\caption{Independence: recall@10 within the pools of the first $100$ test queries ($M = 1000$), with one Haar rotation shared by all candidates as in the encoder (mean over $8$ rotations), with an independent rotation per candidate, and predicted by the estimator, in percentage points, mean over the twelve configurations. Shared, ind.\ (independent) and est.\ (estimator): the three recalls; range: smallest and largest shared $-$ ind.\ over configurations; spread: standard deviation of the shared-rotation recall over the $8$ rotations, range over configurations.}
\label{tab:independence}
\small
\setlength{\tabcolsep}{4pt}
\begin{tabular}{llccccc}
\toprule
dataset & $C$ & shared $-$ ind. & range & est. $-$ ind. & $|$est. $-$ shared$|$ & spread \\
\midrule
glove & $\sqrt{N}$ & $+0.12$ & $-0.9$, $+1.4$ & $+0.14$ & 0.22 & 0.3--0.9 \\
landmark-nomic & $32$ & $+1.15$ & $-0.6$, $+4.1$ & $+0.26$ & 0.91 & 0.3--1.1 \\
yahoo-minilm & $32$ & $+0.13$ & $-1.3$, $+1.9$ & $-0.32$ & 0.57 & 0.3--1.3 \\
yahoo-minilm & $\sqrt{N}$ & $-0.11$ & $-1.2$, $+1.1$ & $-0.16$ & 0.31 & 0.3--1.3 \\
imagenet-align & $\sqrt{N}$ & $-0.03$ & $-1.5$, $+2.5$ & $-0.10$ & 0.28 & 0.4--1.5 \\
laion-clip & $\sqrt{N}$ & $+0.28$ & $-0.9$, $+1.8$ & $+0.32$ & 0.26 & 0.3--1.1 \\
\bottomrule
\end{tabular}
\end{table}

\begin{figure}[h]
    \centering
    \figureorbox[width=\linewidth]{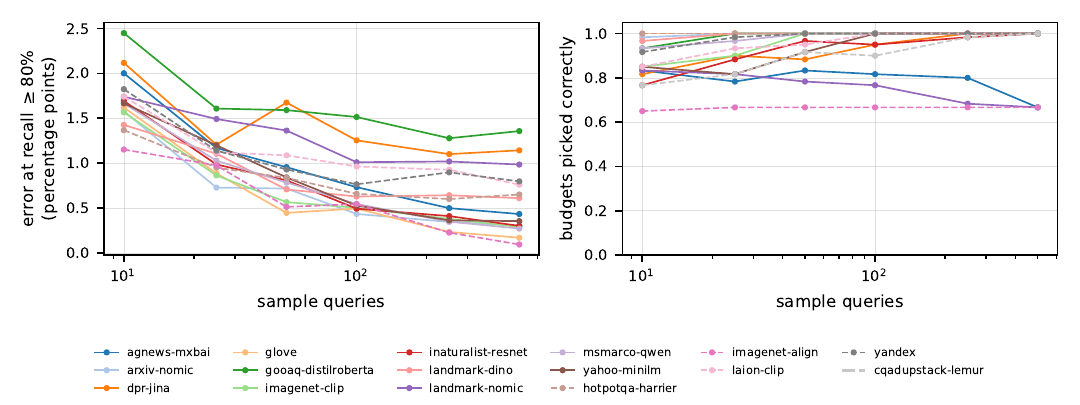}
    \caption{Number of sample queries: mean absolute error of the predicted recall@10 over configurations with measured recall of at least $80\%$ (left), and fraction of budgets with $\beta \geq 1/2$ where the estimator picks the recall-best configuration (right), against the number of queries it predicts from (mean over $20$ random subsets). Solid: in distribution; dashed: out of distribution. There is no line on the left for cqadupstack-lemur, where no configuration reaches $80\%$ recall.}
    \label{fig:queries}
\end{figure}

\emph{Documents as queries.} In distribution, $500$ corpus documents used as pseudo-queries predict recall to within $0.9$ percentage points on configurations with recall of at least $80\%$, as accurately as real queries, and they lead to the same choices within $\delta = 1$ percentage point. Out of distribution they are off by $2$--$12$ percentage points, since they follow the corpus rather than the queries (\zcref{tab:docs}, \zcref{rem:ood}).

\begin{table}[h]
\centering
\caption{Corpus documents as queries, $C \approx \sqrt{N}$: mean absolute error of the predicted recall, in percentage points, over configurations with measured recall of at least $80\%$ (in parentheses, over all configurations), predicting from real queries (the protocol of \zcref{sec:recallEst}) or from $500$ corpus documents. On cqadupstack-lemur no configuration reaches $80\%$ recall (--).}
\label{tab:docs}
\small
\begin{tabular}{llcccc}
\toprule
 & & \multicolumn{2}{c}{recall@10} & \multicolumn{2}{c}{recall@100} \\
\cmidrule(lr){3-4}\cmidrule(lr){5-6}
dataset & split & queries & documents & queries & documents \\
\midrule
agnews-mxbai & ID & 0.54 (0.8) & 0.21 (0.3) & 0.10 (0.2) & 0.10 (0.2) \\
arxiv-nomic & ID & 0.35 (0.7) & 0.14 (0.7) & 0.23 (0.4) & 0.38 (0.7) \\
dpr-jina & ID & 1.34 (1.7) & 0.40 (0.9) & 0.17 (0.7) & 0.39 (1.1) \\
glove & ID & 0.32 (5.2) & 0.30 (5.5) & 0.09 (4.3) & 0.02 (4.6) \\
gooaq-distilroberta & ID & 1.23 (2.2) & 0.57 (1.2) & 0.78 (1.3) & 0.22 (0.3) \\
imagenet-clip & ID & 0.39 (0.6) & 0.30 (0.5) & 0.24 (0.3) & 0.06 (0.4) \\
inaturalist-resnet & ID & 0.37 (1.0) & 0.30 (0.3) & 0.26 (0.4) & 0.09 (0.2) \\
landmark-dino & ID & 0.47 (0.7) & 0.23 (0.3) & 0.28 (0.5) & 0.19 (0.4) \\
landmark-nomic & ID & 0.78 (1.1) & 0.32 (0.2) & 0.14 (0.2) & 0.10 (0.2) \\
msmarco-qwen & ID & 0.25 (0.5) & 0.48 (1.1) & 0.18 (0.2) & 0.34 (0.9) \\
yahoo-minilm & ID & 0.34 (1.0) & 0.63 (2.7) & 0.08 (0.4) & 0.86 (2.2) \\
\midrule
hotpotqa-harrier & OOD & 0.65 (3.3) & 2.17 (14.4) & 0.08 (1.8) & 2.84 (16.3) \\
imagenet-align & OOD & 0.09 (4.8) & 11.74 (34.1) & 0.20 (2.9) & 7.47 (28.5) \\
laion-clip & OOD & 0.76 (5.3) & 8.60 (31.2) & 0.36 (4.3) & 7.65 (31.8) \\
yandex & OOD & 0.80 (3.9) & 9.30 (24.7) & 0.21 (2.7) & 6.56 (24.8) \\
cqadupstack-lemur & OOD & -- (7.5) & -- (44.5) & -- (7.1) & -- (45.1) \\
\bottomrule
\end{tabular}
\end{table}

\emph{Reranking.} The values behind \zcref{fig:rerank}, and the same results with $C = 32$ and $C \approx N/256$, are in \zcref{tab:rerank}.

\begin{table}[h]
\centering
\caption{Recall after reranking: mean recall lost per budget, in percentage points, by the configuration that the law and the estimator select, against the oversampling factor $\eta$, over all budgets; with $C \approx \sqrt{N}$ in and out of distribution (the values of \zcref{fig:rerank}), and with $C = 32$ and $C \approx N/256$ in distribution. The largest loss of the law on a single budget, out of distribution, is $10.6$ points.}
\label{tab:rerank}
\small
\setlength{\tabcolsep}{4pt}
\begin{tabular}{llcccccccc}
\toprule
 & & \multicolumn{2}{c}{$\sqrt{N}$, in dist.} & \multicolumn{2}{c}{$\sqrt{N}$, out of dist.} & \multicolumn{2}{c}{$C = 32$} & \multicolumn{2}{c}{$C \approx N/256$} \\
\cmidrule(lr){3-4}\cmidrule(lr){5-6}\cmidrule(lr){7-8}\cmidrule(lr){9-10}
$k$ & $\eta$ & law & est. & law & est. & law & est. & law & est. \\
\midrule
10 & 1 & 0.66 & 0.05 & 2.32 & 0.24 & 0.72 & 0.03 & 0.43 & 0.01 \\
 & 1.5 & 0.47 & 0.01 & 2.88 & 0.18 & 0.47 & 0.01 & 0.24 & 0.00 \\
 & 2 & 0.24 & 0.03 & 3.08 & 0.06 & 0.32 & 0.03 & 0.14 & 0.00 \\
 & 3 & 0.10 & 0.01 & 3.07 & 0.00 & 0.17 & 0.03 & 0.08 & 0.00 \\
 & 5 & 0.05 & 0.01 & 3.04 & 0.00 & 0.10 & 0.01 & 0.10 & 0.00 \\
 & 10 & 0.02 & 0.01 & 2.74 & 0.04 & 0.06 & 0.00 & 0.05 & 0.01 \\
\midrule
100 & 1 & 0.57 & 0.00 & 2.93 & 0.40 & 0.51 & 0.01 & 0.43 & 0.01 \\
 & 1.5 & 0.22 & 0.02 & 3.35 & 0.28 & 0.19 & 0.00 & 0.15 & 0.00 \\
 & 2 & 0.06 & 0.01 & 3.31 & 0.21 & 0.04 & 0.01 & 0.03 & 0.01 \\
 & 3 & 0.02 & 0.00 & 3.08 & 0.14 & 0.01 & 0.00 & 0.00 & 0.00 \\
 & 5 & 0.01 & 0.00 & 3.10 & 0.22 & 0.01 & 0.00 & 0.00 & 0.00 \\
 & 10 & 0.00 & 0.00 & 3.29 & 0.00 & 0.01 & 0.01 & 0.01 & 0.01 \\
\bottomrule
\end{tabular}
\end{table}

\section{The recall estimator}\label{sec:recallAlg}

In \zcref{alg:cosTable,alg:recallEst} we give the estimator of \zcref{sec:recallEst} for a set $\set{K}$ of configurations $(d, b)$ and a gain $h$ ($h = 1$ for the stored norm, $h = 1/\cos$ for the unbiased gain). The codebook enters only through a sample of the cosine $C$ of \zcref{eq:isoConstant} for each $(d, b)$, drawn on uniformly random directions; \zcref{alg:cosTable} tabulates it once, offline, and independently of the data, and the same sample gives $c_b(d)$ and $\psi_b(d)$. In \zcref{alg:recallEst}, exact scores are computed once per query and shared by all configurations; per configuration and query, the cost is $O(Md)$ for the projections and $O(TM)$ for the draws, and no vector is encoded. Quantities that are recomputed for each configuration inside its loop are written without their $(d, b)$ index.

\begin{algorithm}[h]
\caption{Tabulating the codebook cosine.}\label{alg:cosTable}
\DontPrintSemicolon
\KwIn{configurations $\set{K}$; for each $(d, b) \in \set{K}$, a direction quantizer $\quant_{d, b} : S^{d-1} \to S^{d-1}$ (e.g., the cosine quantizer \zcref{eq:quantcos} on $\set{L}_b^d$); sample size $n$}
\KwOut{samples $\{C^{(m)}_{d, b}\}_{m=1}^n$, and the constants $c_b(d)$ and $\psi_b(d)$, for every $(d, b) \in \set{K}$}
\ForEach{$(d, b) \in \set{K}$}{
    \For{$m = 1, \ldots, n$}{
        draw $\vect{z} \sim \mathcal{N}(\vect{0}, \mat{I}_d)$ and set $\vect{w} \gets \vect{z}/\norm{\vect{z}}{2}$ \tcp*[l]{$\vect{w} \sim \mathrm{Unif}(S^{d-1})$}
        $C^{(m)}_{d, b} \gets \langle\vect{w}, \quant_{d, b}(\vect{w})\rangle$\;
    }
    $c_b(d) \gets \frac{1}{n}\sum_m 2\bigl(1 - C^{(m)}_{d, b}\bigr)$ \tcp*[l]{\zcref{eq:isoConstant}}
    $\psi_b(d) \gets$ sample variance of $\{C^{(m)}_{d, b}\}_{m=1}^n$\;
}
\Return{$\{C^{(m)}_{d, b}\}$, $c_b(d)$, $\psi_b(d)$ for every $(d, b) \in \set{K}$}\;
\end{algorithm}

\begin{algorithm}[h]
\caption{Recall estimator (\zcref{sec:recallEst}).}\label{alg:recallEst}
\DontPrintSemicolon
\KwIn{database $\{\vect{x}_i\}_{i=1}^N$ with landmarks $\vect{\mu}_i$, gains $g_i = \norm{\vect{x}_i - \vect{\mu}_i}{2}$, and shapes $\widetilde{\vect{x}}_i$; eigenbasis of $\widetilde{\mat{\Sigma}}$, with $\mat{P}_d$ its top-$d$ part; sample queries $\set{Q}$; configurations $\set{K}$; for each $(d, b) \in \set{K}$, the sample $\{C^{(m)}_{d, b}\}_{m=1}^n$ of \zcref{alg:cosTable}; gain $h$; rank $k$; oversampling factor $\eta$; candidate pool size $M$; number of draws $T$}
\KwOut{predicted recall after reranking, $k$-recall@$\eta k$, for every $(d, b) \in \set{K}$}
$\mathrm{rec}_{d, b} \gets 0$ for all $(d, b) \in \set{K}$\;
\ForEach{$\vect{q} \in \set{Q}$}{
    $\sigma_i \gets g_i\langle\vect{q}, \widetilde{\vect{x}}_i\rangle + \langle\vect{q}, \vect{\mu}_i\rangle$ for all $i$ \tcp*[l]{exact scores}
    $\set{I} \gets$ indices of the $M$ largest $\sigma_i$\;
    $\set{N} \gets$ indices of the $k$ largest $\sigma_i$\;
    \ForEach{$(d, b) \in \set{K}$}{
        \ForEach{$i \in \set{I}$}{
            $\vect{q}_i \gets \vect{q} - \vect{\mu}_i$\;
            $\rho_i \gets \norm{\mat{P}_d\widetilde{\vect{x}}_i}{2}$\;
            $s_i \gets \langle\mat{P}_d\vect{q}_i, \mat{P}_d\widetilde{\vect{x}}_i\rangle$\;
            $t_i \gets \langle\vect{q}_i, \widetilde{\vect{x}}_i\rangle - s_i$\;
            $\alpha_i \gets s_i/\rho_i$\;
            $r_i \gets \bigl(\norm{\mat{P}_d\vect{q}_i}{2}^2 - \alpha_i^2\bigr)^{1/2}$\;
        }
        \For{$\tau = 1, \ldots, T$}{
            \ForEach{$i \in \set{I}$}{
                draw $C$ uniformly from $\{C^{(m)}_{d, b}\}_{m=1}^n$ and $\xi = 2B - 1$ with $B \sim \mathrm{Beta}\bigl(\tfrac{d-2}{2}, \tfrac{d-2}{2}\bigr)$\;
                $e_i \gets g_i\bigl(t_i + s_i - h(C)\bigl(\alpha_i C + r_i\sqrt{1 - C^2}\,\xi\bigr)\bigr)$ \tcp*[l]{\zcref{eq:recall-law}}
                $\widehat{\sigma}_i \gets \sigma_i - e_i$ \tcp*[l]{compressed score}
            }
            $\widehat{\set{N}} \gets$ indices of the $\eta k$ largest $\widehat{\sigma}_i$, $i \in \set{I}$\;
            $\mathrm{rec}_{d, b} \gets \mathrm{rec}_{d, b} + |\widehat{\set{N}} \cap \set{N}|/(k\,T\,|\set{Q}|)$\;
        }
    }
}
\Return{$\{\mathrm{rec}_{d, b}\}_{(d, b) \in \set{K}}$}\;
\end{algorithm}

\section{\texorpdfstring{The $1/d$ correction}{The 1/d correction}}\label{sec:cbExpansion}

The expansion below follows from a delta-method computation around the self-consistent gain. We do not make the interchange of limit and supremum rigorous, and instead validate every constant against the exact quantizer by Monte Carlo (after the derivation).

\begin{remark}\label{rem:cbExpansion}
Fix $b \geq 2$ and let $s^*$ be the maximizer in \zcref{eq:cbLimit}, $Q \defeq \mathrm{rd}_{s^*}(g)$, $A \defeq \mathbb{E}[gQ]$, $B \defeq \mathbb{E}[Q^2]$, $\chi_b \defeq A/\sqrt{B}$, and $R(s) \defeq A(s)/\sqrt{B(s)}$. Then
\begin{equation}
    c_b(d) \;=\; c_b(\infty) \;-\; \frac{\kappa_b}{d} \;+\; o\bigl(\tfrac{1}{d}\bigr),
    \qquad
    \kappa_b \defeq 2\bigl(\nu_b + \omega_b\bigr) ,
    \label{eq:cbExpansion}
\end{equation}
where, writing $\mathrm{m}_{ij} \defeq \mathbb{E}[g^i Q^j]$,
\begin{align}
    \nu_b
    &\defeq
    \frac{3\chi_b}{8}\Bigl(\frac{\mathrm{m}_{04} - B^2}{B^2} + 2\Bigr)
    + \frac{\chi_b}{4}\,\frac{\mathrm{m}_{22} - B}{B}
    - \frac{1}{2\sqrt{B}}\Bigl(\frac{\mathrm{m}_{13} - AB}{B} + \mathrm{m}_{31} - A\Bigr) ,
    \label{eq:betaConstant}
    \\
    \omega_b
    &\defeq
    \frac{|R''(s^*)|}{2}\,
    \frac{\operatorname{Var}\bigl(Q^2 - s^* g Q\bigr)}{\bigl(A - s^* A'(s^*)\bigr)^2} ,
    \label{eq:gammaConstant}
\end{align}
with $A'(s) = \tfrac{2}{s^3}\sum_{k=1}^{m-1} k^2 \phi(k/s)$. For $b = 1$ the expansion holds with $\kappa_1 = \tfrac{1}{2}\sqrt{2/\pi}$ (exactly, from the Gamma-ratio formula), and $\omega_1 = 0$. Numerically, $\kappa_1 = 0.3989$, $\kappa_2 = 0.4048$, $\kappa_3 = 0.3368$, $\kappa_4 = 0.2769$, $\kappa_8 = 0.1503$.
\end{remark}

\begin{proof}[Derivation]
By \zcref{eq:gainShapeSup}, $\cos\theta = \sup_s \widehat{A}(s)/(\widehat{B}(s)\widehat{G})^{1/2}$. The argument has three parts. \emph{(i) Localization.} Each of $\widehat{A}(s), \widehat{B}(s), \widehat{G}$ is an average of $d$ independent terms with sub-Gaussian (for $\widehat{A}$, sub-exponential) tails, uniformly over $s$ in the compact interval of \zcref{prop:cbLimit}; by bounded differences and a union bound over the $O(d)$ breakpoints of the step functions, $\sup_s |\widehat{A} - A| + \sup_s |\widehat{B} - B| = O(\sqrt{\log d / d})$ with probability $1 - d^{-2}$, so the empirical maximizer $\hat{s}$ satisfies $|\hat{s} - s^*| \to 0$ at the same rate and the complementary event contributes $o(1/d)$ to the bounded cosine. \emph{(ii) Neutrality of the breakpoints.} $\widehat{A}(s)$ and $\widehat{B}(s)$ are piecewise constant: when $s$ crosses $k/|g_j|$, coordinate $j$ moves one level, changing $(\widehat{A}, \widehat{B})$ by $(|g_j|, 2k)/d$ with $|g_j| = k/s$ at the crossing. The induced first-order change of the ratio $\widehat{A}/(\widehat{B}\widehat{G})^{1/2}$ is proportional to $f_A\,k/s + 2 f_B\,k$, which vanishes identically at $s = \widehat{B}/\widehat{A}$; this is the same algebra as the self-consistency in \zcref{eq:cbLimit}, now at the empirical values. Consequently the jump noise enters the maximum only at second order, $O(1/d^2)$ per the crossing-intensity computation, and the maximization behaves as that of a smooth function of $s$. \emph{(iii) Expansion.} The empirical gain solves $\hat{s} = \widehat{B}(\hat{s})/\widehat{A}(\hat{s})$; linearizing around $s^*$ and using $B' = 2sA'$,
\begin{equation*}
    \hat{s} - s^*
    =
    \frac{(\widehat{B} - B) - s^* (\widehat{A} - A)}{A - s^* A'(s^*)}
    + o_P\bigl(d^{-1/2}\bigr) ,
\end{equation*}
whose numerator is a centered average of the i.i.d.\ variables $Q_j^2 - s^* g_j Q_j$; hence $\mathbb{E}[(\hat{s} - s^*)^2] = \operatorname{Var}(Q^2 - s^* gQ)/(d\,(A - s^*A')^2) + o(1/d)$, and the second-order Taylor expansion of the maximum, $\sup_s R(s) \text{ vs } R(s^*)$, contributes $\tfrac{1}{2}|R''(s^*)|\,\mathbb{E}[(\hat{s}-s^*)^2] = \omega_b/d + o(1/d)$ to $\mathbb{E}[C]$. At the frozen gain $s^*$, the standard delta method for the smooth ratio $(\widehat{A}, \widehat{B}, \widehat{G}) \mapsto \widehat{A}/(\widehat{B}\widehat{G})^{1/2}$ at $(A, B, 1)$ contributes the Hessian-covariance term $\nu_b / d + o(1/d)$, which is \zcref{eq:betaConstant} after inserting $\operatorname{Var}(g^2) = 2$ and the covariances of $(gQ, Q^2, g^2)$. Summing, $\mathbb{E}[C] = \chi_b + (\nu_b + \omega_b)/d + o(1/d)$, i.e., \zcref{eq:cbExpansion}.
\end{proof}

Every constant above was validated against the exact quantizer by Monte Carlo before being stated: the frozen-gain term matches $\nu_b$ (e.g., $d\,(\mathbb{E}[\cos_{\text{fix}}] - \chi_2) = 0.0894$ at $d = 128$ against $\nu_2 = 0.0894$), the gain term is flat in $d$ over $d \in [16, 512]$ at $b = 2$ ($\omega_2$: measured $0.113$--$0.119$ against \zcref{eq:gammaConstant} $= 0.11298$; a $d^{-2/3}$ alternative is excluded), and $b = 3$ converges to $\omega_3 = 0.13495$ by $d = 512$. Convergence slows as $b$ grows because the curvature $|R''(s^*)|$ entering \zcref{eq:gammaConstant} collapses ($-0.231$, $-0.055$, $-0.0087$, $-1.3 \times 10^{-6}$ for $b = 2, 3, 4, 8$), so at practical $d$ the $b = 8$ constant is far into the preasymptotic regime; the law in \zcref{eq:spectralLaw} is insensitive to this since $c_8 \leq 10^{-4}$ is negligible at every $d$. With \zcref{eq:cbLimit,eq:cbExpansion}, the codebook constants are analytic to first order in $1/d$. Against the Monte-Carlo values used throughout, the expansion is within $0.7\%$ for $b \leq 2$ at every $d \in [96, 1536]$, and within $2.5\%$ for $b = 4$ once $d \geq 192$ ($8\%$ at $d = 96$); at $b = 8$ it is preasymptotic at every practical $d$, which is harmless because $c_8$ is negligible. Where the expansion is accurate, the spectral law contains no measured quantity besides the spectrum; elsewhere $c_b(d)$ is tabulated once, independently of the data.

\section{A non-asymptotic certificate}\label{sec:covering}

The closed forms of \zcref{sec:lloydMax,sec:cbExpansion} are exact in the limit and accurate to $o(1/d)$. A statement that holds at every $d$, for every vector and not only on average, needs a different argument. The next lemma bounds the angular term deterministically, with the $4^{-b}$ rate that Bennett's high-resolution approximation \citep[Section~4.3]{Gray1998quant} predicts, for the cosine quantizer itself rather than for a noise model of it.

\begin{lemmarep}\label{lem:coveringBound}
Fix $b \geq 1$ and let $\set{C} = \set{L}_b^d$ be the mid-riser codebook with levels $\{\pm\tfrac{1}{2}, \pm\tfrac{3}{2}, \ldots, \pm\tfrac{2^b - 1}{2}\}$ per coordinate. For $\vect{u} \in \Real^d \setminus \{\vect{0}\}$ define
\begin{equation}
    \mathcal{B}(\vect{u})
    \;\defeq\;
    \frac{d\,\norm{\vect{u}}{\infty}^2}{(2^b - 1)^2\,\norm{\vect{u}}{2}^2} .
    \label{eq:coveringB}
\end{equation}
Then $1 - \cos\angle(\vect{u}, \quantcos(\vect{u})) \leq 1$ always, and whenever $\mathcal{B}(\vect{u}) < 1$,
\begin{equation}
    1 - \cos\angle(\vect{u}, \quantcos(\vect{u}))
    \;\leq\;
    \frac{\mathcal{B}(\vect{u})}{\bigl(1 - \sqrt{\mathcal{B}(\vect{u})}\bigr)^2} ;
    \label{eq:coveringBound}
\end{equation}
in particular the bound is at most $4\,\mathcal{B}(\vect{u})$ whenever $\mathcal{B}(\vect{u}) \leq 1/4$.
\end{lemmarep}

\begin{proof}
Since $\quantcos$ maximizes the cosine over $\set{C}$ and $\set{C}$ contains a codeword with entries $\pm\tfrac{1}{2}$ matching the signs of the non-zero coordinates of $\vect{u}$, whose inner product with $\vect{u}$ is $\tfrac{1}{2}\norm{\vect{u}}{1} \geq 0$, the achieved cosine is non-negative, which gives the trivial bound and also $1 - \cos\theta \leq 1 - \cos^2\theta = \sin^2\theta$ for the achieved angle $\theta$. For the main bound we exhibit a feasible codeword. Set $t \defeq (2^b - 1)/(2\norm{\vect{u}}{\infty})$ and let $\vect{v}$ round each coordinate of $t\vect{u}$ to the nearest codebook level. No coordinate is clipped, because $|t u_j| \leq (2^b - 1)/2$, the largest level; rounding preserves signs, so $\langle t\vect{u}, \vect{v}\rangle \geq 0$; and the per-coordinate error is at most $1/2$, so $\vect{e} \defeq \vect{v} - t\vect{u}$ satisfies $\norm{\vect{e}}{2}^2 \leq d/4$. Writing $\theta_{\vect{v}}$ for the angle between $\vect{u}$ and $\vect{v}$, the distance from $\vect{v}$ to the line spanned by $\vect{u}$ is $\norm{\vect{v}}{2}\sin\theta_{\vect{v}}$ and equals the norm of the component of $\vect{e}$ orthogonal to $\vect{u}$, so $\sin\theta_{\vect{v}} \leq \norm{\vect{e}}{2}/\norm{\vect{v}}{2}$. Since $t\norm{\vect{u}}{2} = \tfrac{\sqrt{d}}{2}\,\mathcal{B}(\vect{u})^{-1/2}$ and $\norm{\vect{v}}{2} \geq t\norm{\vect{u}}{2} - \norm{\vect{e}}{2} \geq \tfrac{\sqrt{d}}{2}\bigl(\mathcal{B}(\vect{u})^{-1/2} - 1\bigr) > 0$, we obtain $\sin^2\theta_{\vect{v}} \leq \mathcal{B}(\vect{u})/(1 - \sqrt{\mathcal{B}(\vect{u})})^2$. The cosine achieved by $\quantcos(\vect{u})$ is at least $\cos\theta_{\vect{v}} \geq 0$, and $1 - \cos\theta \leq \sin^2\theta \leq \sin^2\theta_{\vect{v}}$ for the achieved angle, which is the claim. The final statement is $(1 - \sqrt{\mathcal{B}})^{-2} \leq 4$ for $\mathcal{B} \leq 1/4$.
\end{proof}

The $4^{-b}$ rate here holds at fixed $d$; the Panter--Dite constant of \zcref{sec:lloydMax} is the limit $d \to \infty$, a different order of limits.

The factor $d\norm{\vect{u}}{\infty}^2/\norm{\vect{u}}{2}^2 \in [1, d]$ is the price of the separable codebook: it is large exactly when the latent vector is peaky, i.e., aligned with a coordinate axis, where the normalized grid covers the sphere thinly. A random rotation makes peaky latents exponentially unlikely, which is the same mechanism that motivates the random rotations of RaBitQ and TurboQuant \citep{Gao2024rabitq, Zandieh2025turboquant}; the next lemma makes it precise.

\begin{lemmarep}\label{lem:haarPeaky}
Let $\vect{w}$ be uniformly distributed on $S^{d-1}$ (equivalently, $\vect{w} = \mat{R}\vect{u}/\norm{\vect{u}}{2}$ for any fixed $\vect{u} \neq \vect{0}$ and Haar-distributed $\mat{R} \in SO(d)$). Then for every $t \in [0, 1]$, $P\bigl(\norm{\vect{w}}{\infty} \geq t\bigr) \leq 2d\,e^{-dt^2/2}$, so
\begin{equation}
    \mathbb{E}\bigl[d\,\norm{\vect{w}}{\infty}^2\bigr] \;\leq\; 2\log(2d) + 2 ,
    \qquad
    P\bigl(d\,\norm{\vect{w}}{\infty}^2 \geq 2\log(2d/\delta)\bigr) \;\leq\; \delta
    \label{eq:haarPeaky}
\end{equation}
for every $\delta \geq 2d\,e^{-d/2}$.
\end{lemmarep}

\begin{proof}
The spherical cap $\{\vect{w} : w_1 \geq t\}$ has normalized measure at most $e^{-dt^2/2}$ \citep[Lemma~2.2]{Ball1997convex}; a union bound over the $2d$ caps $\{\pm w_j \geq t\}$ gives the tail bound. For the expectation, with $s_0 \defeq 2\log(2d)$, $\mathbb{E}\bigl[d\norm{\vect{w}}{\infty}^2\bigr] = \int_0^d P\bigl(d\norm{\vect{w}}{\infty}^2 \geq s\bigr)\,ds \leq s_0 + \int_{s_0}^\infty 2d\,e^{-s/2}\,ds = 2\log(2d) + 4d\,e^{-s_0/2} = 2\log(2d) + 2$. The high-probability form substitutes $t^2 = 2\log(2d/\delta)/d \leq 1$.
\end{proof}

Combining the three lemmas yields a non-asymptotic distortion-rate guarantee. We state it for the training-free configuration (a principal subspace followed by a Haar rotation, as when RaBitQ is applied after PCA); the subsequent corollary transfers it to trained rotations.

\begin{theoremrep}\label{thm:distortionRate}
Fix $d \leq D$ and $b \geq 1$. Let $\mat{P} \in \St(d, D)$ be a top-$d$ eigenbasis of $\widetilde{\mat{\Sigma}}$, let $\mat{R} \in SO(d)$ be Haar-random, and set the encoder to $\mat{W} = \transpose{\mat{R}}\mat{P}$, with retained norms $\rho_i$ as in \zcref{sec:ashRecap}. Let the direction quantizer be the cosine quantizer on $\set{L}_b^d$, and let $\varepsilon(d, b)$ be the shape distortion, defined in \zcref{eq:shapeDistortion}, of the resulting encoder. Then
\begin{equation}
    \mathbb{E}_{\mat{R}}\bigl[\varepsilon(d, b)\bigr]
    \;\leq\;
    \underbrace{\tau_d \;+\; \frac{1}{N}\sum_{i=1}^N (1 - \rho_i)^2}_{\textnormal{dimensionality reduction}}
    \;+\;
    \underbrace{\frac{16\log(2d) + 16}{(2^b - 1)^2} \;+\; 4d\,e^{-(2^b-1)^2/8}}_{\textnormal{quantization}} ,
    \label{eq:distortionRateBound}
\end{equation}
where the second term satisfies $\frac{1}{N}\sum_i (1 - \rho_i)^2 \leq \frac{1}{N}\sum_i (1 - \rho_i^2)^2$ and the final term vanishes identically when $(2^b - 1)^2 > 4d$.
\end{theoremrep}

\begin{proof}
Average \zcref{eq:threeTerm} over the database and take expectations over $\mat{R}$. The subspace term equals $\tau_d$ because the rows of $\mat{W}$ span the top-$d$ eigenspace for every $\mat{R}$ (\zcref{lem:threeTerm}), and $\rho_i$ does not depend on $\mat{R}$. For the angular term, condition on $\widetilde{\vect{x}}_i$: the normalized latent $\widehat{\vect{u}}_i \defeq \mat{W}\widetilde{\vect{x}}_i/\rho_i$ is uniform on $S^{d-1}$ by Haar invariance. On the event $\mathcal{B} = d\norm{\widehat{\vect{u}}_i}{\infty}^2 (2^b-1)^{-2} \leq 1/4$, \zcref{lem:coveringBound} gives $1 - \cos\theta_i \leq 4\mathcal{B}$, whose expectation is at most $4(2\log(2d) + 2)(2^b - 1)^{-2}$ by \zcref{lem:haarPeaky}; on the complementary event, bounded by $P\bigl(d\norm{\widehat{\vect{u}}_i}{\infty}^2 > (2^b-1)^2/4\bigr) \leq 2d\,e^{-(2^b-1)^2/8}$ by \zcref{lem:haarPeaky} (and empty when $(2^b-1)^2/4 > d$, since $d\norm{\vect{w}}{\infty}^2 \leq d$), use the trivial bound $1 - \cos\theta_i \leq 1$. Multiply by $2\rho_i \leq 2$ and collect terms.
\end{proof}

\begin{corollaryrep}\label{cor:trainedDistortion}
Consider any training procedure for the pair $(\mat{W}, \{\vect{v}_i\})$, $\mat{W} \in \St(d, D)$, that starts at $\mat{W}^{(0)} = \transpose{\mat{R}}\mat{P}$ with $\mat{R}$ Haar and never increases $\varepsilon$; for example, the alternation of \textsc{Ash} \citep{Tepper2026ash} between cosine-optimal code assignment and an orthogonal Procrustes update of $\mat{W}$, each of which minimizes $\varepsilon$ exactly in its block. Every iterate, and every limit point, satisfies $\mathbb{E}_{\mat{R}}\bigl[\varepsilon(d, b)\bigr] \leq$ the right-hand side of \zcref{eq:distortionRateBound}.
\end{corollaryrep}

\begin{proof}
The distortion of every iterate is bounded by the distortion at initialization, pathwise in $\mat{R}$, and limit points inherit the bound by continuity of $\varepsilon$ in $\mat{W}$ at fixed codes; take expectations.
\end{proof}

\begin{remark}\label{rem:hyperparamOrdering}
Using the payload accounting of \citet[Section~2.3]{Tepper2026ash}, a vector encoded with $B_{\mathrm{tot}}$ total bits supports any $(d, b)$ with $bd \leq B \defeq B_{\mathrm{tot}} - 2\cdot 16 - \lceil\log_2 C\rceil$ code bits, and minimizing the right-hand side of \zcref{eq:distortionRateBound} over the $(d, b)$ pairs satisfying the budget constraint gives an upper bound on the distortion-rate function of \zcref{sec:spectralLaw}. On the bound, the marginal effect of the two knobs is transparent: incrementing $d \to d+1$ reduces the dimensionality-reduction term by $\widetilde{\lambda}_{d+1}$ (to first order), while incrementing $b \to b+1$ multiplies the leading quantization term by $\bigl(\tfrac{2^b - 1}{2^{b+1} - 1}\bigr)^2 \in [1/9, 1/4]$, i.e., removes at least $3/4$ of it, consistent with Bennett's high-resolution factor of exactly $1/4$ \citep[Section~4.3]{Gray1998quant}; these are per-knob sensitivities, not a budget-matched comparison ($d \to d+1$ costs $b$ bits, $b \to b+1$ costs $d$ bits). One caveat: at $b = 1$, $\mathcal{B}(\vect{u}) \geq 1$ for every $\vect{u}$ and \zcref{lem:coveringBound} is vacuous; the binary regime is governed instead by the sign-quantizer constant ($\mathbb{E}[C] \to \sqrt{2/\pi}$ for isotropic latents). More generally, the main branch of \zcref{thm:distortionRate} requires the Haar-typical event $d\norm{\vect{w}}{\infty}^2 \leq (2^b - 1)^2/4$, whose typical value is $\approx 2\log(2d)$, so \zcref{eq:distortionRateBound} is informative once $(2^b - 1)^2 \gtrsim 8\log(2d)$, roughly $b \geq 3$ at code dimensions in the hundreds; below that threshold the failure is genuine (typical latents violate the covering condition), not an artifact of the union bound.
\end{remark}

\begin{remark}\label{rem:zador}
For a smooth source on the $(d-1)$-dimensional sphere, the optimal \emph{unconstrained} vector quantizer with $bd$ total bits achieves distortion of order $2^{-2bd/(d-1)} = 4^{-b}\cdot 4^{-b/(d-1)}$ in the high-rate limit \citep[Zador's theorem; see][]{Gray1998quant}, at the cost of exhaustive nearest-codeword search. \zcref{thm:distortionRate} shows that the separable cosine quantizer, whose encoding cost is near-linear in $d$ for fixed $b$ (a search over the $O(2^b d)$ critical gains of \zcref{lem:gainShape}) and whose scoring cost is a single $d$-dimensional inner product, achieves $O(4^{-b}\log d)$ once $(2^b - 1)^2 \geq 4d$ (the regime where the tail term of \zcref{eq:distortionRateBound} vanishes): the distortion-rate \emph{exponent} in $b$ is that of the unconstrained optimum (up to the vanishing $4^{-b/(d-1)}$ factor), and the price of separability is at most logarithmic in $d$.
\end{remark}

\begin{remark}\label{rem:ambientD}
The ambient dimension $D$ appears in \zcref{eq:distortionRateBound} only through the spectrum: once the encoder factors through $\mat{W} \in \St(d, D)$, the quantizer operates on a unit vector in $\Real^d$ and is intrinsically $D$-free, so the decomposition of \zcref{lem:threeTerm} isolates all $D$-dependence in $\tau_d$ (row-normalization additionally hides $D$ from the trace, which is one rather than $\mathbb{E}[\norm{\vect{x} - \vect{\mu}}{2}^2]$). The dependence becomes explicit against the sharper benchmark: the optimal \emph{unconstrained} quantizer of the data on $S^{D-1}$ at the same total budget $B = bd$ achieves distortion of order $2^{-2B/(D-1)}$ for a fully supported smooth source \citep[Zador's theorem; see][]{Gray1998quant}, with no subspace penalty, whereas \zcref{eq:distortionRateBound} reads $\min_{d \leq D}\bigl\{\tau_d + O(4^{-B/d}\log d)\bigr\}$ in the high-rate regime $(2^{B/d} - 1)^2 \geq 4d$. At a fixed budget, the ambient benchmark degrades as $D$ grows, its per-dimension rate $B/D$ spread too thin, while the reduced scheme holds its exponent $B/d$ at the price $\tau_d$; the subspace step wins exactly when the spectrum decays fast enough that some $d < D$ makes the discarded tail cheaper than the surrendered rate. The two corners make this concrete. Isotropic spectrum: $\widetilde{\lambda}_j = 1/D$ gives $\tau_d = 1 - d/D$, no reduced $d$ helps, the minimizer is $d = D$, and the bound reads $O(4^{-B/D}\log D)$, the unconstrained benchmark up to the logarithmic separability price; this is the regime in which fitting no subspace at all, as in RaBitQ (\zcref{sec:ashRecap}), is the right design. Fast decay: if $\tau_d \leq \varepsilon_0$ already at $d \ll D$, the exponent improves from $B/D$ to $B/d$ at an additive cost $\varepsilon_0$. For anisotropic sources the true optimum interpolates between these corners by reverse water-filling; the two-point comparison above brackets it. In terms of the ambient bitrate $\beta = B/D$ of \zcref{sec:ashRecap}, the unconstrained benchmark reads $4^{-\beta D/(D-1)} \approx 4^{-\beta}$.
\end{remark}

\begin{figure}[t]
    \centering
    \figureorbox[width=0.95\linewidth]{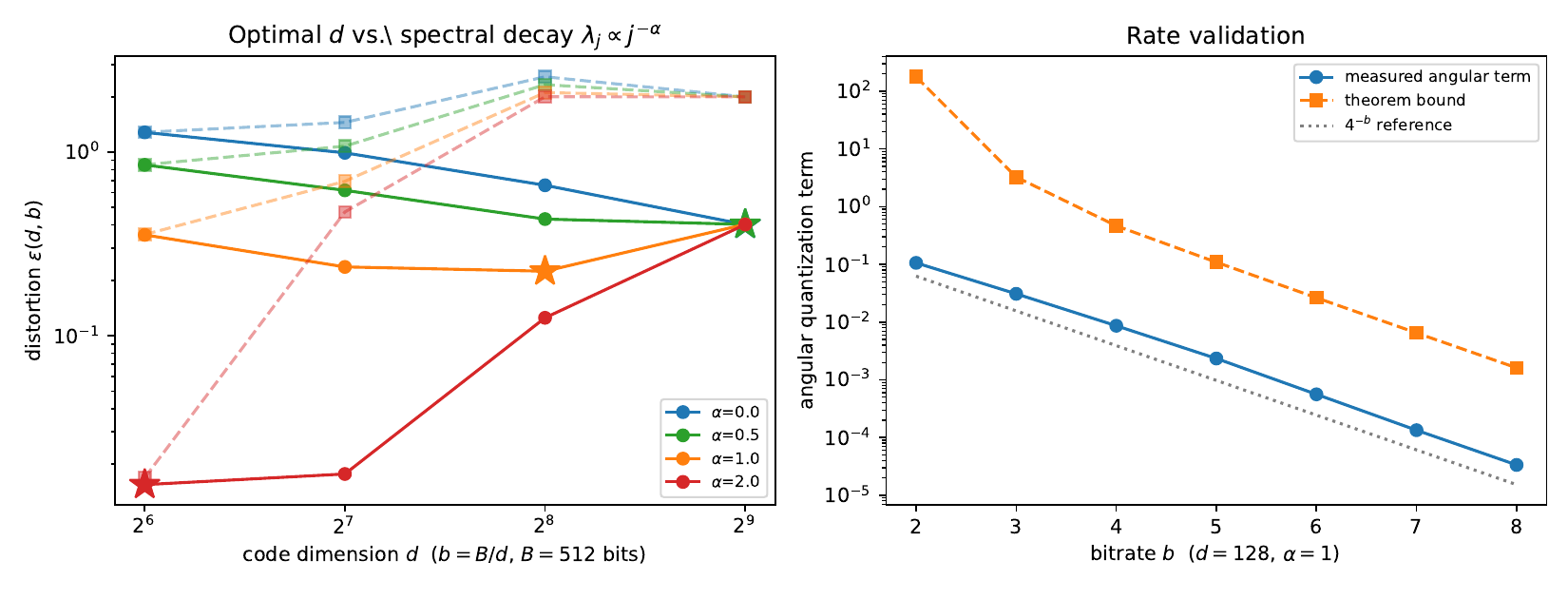}
    \caption{Empirical validation of \zcref{thm:distortionRate}
    ($D = 512$, Haar rotation, no training, exact cosine quantizer).
    Left: distortion vs.\ $d$ at fixed budget $B = 512$ bits
    ($b = B/d$) for spectra $\lambda_j \propto j^{-\alpha}$; solid:
    measured, dashed: bound, star: measured minimum. Right: angular
    quantization term vs.\ $b$ at $d = 128$, $\alpha = 1$; the bound
    tracks the $4^{-b}$ rate with conservative constants and is
    vacuous below $(2^b - 1)^2 \approx 8\log(2d)$.}
    \label{fig:rateValidation}
\end{figure}

\paragraph{Empirical illustration.}
On synthetic sources with controlled decay ($N = 3000$ samples of $\mathcal{N}(\vect{0}, \operatorname{diag}(\vect{\lambda}))$ in $D = 512$ with $\lambda_j \propto j^{-\alpha}$, row-normalized, $\mat{U}$ the population eigenbasis), with a Haar rotation and no training (so, by \zcref{cor:trainedDistortion}, every number also bounds a trained encoder), \zcref{fig:rateValidation} (right) sweeps $b$ at fixed $d = 128$, $\alpha = 1$. From $b = 4$ onward the ratio of \zcref{eq:distortionRateBound}'s quantization term to the measured angular term stabilizes at $47$--$54\times$: the $4^{-b}$ \emph{exponent} is exact, and all slack is in the constants. Below the threshold $(2^b - 1)^2 \approx 8\log(2d)$ of \zcref{rem:hyperparamOrdering} the bound is vacuous while the quantizer is not (measured angular term $0.106$ at $b = 2$). The left panel sweeps $d$ at a fixed budget of $B = 512$ bits. Its $b = 1$ point has $d = D$, where $\rho_i \equiv 1$ and $\mathbb{E}_{\mat{R}}[\varepsilon] = c_1(D)$ exactly by \zcref{thm:exactLaw}: the measured distortion is $0.40$ for every $\alpha$, independent of the spectrum, approaching the sign-quantizer constant $2(1 - \sqrt{2/\pi}) \approx 0.404$.

\section{Balance at $b = 1$}\label{sec:balance}

\paragraph{Why a random rotation is the right assumption.}
Once the subspace is fixed, the remaining freedom is the rotation within it, and what \zcref{lem:coveringBound} penalizes is how unevenly that rotation spreads energy across the $d$ coordinates. At $\mat{R} = \mat{I}$ the per-coordinate variances are the eigenvalues themselves, the most unbalanced diagonal any rotation can produce (Schur--Horn). At $b = 1$, where the cosine quantizer reduces to the sign codebook and achieves $\cos\theta = \norm{\vect{u}}{1}/(\sqrt{d}\,\norm{\vect{u}}{2})$, the preference for balance is a theorem for Gaussian latents, and its exact form is instructive: balance is the unique \emph{global} optimum, but the folklore strengthening, that more balanced is always better, is false.

\begin{propositionrep}\label{prop:balancedB1}
For $x \in (0, \infty)^d$ let $\vect{u} \sim \mathcal{N}(\vect{0}, \operatorname{diag}(x))$ and $f(x) \defeq \mathbb{E}\bigl[\norm{\vect{u}}{1}/\norm{\vect{u}}{2}\bigr]$, so that independent Gaussian latents with variances $x$ achieve $\mathbb{E}[\cos\theta] = f(x)/\sqrt{d}$ at $b = 1$. Then $f$ is symmetric and scale-invariant,
\begin{equation}
    T(x) \defeq \sum_{j=1}^d \partial_j f(x) \;\geq\; 0
    \quad\text{with equality iff } x \text{ is balanced},
    \label{eq:diagDeriv}
\end{equation}
and consequently $f(x) \leq f(\mathbf{1}_d) = d\,\Gamma(d/2)/\bigl(\sqrt{\pi}\,\Gamma(\tfrac{d+1}{2})\bigr)$, with equality iff $x = c\mathbf{1}_d$. In particular, for Gaussian latents at $b = 1$ the eigenbasis configuration is never better than the Haar average (\zcref{thm:exactLaw}) and is strictly worse whenever the within-subspace spectrum is not flat.
\end{propositionrep}

\begin{proof}
Scale invariance is clear. Writing $F(x; \vect{g}) \defeq \bigl(\sum_i \sqrt{x_i}|g_i|\bigr)\bigl(\sum_i x_i g_i^2\bigr)^{-1/2}$ for standard Gaussian $\vect{g}$, one has $|\partial_{x_j} F| \leq (1 + \sqrt{d})/(2x_j)$, since $\norm{\vect{u}}{1} \leq \sqrt{d}\,\norm{\vect{u}}{2}$ and $\norm{\vect{u}}{2} \geq \sqrt{x_j}\,|g_j|$; hence differentiation under the expectation is valid and $f \in C^1$. With $p_j \defeq u_j^2/\norm{\vect{u}}{2}^2$ and $c_j \defeq 1/x_j$, a direct computation of $\sum_j \partial_j F$ gives
\begin{equation*}
    T(x)
    = \tfrac{1}{2}\,\mathbb{E}\Bigl[\textstyle\sum_j c_j \sqrt{p_j}
      - \bigl(\sum_j \sqrt{p_j}\bigr)\bigl(\sum_k c_k p_k\bigr)\Bigr]
    = \tfrac{1}{4} \sum_{j \neq k} (c_j - c_k)\,
      \mathbb{E}\bigl[\sqrt{p_j p_k}\,(\sqrt{p_k} - \sqrt{p_j})\bigr] ,
\end{equation*}
where the second equality inserts $1 = \sum_k p_k$ into the first sum and antisymmetrizes in $(j, k)$. Each term is nonnegative: for $x_k > x_j$ we have $c_j - c_k > 0$, and $\mathbb{E}[\sqrt{p_j p_k}(\sqrt{p_k} - \sqrt{p_j})] = \mathbb{E}\bigl[|u_j||u_k|(|u_k| - |u_j|)\,\norm{\vect{u}}{2}^{-3}\bigr] > 0$ by a monotone-likelihood-ratio argument: conditioning on the remaining coordinates, splitting the $(a, b) = (|u_j|, |u_k|)$ integral at $b > a$, and swapping variable names on the other half leaves the integrand $ab(b - a)\,h(a, b)\,\bigl[\phi_{x_j}(a)\phi_{x_k}(b) - \phi_{x_j}(b)\phi_{x_k}(a)\bigr]$ on $\{b > a\}$, with a symmetric positive kernel $h(a, b) = (a^2 + b^2 + t)^{-3/2}$, where $t \defeq \sum_{l \notin \{j, k\}} u_l^2$ is fixed by the conditioning, and half-normal densities $\phi_\xi$; the bracket is nonnegative because $\phi_{x_j}(a)\phi_{x_k}(b)/\bigl(\phi_{x_j}(b)\phi_{x_k}(a)\bigr) = \exp\bigl[(b^2 - a^2)\bigl(\tfrac{1}{2x_j} - \tfrac{1}{2x_k}\bigr)\bigr] \geq 1$ for $b > a$, $x_k \geq x_j$. This proves \zcref{eq:diagDeriv}. Consequently $t \mapsto f(x + t\mathbf{1})$ is nondecreasing, and by scale invariance $f(x + t\mathbf{1}) = f(x/t + \mathbf{1}) \to f(\mathbf{1})$ as $t \to \infty$ (bounded convergence, using $\norm{\cdot}{1}/\norm{\cdot}{2} \leq \sqrt{d}$), so $f(x) \leq f(\mathbf{1})$, strictly at unbalanced $x$ since $T$ is continuous and positive there. Finally $f(\mathbf{1}) = d\,\mathbb{E}[|w_1|]$ for $\vect{w}$ uniform on $S^{d-1}$, and $w_1^2 \sim \mathrm{Beta}(\tfrac{1}{2}, \tfrac{d-1}{2})$ gives $\mathbb{E}[|w_1|] = \Gamma(d/2)/(\sqrt{\pi}\,\Gamma(\tfrac{d+1}{2}))$; the Haar average coincides with this isotropic value because a Haar rotation makes the latent direction uniform regardless of the spectrum.
\end{proof}

\begin{remark}\label{rem:schurFalse}
It is tempting to strengthen \zcref{prop:balancedB1} to full majorization monotonicity, i.e., more balanced is always better, which is the usual reading of the ITQ rotation heuristic \citep{Gong2013itq} combined with Schur--Horn. That strengthening is true for $d = 2$ but false in general. The violation is provable in the limit of many small coordinates: for $x = (2, 1, \epsilon, \ldots, \epsilon) \succ y = (\tfrac{3}{2}, \tfrac{3}{2}, \epsilon, \ldots, \epsilon)$ with $m$ tiny coordinates of variance $\pi\lambda^2/(2m^2)$, one gets $f(x^{(m)}) - f(y^{(m)}) \to \lambda\delta_0 - \delta_1$, where $\delta_0 \defeq \mathbb{E}[\norm{\vect{u}}{2}^{-1}]_{(2,1)} - \mathbb{E}[\norm{\vect{u}}{2}^{-1}]_{(3/2,3/2)} \geq \sqrt{\pi}/(48\sqrt{3}) > 0.0213$ and $\delta_1 \defeq \tfrac{4}{\pi} - \tfrac{1}{\sqrt{2}} - \tfrac{2}{\pi}\ln(1 + \sqrt{2}) < 0.00504$ (a planar polar-coordinate computation), so the limit is positive already at $\lambda = 0.3$. The mechanism: many tiny coordinates add $\ell_1$-mass $\approx \lambda$ while contributing negligibly to $\norm{\vect{u}}{2}$, and anisotropy between the two large coordinates then pays because it increases $\mathbb{E}[\norm{\vect{u}}{2}^{-1}]$. At finite $d$, exact quadrature finds violations from $d = 7$ on: the two-block pair $x = (1.36, 0.64, \epsilon, \ldots, \epsilon) \succ y = (1, 1, \epsilon, \ldots, \epsilon)$ with $\epsilon = 0.019$ gives $f(x) - f(y) = +1.5 \times 10^{-4}$ at $d = 7$ (confirmed by Monte Carlo), and the pair above with $\epsilon = 0.031$ gives $+9.1 \times 10^{-4}$ at $d = 8$, growing with $d$. For $3 \leq d \leq 6$ no violation appears under fine two-block scans and randomized majorization pairs, the best gaps approaching zero from below as $d$ grows; whether Schur-concavity holds there is open. What survives, and what \zcref{prop:balancedB1} states, is global optimality of balance, not monotonicity along the majorization order. At $b \geq 2$ the same picture holds in every configuration we tested numerically (balance optimal, eigenbasis never better than Haar); its proof is open.
\end{remark}

A Haar-random rotation makes the latent direction uniform regardless of the spectrum (\zcref{thm:exactLaw}), which by \zcref{prop:balancedB1} is, at $b = 1$ and for Gaussian latents, exactly the optimum the eigenbasis misses; \zcref{lem:haarPeaky} quantifies the same balance at the level of single latents. The Haar rotation assumed in \zcref{thm:exactLaw,thm:distortionRate} is therefore simultaneously the analyzable configuration and, at $b = 1$ and for Gaussian latents provably, weakly better than the eigenbasis for every spectrum; a Procrustes alternation can only improve on it (\zcref{cor:trainedDistortion}).

\end{document}